\documentclass[aps,reprint,superscriptaddress,nofootinbib,longbibliography,floatfix]{revtex4-2}
\usepackage{amsmath,amssymb,bm}
\usepackage{graphicx}
\usepackage{xcolor}
\usepackage{booktabs}
\usepackage[colorlinks=true,linkcolor=blue!50!black,citecolor=blue!50!black,urlcolor=blue!50!black]{hyperref}

\newcommand{\Rey}{\mathrm{Re}_\Omega}
\newcommand{\vect}[1]{\bm{#1}}
\newcommand{\tens}[1]{\mathsf{#1}}
\newcommand{\xhat}{\hat{\vect x}}
\newcommand{\yhat}{\hat{\vect y}}
\newcommand{\zhat}{\hat{\vect z}}
\newcommand{\ee}{\mathrm{e}}
\newcommand{\ii}{\mathrm{i}}
\newcommand{\dd}{\mathrm{d}}
\newcommand{\avg}[1]{\langle #1\rangle}
\definecolor{cspin}{HTML}{D55E00}
\definecolor{ctrans}{HTML}{4999C6}
\definecolor{clag}{HTML}{0072B2}
\newcommand{\figscale}{0.973}
\newcounter{suppnote}
\newcommand{\suppnote}[1]{\refstepcounter{suppnote}\section*{Supplementary Note~\thesuppnote: #1}}

\begin{document}

\title{Making Fluids Odd}

\author{Ziqi Wang}
\email{z.wang5@tue.nl}
\affiliation{Department of Applied Physics and Science Education, Eindhoven University of Technology, 5600 MB Eindhoven, Netherlands}

\author{Xander de Wit}
\affiliation{Department of Applied Physics and Science Education, Eindhoven University of Technology, 5600 MB Eindhoven, Netherlands}
\affiliation{Computing and Artificial Intelligence (CAI-2), Los Alamos National Laboratory, Los Alamos, NM, USA}
\affiliation{Center for Nonlinear Studies (CNLS), Los Alamos National Laboratory, Los Alamos, NM, USA}
\author{Michel Fruchart}
\affiliation{Gulliver, ESPCI Paris, Universit\'e PSL, CNRS, 75005 Paris, France}
\author{Vincenzo Vitelli}
\affiliation{University of Chicago, James Franck Institute, 929 E 57th Street, Chicago, IL 60637}
\affiliation{Leinweber Institute for Theoretical Physics, University of Chicago, Chicago, IL 60637, USA}
\author{Federico Toschi}
\affiliation{Department of Applied Physics and Science Education, Eindhoven University of Technology, 5600 MB Eindhoven, Netherlands}
\affiliation{CNR-IAC, I-00185 Rome, Italy}

\begin{abstract}
In ordinary fluids, viscosity resists shear and dissipates energy. When mirror and time-reversal symmetries are broken, however, shear can also generate a transverse stress that redirects momentum without dissipation, a response known as odd viscosity~\cite{Avron1998,Fruchart2023}.
Although odd viscosity has been identified in complex fluids composed of spinning colloids and magnetized particles~\cite{Banerjee2017,Soni2019,Reynolds2023}, its realization and control in ordinary fluids, including incompressible ones, remain challenging.
Here we uncover a hydrodynamic mechanism that generates odd viscosity in any fluid surrounding a collection of spinning objects, rather than in the
fluid composed of the spinning objects themselves.
The key ingredient is fluid inertia that couples the swirl around individual spinning particles to the surrounding shear flow. This generates odd viscosity without requiring interparticle interactions or particle inertia.
From this mechanism, we derive a generalization of Einstein's formula for the spin-dependent odd viscosity of dilute suspensions and validate it against particle-resolved simulations.
For magnetically driven particles, shear-induced particle rotation modifies the inertial contribution, while the delayed response of their magnetic moments introduces a competing contribution to odd viscosity that survives even without fluid inertia.
Remarkably, the competition between these mechanisms makes it possible to tune both the magnitude and sign of odd viscosity while keeping the particle spin nearly unchanged.
Magnetic fields enable fine spatiotemporal control of odd viscosity, opening up new avenues to program fluid dynamics from within, with potential applications ranging from interfacial dynamics to turbulence control.
\end{abstract}

\maketitle

More than a century ago, Einstein showed that rigid spheres suspended in a liquid increase its viscosity by an amount set only by their volume fraction~\cite{Einstein1906,Einstein1911}. What, then, is the viscosity of a suspension whose particles are actively driven to spin?
Although particle rotation is known to modify the conventional viscous response of suspensions~\cite{Brenner1970,Shliomis1972,ShliomisMorozov1994}, spinning particles also break mirror and time-reversal symmetries, allowing, in principle, a qualitatively different form of momentum transport: odd viscosity~\cite{Avron1995}, which generates a transverse response to shear without dissipating energy. While symmetry arguments permit its existence, no evidence exists for odd viscosity in suspensions of spinning particles.

Odd viscosity enables remarkable phenomena, including directional boundary waves~\cite{Abanov2018,Souslov2019}, transverse forces on moving objects~\cite{hosaka2021,Everts2024} and the arrest of turbulent cascades~\cite{deWit2024}. It has been identified in complex fluids in which the basic particles are taken to be the spinning objects themselves or other basic   constituents
undergoing microscopic rotational or gyrational motion, such as magnetized plasmas~\cite{Braginskii1965}, polyatomic gases~\cite{Korving1966,BeenakkerMcCourt1970}, electron fluids~\cite{Berdyugin2019} and layers of spinning colloids~\cite{Soni2019,Mecke2023} (Fig.~\ref{ed:context}a). Existing microscopic theories have linked odd viscosity to chiral collisions, intrinsic angular momentum, and odd slip at chiral active surfaces~\cite{Fruchart2023,Han2021,Banerjee2017,Markovich2021,HosakaVilfan2026}. Yet how to impart an ordinary three-dimensional fluid with a predictable and tunable odd viscosity remains an open challenge.

Here, we uncover a surprisingly simple strategy to achieve this long sought-after goal: do not focus on the spinning particles but on the ordinary fluid surrounding them. The crucial ingredient is the often neglected role of fluid inertia.
Suspended particles provide a simple way to break the symmetry of a fluid from within: they can be driven to spin about a common axis by magnetic, electric, optical or acoustic fields (Fig.~\ref{fig:intro}a). Recent studies have revealed how spin-induced flows give rise, through fluid inertia, to particle propulsion, collective motion and self-organization~\cite{Chen2025,Jorge2026,Shen2023}.
Our perspective is to generalize Einstein's classical problem~\cite{Einstein1906,Einstein1911} by incorporating the coupling between particle rotation and the surrounding liquid: this gives rise to chiral suspensions endowed with odd stress and odd viscosity.

Combining theory and high-fidelity particle-resolved direct numerical simulations (DNS), we elucidate the distinct microscopic origin of odd viscosity:
inertial coupling between the swirl generated by individual spinning particles and the surrounding shear flow.
This mechanism requires neither interparticle collisions nor particle inertia.
More precisely, we derive a spin-dependent odd counterpart to Einstein's viscosity formula for dilute suspensions. Einstein's formula gives the effective viscosity of a suspension of passive spheres as $\eta(1+\frac52\phi)$, where $\eta$ is the liquid viscosity and $\phi$ is the particle volume fraction. For spheres of radius $a$ with prescribed spin $\Omega$, our theory predicts an odd viscosity $\eta_o=\frac{7}{12}\rho_f\phi\Omega a^2$ in the long-wavelength limit and to leading order in fluid inertia, where $\rho_f$ is the liquid density. This prediction follows directly from single-particle hydrodynamics without adjustable parameters. For magnetically driven particles, their rotational freedom modifies the inertial contribution, while the delayed response of their magnetic moments introduces a competing contribution that persists even without fluid inertia. Remarkably, changing the magnetic field strength reverses the sign of the odd viscosity while the mean particle spin remains essentially unchanged.

Magnetic actuation further enables spatial and temporal control of odd viscosity, while the response of the magnetic moments provides access to the local fluid vorticity.
The same suspension can thus exhibit fundamentally different flow responses without changing its composition or the handedness of its microscopic rotation.
Beyond controlling the forces acting on a fluid or the boundaries confining it, our results open new possibilities for controlling fluid dynamics by reprogramming the way the fluid itself transports momentum.

\section*{From microscopic spin to macroscopic flow}

\begin{figure}[tp]
\centering
\includegraphics[scale=\figscale]{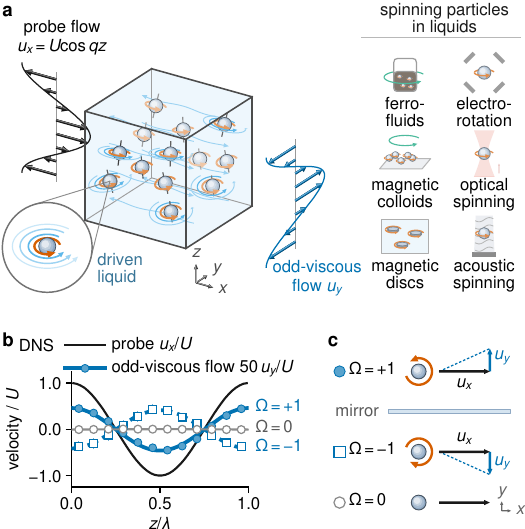}

\caption{\textbf{Spinning particles induce transverse flow in a liquid.}
\textbf{a},~A suspension of particles spinning about a common axis in a Newtonian liquid. Each spinning particle sets the surrounding liquid in rotational motion (magnified view). A sinusoidal body force along $x$ drives the probe flow, with mean velocity $u_x=U\cos(qz)$ (black) with amplitude $U$ and wavenumber $q$. A transverse flow $u_y$ (blue) develops despite the absence of forcing along $y$. Right: examples of spinning particles in liquids, including ferrofluids~\cite{Moskowitz1967,Rosensweig1985}, magnetic colloids~\cite{Soni2019}, magnetic discs~\cite{Grzybowski2000,Chen2025}, and particles driven by electric~\cite{Arnold1982}, optical~\cite{Friese1998} or acoustic fields~\cite{Baresch2018}.
\textbf{b},~Direct numerical simulations (DNS) of freely translating, neutrally buoyant spheres of radius $a$ and volume fraction $\phi=1.7\,\%$ in a triply periodic domain (Fig.~\ref{ed:context}b). The particles spin about the $z$ axis at a prescribed angular velocity $\Omega$. Profiles of the probe flow $u_x/U$ (black line) and the transverse flow $50u_y/U$ over one wavelength $\lambda=2\pi/q$ are shown for $\Omega=+1$, $\Omega=-1$, and $\Omega=0$. Reversing the spin reverses the transverse flow, whereas non-spinning particles produce no appreciable transverse flow. Here $qa=0.33$ and $|\Omega|a^2/\nu=1.25$ for the spinning particles, with $\nu$ the kinematic viscosity of the liquid. The profiles are averaged over time and the ten wavelengths in the domain. Error bars indicate one standard error across the wavelengths.
\textbf{c},~Mirror symmetry of the response, viewed along the spin axis. Reflection in the $x$--$z$ plane reverses both $\Omega$ and $u_y$, leaving $u_x$ unchanged. Without spin, the two transverse directions are equivalent, so the mean transverse flow vanishes.}
\label{fig:intro}
\end{figure}

Consider an ordinary three-dimensional liquid containing particles spinning about a common axis $z$ (Fig.~\ref{fig:intro}a). Each particle generates a swirl in the surrounding liquid. To probe how these microscopic flows alter macroscopic momentum transport, we drive a sinusoidal probe flow along $x$, varying along the spin axis $z$.
Direct numerical simulations resolving the flow around freely translating particles with prescribed spin reveal a transverse flow along $y$, despite forcing only along $x$  (Fig.~\ref{fig:intro}b and Appendix~\ref{app:sim}). The flow is deflected in the sense of the particle rotation. Reversing the spin reverses the deflection, whereas without spin the transverse response vanishes, as required by mirror symmetry (Fig.~\ref{fig:intro}c).

\begin{figure*}[tp]
\centering
\includegraphics[scale=\figscale]{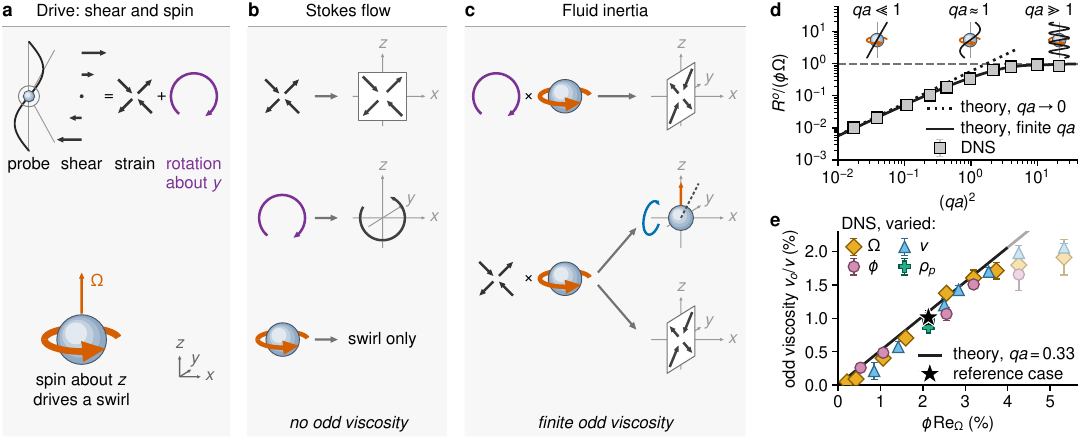}
\caption{\textbf{Odd viscosity arises from the inertial coupling of spin and shear.}
\textbf{a--c},~Mechanism for prescribed spin.
\textbf{a},~The local shear consists of a strain (black) and a rotation about $y$ (purple); the particle spins about $z$ (orange) and drives a swirl.
\textbf{b},~In the Stokes limit ($\Rey=\Omega a^2/\nu\to0$), the three disturbance flows superpose linearly, producing no odd viscosity.
\textbf{c},~Fluid inertia couples the swirl to both components of the shear through $(\vect v^{(0)}\cdot\nabla)\vect v^{(0)}$ (equation~(\ref{eq:orders})).
The coupling with the fluid rotation produces a stresslet in the $y$--$z$ plane (top).
The coupling with the strain generates a torque about $x$, balanced by an external torque (blue) that maintains the prescribed spin, and a weaker stresslet (bottom).
In the long-wavelength limit, the Reynolds-stress contributions from the two couplings cancel, leaving the stresslets and torque stress to give $\eta_o=\tfrac{7}{12}\rho_f\phi\Omega a^2$.
\textbf{d},~Normalized odd resistance $R^o/(\phi\Omega)$ versus $(qa)^2$ at $\phi=1.7\,\%$ and $\Rey=1.25$.
Solid line, theory (no fit), $R^o/(\phi\Omega)=(qa)^2C(qa)$; dotted line, its long-wavelength limit ($C\to7/12$); dashed line, its short-wavelength limit $R^o/(\phi\Omega)=1$.
The simulations (squares) agree with the theory.
Sketches: probe wavelength relative to particle size.
\textbf{e},~Normalized odd viscosity $\nu_o/\nu$ versus $\phi\Rey$.
In the DNS, the spin rate $\Omega$ (diamonds), liquid viscosity $\nu$ (triangles), volume fraction $\phi$ (circles) and particle density $\rho_p$ (crosses) are varied independently.
The star marks the reference case in Fig.~\ref{fig:intro}.
The solid line shows the theory (no fit), $\nu_o/\nu=C(qa)\phi\Rey$ with $C(0.33)=0.52$.
Light symbols indicate cases with $\Rey>2.5$ or $\phi=3.4\,\%$, where deviations from the leading-order prediction become appreciable.
Error bars indicate one standard error.}
\label{fig:mechanism}
\end{figure*}

This behavior is the hydrodynamic analog of the Hall effect and can be described by introducing an odd viscosity into the macroscopic momentum equation. For incompressible flows varying only along the spin axis in a homogeneous suspension of neutrally buoyant particles, the momentum equation for the mean velocity $\vect u$ becomes
\begin{equation}
\begin{aligned}
\rho_f\big(\partial_t\vect u+\vect u\cdot\nabla\vect u\big)
&=-\nabla P+\eta_e\nabla^2\vect u\\
&\quad+\eta_o\,\partial_z^2(\vect u\times\zhat)+\vect f ,
\end{aligned}
\label{eq:oddns}
\end{equation}
where $P$ is the mean pressure of the suspension, $\rho_f$ is the liquid density, $\eta_e$ and $\eta_o$ are the even and odd dynamic viscosities of the suspension, and $\vect f$ is the applied probe force per unit volume, while $\zhat$ is the unit vector in the direction $z$. We denote the corresponding kinematic viscosities by $\nu_e=\eta_e/\rho_f$ and $\nu_o=\eta_o/\rho_f$, as distinct from the kinematic viscosity $\nu$ of the suspending liquid. Here $\vect u$ is the velocity of the suspension treated as a continuum: the average of the microscopic velocity $\vect v$ of the liquid and the particles (inside a particle, its rigid-body velocity).
In a simple-shear rheometer with plates normal to the spin axis, the plate motion imposes the macroscopic shear rate associated with $\vect u$, while the longitudinal and transverse shear stresses provide access to the even and odd viscosities, respectively (Appendix~\ref{app:experiments}).
Our probe flow is statistically homogeneous in $x$ and $y$, so $\vect u$ depends only on $z$ and time, and we obtain it by averaging $\vect v$ over planes of constant $z$ (Appendix~\ref{app:measure}).
The odd viscosity considered here characterizes the transverse response to shear with velocity gradients along the spin axis.
In two-dimensional isotropic incompressible fluids, the force arising from a uniform odd viscosity can be absorbed into the pressure~\cite{Fruchart2023,Ganeshan2017}. In our geometry,
by contrast, the odd-viscous force cannot be absorbed into the pressure and directly drives a transverse bulk flow.
More generally, for homogeneous suspensions with prescribed spin, our leading-order theory shows that both cases are limits of one rule: the odd-viscous force deflects a shear flow only through the projection of the spin direction onto the gradient direction, the direction in which the flow varies (Appendix~\ref{app:theory}). This projection vanishes in two-dimensional flow, whose gradients lie in the plane perpendicular to the spin, and is largest for gradients along the spin axis, as in our probe flows.
Even in the absence of an imposed macroscopic flow, the spinning particles also continuously transfer torque to the liquid, giving rise to a background torque density $\vect\ell_0\approx6\phi\eta\Omega\zhat$ in the dilute Stokes limit. This generates a hydrostatic antisymmetric stress~\cite{Fruchart2023,Banerjee2017}.
Distinct from the shear-induced odd stress, this hydrostatic stress has zero divergence in the geometries considered here and therefore does not enter equation~(\ref{eq:oddns}) (Appendix~\ref{app:measure}).
For the steady periodic probe flow driven along $x$, the $y$ component of equation~(\ref{eq:oddns}) gives $u_y=(\nu_o/\nu_e)u_x$. The ratio of odd to even viscosity thus sets a hydrodynamic Hall angle, $\tan\theta=\nu_o/\nu_e$.
We quantify the transverse response by the odd resistance $R^o$, which is the antisymmetric component of the resistance matrix relating the applied force per unit mass to the mean velocity (Appendix~\ref{app:measure}). For a sinusoidal flow of wavenumber $q$, an odd viscosity gives $R^o=\nu_oq^2$.

\section*{Fluid inertia couples swirl and shear}
To uncover the microscopic origin of this transverse response, we consider the dilute limit, in which individual particles contribute independently to the suspension stress to leading order in the volume fraction $\phi$~\cite{Batchelor1970}. At wavelengths much larger than the particle size ($qa\ll1$), we consider a freely translating sphere spinning at a prescribed angular velocity $\Omega\zhat$ in the local shear of the mean flow, with shear rate $\dot\gamma=\partial_z u_x$ (Fig.~\ref{fig:mechanism}a). The sphere translates with the mean flow at its center.
We therefore describe the flow around the sphere in a non-rotating frame that translates with it, where the flow is steady and the sphere only spins.
Considering the linear response to shear in the weak-inertia regime, we perform a perturbation expansion about the Stokes solution in the small parameter $\epsilon=|\Rey|\ll1$, where $\Rey=\Omega a^2/\nu$ is the rotational Reynolds number and $a$ is the particle radius. We expand the microscopic velocity $\vect v$ measured in this frame, and the pressure $p$ of the liquid, as
$\vect v=\vect v^{(0)}+\epsilon\vect v^{(1)}+O(\epsilon^2)$ and
$p=p^{(0)}+\epsilon p^{(1)}+O(\epsilon^2)$.
At zeroth and first order in $\epsilon$, the governing equations are
\begin{equation}
\begin{aligned}
-\nabla p^{(0)}+\eta\nabla^2\vect v^{(0)}&=\vect 0,\\
-\nabla p^{(1)}+\eta\nabla^2\vect v^{(1)}
&=\frac{\rho_f}{\epsilon}(\vect v^{(0)}\cdot\nabla)\vect v^{(0)},
\end{aligned}
\label{eq:orders}
\end{equation}
where $\eta=\rho_f\nu$ is the dynamic viscosity of the liquid and both flows are divergence-free.

The Stokes flow consists of three parts, $\vect v^{(0)}=\vect v^{R}+\vect v^{E}+\vect v^{W}$: the spin-induced swirl, the straining motion and the fluid rotation that make up the imposed shear (Fig.~\ref{fig:mechanism}a), respectively. The latter two include the disturbance flows created by the sphere to satisfy no slip at its surface. In particular, the prescribed spin prevents the particle from co-rotating with the surrounding liquid about the $y$ axis.
At Stokes order, the three flows superpose linearly (Fig.~\ref{fig:mechanism}b): the shear-induced stress is thus the same as for a non-spinning sphere, for which mirror symmetry forbids a transverse shear stress and no odd viscosity arises in the dilute limit.

Fluid inertia couples these otherwise independent flows through the nonlinear term in equation~(\ref{eq:orders}). The relevant cross terms are linear in both the particle spin and the imposed shear, giving rise to a linear odd-viscous response at fixed spin. Using the Lorentz reciprocal theorem~\cite{KimKarrila1991}, we compute the resulting stresslet (the symmetric force dipole exerted by the particle on the liquid) and torque without explicitly solving for $\vect v^{(1)}$ (Appendix~\ref{app:theory}).

The coupling between the swirl and the fluid rotation, two rotations about perpendicular axes, produces a deformation in the $y$--$z$ plane that the sphere resists with a transverse stresslet. The coupling between the swirl and the strain generates a torque about $x$~\cite{Candelier2023}, together with a weaker stresslet. The external torque required to maintain the prescribed spin contributes to the antisymmetric stress in the $y$--$z$ plane. The odd Reynolds-stress contributions from the two couplings cancel in the long-wavelength limit (Fig.~\ref{fig:mechanism}c and Appendix~\ref{app:theory}).
Combining the remaining contributions gives
\begin{equation}
\eta_o=\frac{7}{12}\rho_f\phi\Omega a^2,
\label{eq:712}
\end{equation}
which is the odd counterpart to Einstein's viscosity correction.
Like Einstein's correction, our result is linear in the particle volume fraction and follows directly from the flow around a single sphere. Whereas Einstein's correction scales with the liquid viscosity, the leading-order odd viscosity at prescribed spin scales with the liquid density, reflecting its inertial origin.
The hydrodynamic coupling of an individual spinning particle with the surrounding liquid is thus sufficient to generate a macroscopic odd viscosity, without requiring interactions between particles.

In a homogeneous suspension, a uniform shear generates a uniform odd stress, whereas spatial variations of this stress produce a transverse force. The simulations recover the predicted $R^o=\nu_oq^2$ scaling at long wavelengths, distinguishing odd viscosity from wavelength-independent transverse friction (Fig.~\ref{fig:mechanism}d).

At finite wavelengths, the long-ranged disturbance flows sample spatial variations of the probe flow, modifying the inertial coupling and the resulting stress. The theory gives $\nu_o=C(qa)\phi\Omega a^2$, where $C(qa)$ is obtained by solving the Stokes flow in the full sinusoidal probe using Lamb's general solution~\cite{Lamb1932} and evaluating the inertial stress contributions (Appendix~\ref{app:theory} and Supplementary Information).
The coefficient decreases from $7/12$ at long wavelengths to $0.52$ at $qa=0.33$ (reference simulation in Fig.~\ref{fig:mechanism}d). In the theoretical short-wavelength limit, the Reynolds stress dominates and $(qa)^2C(qa)\to1$. Physically, the particle obstructs the imposed flow, and the transverse momentum transfer is governed by the mass of the displaced liquid, the particle spin rate and probe flow amplitude. Consequently, $R^o$ approaches $\phi\Omega$ (Fig.~\ref{fig:mechanism}d and Fig.~\ref{ed:context}c).

Varying the spin rate, liquid viscosity and particle volume fraction independently, we find that the measured odd viscosities follow the parameter-free prediction $\nu_o/\nu=C(qa)\phi\Rey$ over a range of parameters (Fig.~\ref{fig:mechanism}e).
The simulations resolve hydrodynamic interactions between particles, whereas the theory treats each particle independently and retains only the leading inertial contribution.
At larger $\phi$ or $\Rey$, deviations from the theoretical prediction become more pronounced, consistent with the increasing importance of interparticle hydrodynamic interactions and higher-order inertial effects, respectively.
Varying the particle density changes particle inertia while leaving liquid inertia unchanged. The weak dependence of odd viscosity on particle density is consistent with equation~(\ref{eq:712}), further supporting the hydrodynamic origin of odd viscosity in fluid inertia.

\begin{figure*}[tp]
\centering
\includegraphics[scale=\figscale]{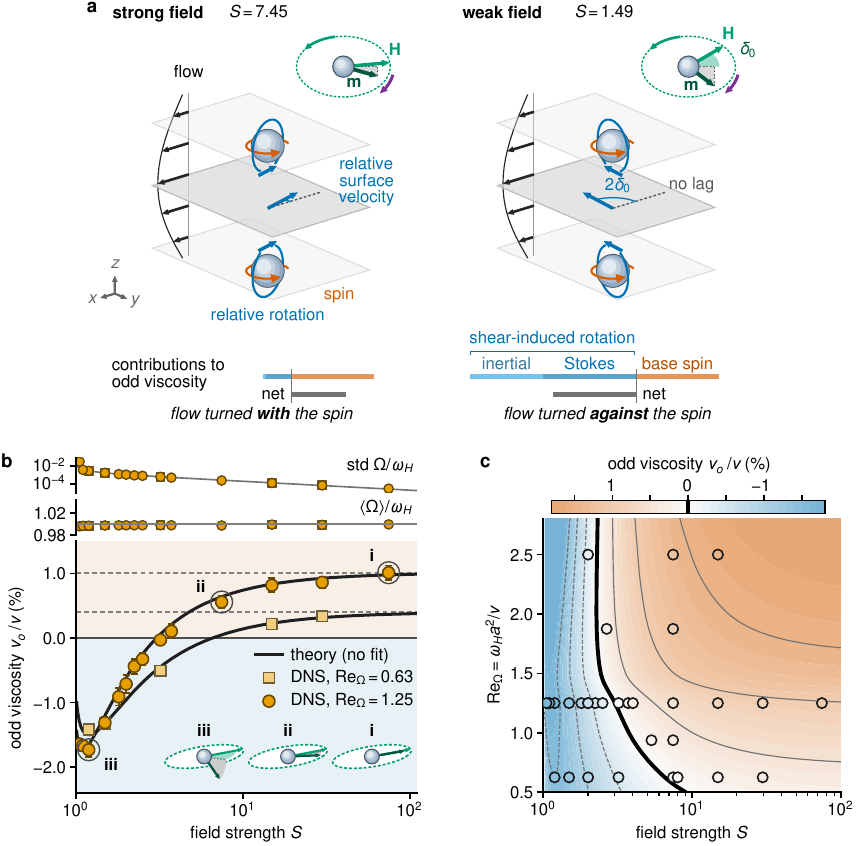}
\caption{\textbf{Reversing odd viscosity at fixed spin.}
\textbf{a},~Top, the magnetic moment $\vect m$ lags behind the rotating field $\vect H$ by $\delta_0$ ($\sin\delta_0=1/S$) and is tilted out of the field plane by the surrounding flow (purple arrow), against the restoring magnetic torque (tilt exaggerated).
Below, particles on either side of a velocity maximum of the probe flow (black) spin about $z$ (orange) and rotate relative to the local fluid rotation (blue rings; equation~(\ref{eq:rotation})).
Magnetic lag turns the resulting relative surface velocities on their facing sides (blue arrows) by $2\delta_0$ from their no-lag directions (dashed), transferring transverse momentum in the opposite direction to that generated by the swirl--shear coupling.
Bars at the bottom, individual contributions in equation~(\ref{eq:magnetic}) and their sum (net); Stokes denotes the limit without fluid inertia.
\textbf{b},~Odd viscosity $\nu_o/\nu$ (DNS) versus $S$ at $\Rey=\omega_Ha^2/\nu=0.63$ (squares) and $1.25$ (circles).
Solid lines, theory (no fit), equation~(\ref{eq:magnetic}), with prescribed-spin values of $C$ (dashed lines).
The mean spin remains nearly constant (top).
Insets i--iii, increasing lag and tilt of the magnetic moment (exaggerated) as $S$ decreases.
\textbf{c},~Theoretical odd viscosity in $(S,\Rey)$ space.
The thick line separates positive and negative odd viscosity; circles mark the magnetically locked simulations.
$\phi=1.7\,\%$ and $qa=0.33$ throughout.
Error bars indicate one standard error of the mean, calculated from the odd viscosity estimates over consecutive time blocks (Appendix~\ref{app:measure}).}
\label{fig:magnetic}
\end{figure*}

\section*{Reversing the sign at fixed spin}

So far, we have prescribed the angular velocity of the particles. In practice, particle spin is usually maintained by external actuation. The competition between the actuating and hydrodynamic torques can cause the particle rotation to deviate from its target motion. How does this affect the odd viscosity? To address this question, we consider particles with a permanent magnetic moment $\vect m$ driven by a rotating magnetic field~\cite{Wang2025stochastic,Wu2025tracking} as a concrete example (Fig.~\ref{fig:magnetic}a).
Above a critical field strength, the particles rotate synchronously with the field at angular frequency $\omega_H$. In a quiescent liquid, the magnetic moment trails the field by a lag angle $\delta_0$, satisfying $\sin\delta_0=1/S$ in the Stokes limit, where $S$ is the ratio of the maximum magnetic torque to the viscous drag torque at this frequency ($S\geq 1$ in the locked regime). We neglect interparticle magnetic interactions in the simulations; their strength can be reduced without changing the rotational driving by using smaller magnetic moments and stronger external fields at fixed $S$ (Appendix~\ref{app:interactions}).

Changing the field strength thus changes the rotational response of the particles to the surrounding flow without appreciably changing their mean spin about $z$ (Fig.~\ref{fig:magnetic}b, top). Remarkably, the odd viscosity reverses sign: a strong field recovers the prescribed-spin response, whereas a weaker field causes the same particles, spinning at the same mean rate about $z$, to deflect the flow against the spin (Fig.~\ref{fig:magnetic}b).

The reversal stems from how the particles rotate relative to the surrounding liquid (Fig.~\ref{fig:magnetic}a).
The rotating field maintains the base spin about $z$ but, unlike a prescribed spin, allows particles to rotate in response to the surrounding flow.
The local vorticity of the probe flow, $\omega_y=\partial_zu_x$, tends to tilt the magnetic moment out of the plane of the field, and the magnetic torque pulls it back like a spring.
In a strong field, the moment is pulled back quickly, and the restoring magnetic torque mainly opposes the rotation induced by the fluid vorticity.
In a weaker field, the moment lags further behind the field and returns more slowly; because the field keeps rotating meanwhile, the mean transverse restoring torque acquires a component along the flow.
Averaged over a field period, the rotation of the particles relative to the liquid, $\langle\vect\Omega_p\rangle-\tfrac12\omega_y\yhat$, then has the $x$ and $y$ components
\begin{equation}
\begin{aligned}
\langle\Omega_{p,x}\rangle&=\tfrac14\omega_y\sin2\delta_0,\\
\langle\Omega_{p,y}\rangle-\tfrac12\omega_y&=-\tfrac14\omega_y\cos2\delta_0
\end{aligned}
\label{eq:rotation}
\end{equation}
in the Stokes and long-wavelength limits (Appendix~\ref{app:magnetic}), where $\vect\Omega_p$ is the angular velocity of the particles and $\tfrac12\omega_y$ is the rotation rate of the liquid.
Without lag ($\delta_0=0$), the particles rotate about the vorticity axis more slowly than the liquid and do not rotate about the flow direction.
The lag leaves the size of this transverse rotation relative to the liquid, $|\omega_y|/4$, unchanged but turns it by $2\delta_0$ in the sense of the base spin.
A steady rotation about the flow direction therefore appears, even though the tilt of the moment oscillates.
To see how this redirects momentum, consider particles on either side of a velocity maximum (Fig.~\ref{fig:magnetic}a).
Because the local shear rates have opposite signs, the particles acquire opposite angular velocity components along $x$ (equation (\ref{eq:rotation})). These components make their facing surfaces move sideways in the same direction, pushing the liquid between them in the direction opposite to the transverse response of the base spin. They thus drive a competing transverse flow even without fluid inertia.
The shear-induced rotation also changes the disturbance flow  that couples inertially to the base-spin swirl, reducing the positive contribution to odd viscosity.
The odd viscosity reverses when these two negative contributions outweigh the positive contribution of the base spin.
Combining these contributions gives, for dilute suspensions in the locked regime (Appendix~\ref{app:magnetic} and Supplementary Information),
\begin{equation}
\frac{\nu_o}{\nu}
=\phi\Big[
\textcolor{cspin}{C\Rey}
\textcolor{ctrans}{-\frac{c_2}{2S^2}\Rey}
\textcolor{clag}{-\frac34c_1\sin2\delta_0}
\Big],
\label{eq:magnetic}
\end{equation}
where $\Rey=\omega_Ha^2/\nu$, $C$ is the prescribed-spin coefficient, and the dimensionless coefficients $c_1$ and $c_2$ are calculated from the particle-scale dynamics, including finite-wavelength corrections (Appendix~\ref{app:magnetic} and Supplementary Information).
The first term is the prescribed-spin inertial contribution, which the magnetic suspension approaches in strong fields (Fig.~\ref{fig:magnetic}b and Appendix~\ref{app:magnetic}). The second and third terms arise from the turning of the shear-induced rotation by the lag: the second requires inertia and the third does not (matching colors in Fig.~\ref{fig:magnetic}a).
The latter two terms vanish as $S\to\infty$ but can together outweigh the first at smaller $S$, reversing the odd viscosity without reversing the particle spin.

Without fitting to the magnetic simulations, the theory captures the reversal and predicts how the boundary between positive and negative odd viscosity depends on the field strength and rotational Reynolds number (Fig.~\ref{fig:magnetic}b,c). Single-particle dynamics show the mechanism directly: as the field weakens, the moment lags further behind the field and tilts further out of its plane (Fig.~\ref{fig:magnetic}b, insets, and Fig.~\ref{ed:magnetic}a).
To isolate the role of the mean particle rotation, we repeat the simulations without a magnetic field (Fig.~\ref{ed:rotation} and Appendix~\ref{app:magnetic}).
The angular velocity of each particle is prescribed to match the mean rotation of the magnetic particles at the same height, retaining its dependence on the local shear but removing the oscillations within each field period.
This reproduces the reduced odd viscosity at $S=7.45$ and its reversal at $S=1.49$.
Moreover, at $S=1.49$, adding only the shear-induced angular velocity component along $x$ is sufficient to reverse the odd viscosity, whereas adding only the component along $y$ reduces it.
Remarkably, despite the reversal of odd viscosity, the mean particle rotation axes deviate from the $z$ axis by only a few degrees. This reversal cannot be explained by a simple change in the spin orientation: prescribing the same small tilt for all particles at fixed angular speed would reduce the odd viscosity by less than one percent (Appendix~\ref{app:magnetic}).
What matters instead is that the additional particle rotation varies with the local shear, generating an additional transverse stress proportional to the shear rate.
The magnetic field thus controls the sign of odd viscosity by changing how the particles respond rotationally to the surrounding flow, without reversing their base spin (spin about $z$).

The spinning particles endow the suspension with odd viscosity, while the imposed macroscopic shear serves only to probe this transport property. To test this constitutive description, we turn from a spatially periodic probe flow to a pressure-driven flow between two parallel walls normal to the spin axis (Fig.~\ref{ed:magnetic}e). In the long-wavelength limit, with no external transverse forcing and no slip at the walls, equation~(\ref{eq:oddns}) predicts $u_y=(\nu_o/\nu_e)u_x$. Using the odd viscosity obtained independently from the periodic probe flow, without further fitting, this prediction captures both the direction and magnitude of the transverse flow in the channel simulations for strong and weak magnetic fields (Fig.~\ref{ed:magnetic}f and Appendix~\ref{app:channel}).

\begin{figure*}[tp]
\centering
\includegraphics[scale=\figscale]{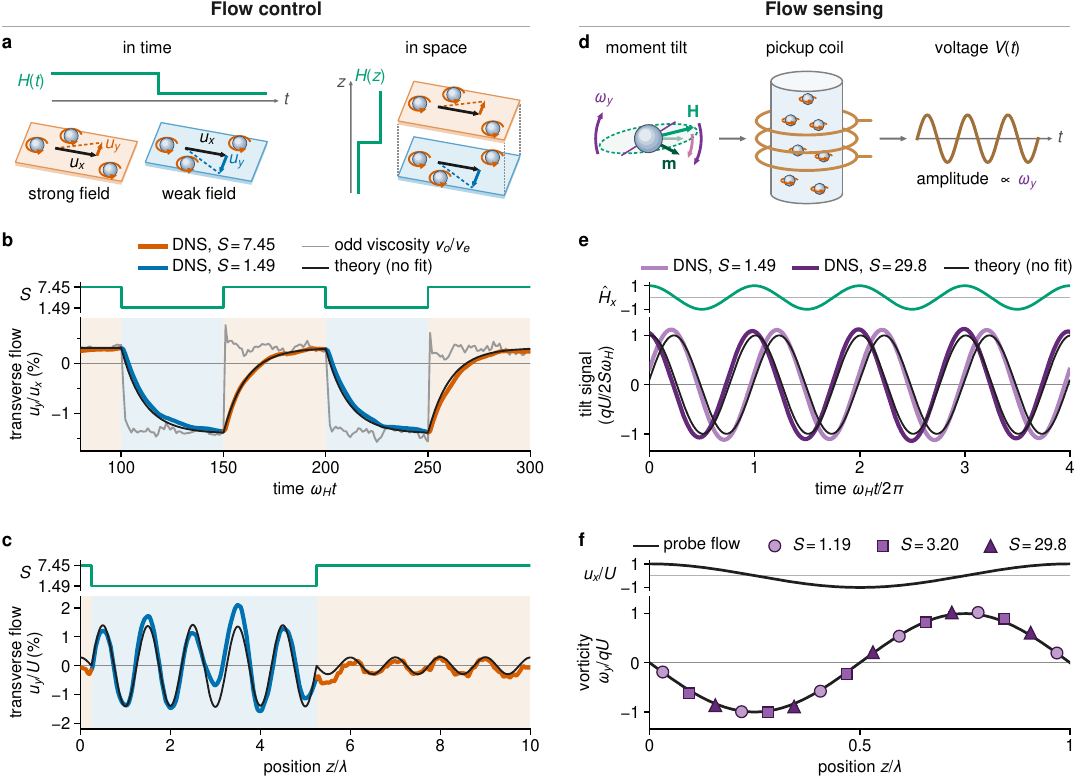}
\caption{\textbf{Flow control and sensing with programmable odd viscosity.}
\textbf{a},~Programming odd viscosity in time (left) and space (right) by varying the magnetic field strength. Strong and weak fields produce transverse responses with (orange) and against (blue) the spin, respectively, under the conditions considered here, without reversing the particle spin.
\textbf{b},~Temporal control. Switching $S$ between $7.45$ and $1.49$ (top) reverses the odd viscosity $\nu_o/\nu_e$ (gray) faster than the transverse flow $u_y/u_x$ (orange and blue). Black line, theory (no fit) from equation~(\ref{eq:oddns}) assuming an instantaneous change of odd viscosity.
\textbf{c},~Spatial control. Two regions with different field strengths (top), separated at nodes of the probe flow, develop opposite transverse responses. Colored lines, DNS; black lines, theory (no fit), $u_y=(\nu_o/\nu_e)u_x$ using the simulated probe flow and viscosities obtained independently for uniform suspensions at the corresponding field strengths (Appendix~\ref{app:spatial}).
\textbf{d},~Vorticity-sensing principle. The fluid vorticity $\omega_y$ tilts the magnetic moments out of the field plane, producing an oscillatory signal at $\omega_H$ whose amplitude encodes the local vorticity. A pickup coil aligned with the spin axis provides a possible electrical readout.
\textbf{e},~Oscillatory tilt projected onto the local probe vorticity and normalized by $qU/(2S\omega_H)$. Colored lines, DNS; black lines, theory (no fit). Top, driving field $\hat{H}_x$.
\textbf{f},~Vorticity reconstructed by demodulating the tilt in 16 probe-phase bins (symbols; Appendix~\ref{app:magnetic}), compared with the probe-flow vorticity (line). For clarity, every third bin is shown for each field strength. Top, probe velocity.
Magnetic forces arising from field gradients and the electrical readout are not modeled in the simulations.
$\phi=1.7\,\%$ and $qa=0.33$ throughout; $\mathrm{Re}_\Omega=1.25$ in \textbf{b,c} and $0.63$ in \textbf{e,f}. Error bars in \textbf{f} indicate one standard error.
}
\label{fig:outlook}
\end{figure*}

\section*{Programming and sensing flows}
The ability to tune odd viscosity with a magnetic field allows us to control momentum transport in both time and space (Fig.~\ref{fig:outlook}a).

The adjustment of odd viscosity is governed by particle-scale dynamics, characterized by the magnetic relaxation time $\tan\delta_0/\omega_H$ and the viscous diffusion time $a^2/\nu$.
Both can be much shorter than the relaxation time of the macroscopic flow of the suspension, $1/(\nu_eq^2)$, when the particle and flow length scales are well separated and the particles remain sufficiently far from the locking threshold.
Upon switching the field strength, the odd viscosity rapidly approaches its new value before the transverse flow has reversed. The subsequent flow response is captured by equation~(\ref{eq:oddns}) (Fig.~\ref{fig:outlook}b and Fig.~\ref{ed:magnetic}c).
The field can thus reprogram the transport properties of the liquid while it flows on practically instantaneous, microscopic timescales, further demonstrating its strong potential for flow control.

Spatially varying fields allow regions of opposite odd viscosity to coexist within the same suspension. To isolate the hydrodynamic effect of spatially varying odd viscosity, we simulate two regions with different field strengths, neglecting magnetic forces arising from field gradients at their boundaries. With the boundaries placed at nodes of the periodic probe flow, the transverse velocity in each region is predicted by the viscosities obtained independently in uniform suspensions at the corresponding field strength (Fig.~\ref{fig:outlook}c and Appendix~\ref{app:spatial}).
These results demonstrate how a spatial pattern of odd viscosity can redirect momentum within a continuous fluid without changing its confining geometry.

The coupling between particle rotation and surrounding fluid motion also provides a route to sensing flows. While the driven particles modify the flow, the surrounding vorticity induces an oscillatory tilt of their magnetic moments. The amplitude and phase of this tilt encode the magnitude and direction of the vorticity perpendicular to the spin axis (Fig.~\ref{fig:outlook}d,e).
Demodulating the simulated magnetic-moment signal at the field frequency recovers the probe-flow vorticity without fitting (Fig.~\ref{fig:outlook}f and Appendix~\ref{app:magnetic}).
In experiments, the oscillating magnetization could be detected inductively, even in optically opaque liquids.

\section*{Discussion}

Our results reveal a hydrodynamic route to odd viscosity rooted in the coupling between individual spinning particles and their surrounding liquid.
The fact that this mechanism requires neither interparticle collisions nor collective particle dynamics opens a route to endowing ordinary liquids with odd viscosity simply by introducing driven spinning particles.
The competition between fluid inertia and magnetic lag reveals a more general physical principle: microscopic rotation breaks mirror symmetry, but the nature of its coupling to fluid motion determines the resulting odd-viscous response.
The sign of odd viscosity is therefore not uniquely determined by the handedness of the base spin. The orientation of the base spin determines which shear geometries exhibit a transverse response, while the rotational response of the particles to the local shear provides a further means of controlling its sign and magnitude.
This principle may extend beyond magnetic actuation to other driving mechanisms, such as electric, optical, or acoustic actuation.

The ability to control a transport coefficient through an external field opens up an entirely new way to manipulate flows without changing the geometry that confines them (Fig.~\ref{fig:outlook}), with many potential applications. For example, when transverse flow is suppressed by the side walls, odd viscosity generates a transverse pressure gradient, the hydrodynamic analog of a Hall voltage. Such a response could enable pressure-based flow sensing, while spatial variations in odd viscosity could provide a means of guiding flows without valves.
Together with the spatial and temporal control demonstrated in our simulations, the ability to infer local vorticity from particle rotation suggests opportunities for feedback control in which the same particles serve as both actuators and sensors.

The distinct origins of the inertial and magnetic-lag contributions also open routes to odd viscosity across different length scales. While fluid inertia becomes increasingly important for larger or faster-spinning particles, magnetic lag survives toward the colloidal limit (Fig.~\ref{ed:magnetic}d). A similar response may therefore arise in ferrofluids~\cite{Shliomis1972,Bacri1995} under rotating magnetic fields~\cite{Moskowitz1967,Shliomis2021}. Beyond the dilute regime considered here, collective particle dynamics and magnetic interactions may give rise to new mechanisms of odd momentum transport. Determining the full odd-viscosity tensor~\cite{Khain2022} and achieving larger odd viscosities would extend the present framework toward the control of free-surface instabilities~\cite{Samanta2022,BaoJian2021} and turbulent cascades~\cite{deWit2024,Freitas2026intermittency}.

\begin{acknowledgments}
This work is supported by the Netherlands Organization for Scientific Research (NWO) through the use of supercomputer
facilities (Snellius) under Grant No. 2023.026, 2025.008.
This publication is part of the project ``Shaping turbulence with smart particles'' with Project No. OCENW.GROOT.2019.031 of the research program Open Competitie ENW XL which is (partly) financed by the Dutch Research Council (NWO).
\end{acknowledgments}

\section*{Author contributions}
Z.W. conceived and designed the study, performed the numerical simulations, analyzed the data and developed the theoretical model. All authors discussed and contributed to the interpretation of the results. Z.W. wrote the manuscript with input from all authors. All authors reviewed and revised the manuscript.

\section*{Competing interests}
The authors declare no competing interests.

\section*{Data and code availability}
The data generated during the course of this study will be publicly available upon publication.
The code used for processing the data and generating the figures will be publicly available upon publication.

\clearpage
\appendix
\setcounter{figure}{0}
\renewcommand{\thefigure}{A\arabic{figure}}
\renewcommand{\theHfigure}{A\arabic{figure}}

\section{Numerical simulations}\label{app:sim}

\begin{figure*}[tp]
\centering
\includegraphics[scale=\figscale]{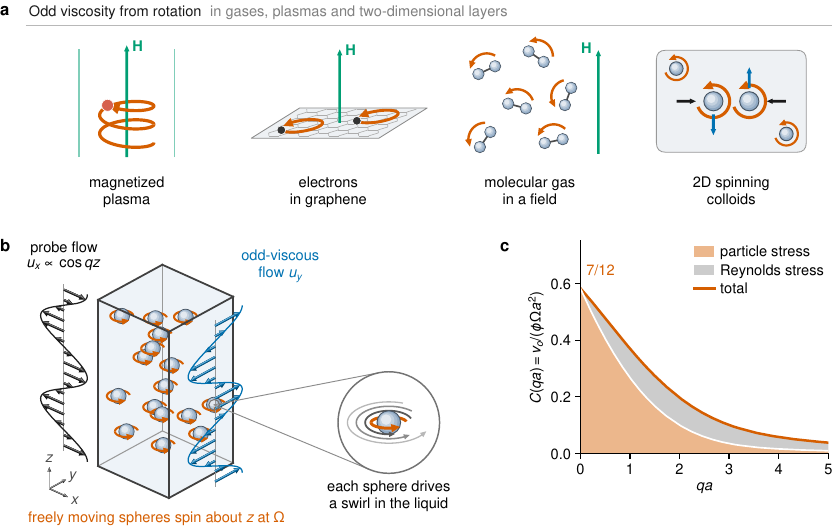}
\caption{\textbf{Rotation-induced odd viscosity and its microscopic origin in suspensions.}
\textbf{a},~Classical route of odd viscosity generation: examples of systems in which microscopic rotation gives rise to odd viscosity: magnetized plasmas~\cite{Braginskii1965}, the electron fluid in graphene~\cite{Berdyugin2019}, polyatomic gases in a magnetic field~\cite{Korving1966,BeenakkerMcCourt1970} and two-dimensional layers of spinning colloids~\cite{Soni2019,Mecke2023}.
\textbf{b},~Simulation setup for a three-dimensional suspension of freely translating, neutrally buoyant spheres spinning about $z$ at a prescribed angular velocity $\Omega$. Each sphere drives a swirl in the surrounding liquid (inset). A sinusoidal body force drives the probe flow $u_x\propto\cos(qz)$ (black), while odd viscosity gives rise to a transverse flow $u_y$ (blue).
\textbf{c},~Microscopic contributions to the normalized odd viscosity $C(qa)=\nu_o/(\phi\Omega a^2)$ as a function of the dimensionless wavenumber $qa$. The orange area represents the particle-stress contribution, arising from the stresslet and the external torque maintaining the prescribed spin; the gray area represents the Reynolds-stress contribution of the disturbance flow. The solid line is their sum. In the long-wavelength limit, the Reynolds stresses arising from the swirl--strain and swirl--rotation couplings cancel, leaving the particle stress to give $C(0)=7/12$. At short wavelengths, the Reynolds stress dominates. All contributions are calculated based on the first-order inertial theory using Lamb's general solution, without fitted parameters or simulation input (Appendix~\ref{app:theory} and Supplementary Information).}
\label{ed:context}
\end{figure*}

The liquid has density $\rho_f$, kinematic viscosity $\nu$ and dynamic viscosity $\eta=\rho_f\nu$. Outside the particles its microscopic velocity $\vect v$ and pressure $p$ obey the incompressible Navier--Stokes equations
\begin{equation}
\begin{aligned}
\rho_f\big(\partial_t\vect v+\vect v\cdot\nabla\vect v\big)&=-\nabla p+\eta\nabla^2\vect v+\vect f,\\
\nabla\cdot\vect v&=0 .
\end{aligned}
\label{eq:ns}
\end{equation}
The particles are rigid spheres of radius $a$ and density $\rho_p$, with $\vect v=\vect U_\alpha+\vect\Omega_\alpha\times(\vect x-\vect x_\alpha)$ on the surface of particle $\alpha$, where $\vect x$ is the position and $\vect x_\alpha$, $\vect U_\alpha$ and $\vect\Omega_\alpha$ are the center, velocity and angular velocity of the particle. Their centers obey Newton's equation with the hydrodynamic force, the body force on their volume and the collision force. Because the particles are resolved, the hydrodynamic force and torque follow directly from the flow, without the force models needed for point particles~\cite{Wang2024localization}. Their rotation is either prescribed, $\vect\Omega_\alpha=\Omega\zhat$ in all three components while the particle translates freely, or obeys Euler's equation, in which $I_p\,\mathrm d\vect\Omega_\alpha/\mathrm dt$, with $I_p=\tfrac{8\pi}{15}\rho_pa^5$, equals the hydrodynamic torque plus the magnetic torque $\vect m_\alpha\times\vect H$. The field $\vect H=H(\cos\omega_Ht,\sin\omega_Ht,0)$ is uniform, the moment $\vect m_\alpha=m\hat{\vect m}_\alpha$ is fixed in the particle, so that $\mathrm d\hat{\vect m}_\alpha/\mathrm dt=\vect\Omega_\alpha\times\hat{\vect m}_\alpha$, and magnetic interactions between particles are not included. The probe flow is a Kolmogorov flow driven by the body force per unit volume $\vect f=\rho_fF\cos(qz)\,\hat{\vect e}$, with $\hat{\vect e}=\pm\xhat$ or $\pm\yhat$. The dimensionless groups are $\phi$, $\Rey=\Omega a^2/\nu$ (with $\Omega=\omega_H$ for magnetic particles), $qa$, the drive strength $qU/(2\Omega)$ of the imposed Kolmogorov flow, $\rho_p/\rho_f$ and $S$.

Equation~(\ref{eq:ns}) is solved with a second-order finite-difference method on a uniform staggered grid, with a fractional-step projection, a three-substep Runge--Kutta scheme for the advective terms and the particle dynamics, a Crank--Nicolson scheme for the viscous terms and a pressure Poisson equation solved at every substep~\cite{Verzicco1996,vanderPoel2015}.
Two-way coupling between the particles and the liquid is achieved using a direct-forcing immersed-boundary method~\cite{Uhlmann2005}. Lagrangian markers on the triangulated particle surfaces exchange velocity and force with the Eulerian grid through a three-point regularized delta function~\cite{Roma1999} to enforce the no-slip boundary condition. The solver has been validated against theory and experiments for the rotation of particles in shear flow and for sedimentation in Stokes flow~\cite{Wang2025oblate,Huseby2026bifurcations}. Particles whose surfaces come closer than three grid spacings repel each other with a soft normal spring and a damping of their approach velocity; this collision force acts along the line of centers and exerts no torque. The resolution is $a/\Delta x=8$, where $\Delta x$ is the grid spacing.

The reference suspension contains $N_p=200$ spheres ($\phi=0.0170$) in a periodic box of $16a\times16a\times192a$ with random initial positions, driven at the wavenumber $qa=0.327$ (ten wavelengths in the box) with the amplitude $F=\nu q^2U_1$, where $U_1$ is the velocity amplitude that this force would produce without particles, and $qU_1=0.052\,\Omega$ at $\Rey=1.25$. Additional simulation parameters, probe amplitudes, averaging procedures and parameter scans are given in the Supplementary Information.

\section{Interactions between particles}\label{app:interactions}

Our theory considers the leading-order contribution in $\phi$, treating each particle independently.
The simulations, by contrast, resolve hydrodynamic interactions between particles and include short-range collision forces to prevent overlap.
The approximately linear dependence of $\nu_o$ on $\phi$ supports the single-particle description in the dilute regime considered here (Fig.~\ref{fig:mechanism}e). Magnetic interactions between particles are not included in the simulations. Since the rotational driving is governed by the product $mH$, whereas the dipolar interactions scale with $m^2$, the latter can be reduced without changing $S=mH/(\xi_r\omega_H)$, where $\xi_r=8\pi\eta a^3$ is the rotational drag coefficient of a sphere, by decreasing $m$ and increasing $H$. The same rotational driving can thus be achieved with weaker magnetic interactions.

\section{Measuring the odd viscosity from simulations}\label{app:measure}

To extract the response to the imposed force of the probe, we average the velocity on the grid at each sampling time over planes of constant $z$, including the grid points inside the particles.
Because the probe flow is statistically homogeneous in $x$ and $y$, this plane average is the mean velocity $\vect u$ of equation~(\ref{eq:oddns}); we project its profiles onto $\cos qz$ and $\sin qz$. The resulting complex amplitude $\vect U$ of the mean velocity is then averaged over the statistically steady part of each run.
For each forcing direction, we perform two runs with opposite forces. Taking half the difference between their responses removes any contribution that does not change sign with the force. Dividing this difference by the force amplitude gives one column of the $2\times2$ mobility matrix.
The inverse of this matrix is the resistance matrix $\tens R$, which relates the force per unit mass to the velocity amplitude through $\vect F=\tens R\vect U$.

For steady flows varying only along the spin axis, substituting the Fourier modes of the velocity and forcing into equation~(\ref{eq:oddns}) gives
\begin{equation}
\begin{gathered}
\tens R=q^2\begin{pmatrix}
\nu_e&\nu_o\\
-\nu_o&\nu_e
\end{pmatrix},\\
\nu_o=\frac{\Re\,(R_{xy}-R_{yx})}{2q^2},\quad
\nu_e=\frac{\Re\,(R_{xx}+R_{yy})}{2q^2},
\end{gathered}
\label{eq:R}
\end{equation}
where $\Re$ denotes the real part. We define the odd resistance as $R^o=\Re\,(R_{xy}-R_{yx})/2=\nu_oq^2$.
At finite $qa$, the viscosities defined in this way are the effective coefficients at the probe wavenumber (Supplementary Information).
A finite number of particles can introduce deviations from rotational symmetry, quantified by $(R_{xx}-R_{yy})/2$ and $(R_{xy}+R_{yx})/2$.
In all runs, these terms are smaller than one percent of $\nu_eq^2$ and are typically an order of magnitude smaller than the odd resistance.
We report both $\nu_o$ and its dimensionless form $C=\nu_o/(\phi\Omega a^2)$.
To obtain the velocity profiles in Fig.~\ref{fig:intro}b, we combine the four runs using the same procedure, rotate them to a common forcing direction and average over the ten wavelengths in the simulation box.
For suspensions with rotational symmetry about the spin axis (after averaging over the field period for magnetic particles), two runs with opposite forces along one direction are sufficient in principle. We use both orthogonal forcing directions to determine the full resistance matrix and verify this symmetry.

The odd viscosity measured here describes the response to shear with a velocity gradient along the spin axis.
It couples the shear in one direction to a stress in the perpendicular direction:
$\Sigma^o_{yz}=-\eta_o\partial_zu_x$ and
$\Sigma^o_{xz}=+\eta_o\partial_zu_y$.
The divergence of these stresses gives the odd-viscous term in equation~(\ref{eq:oddns}).
Their contributions to the rate of work,
$\Sigma^o_{xz}\partial_zu_x+\Sigma^o_{yz}\partial_zu_y$,
cancel exactly, so the odd stress does not dissipate energy.
With this sign convention, $\nu_o>0$ turns the flow in the sense of the spin; Ref.~\cite{deWit2024} writes the odd-viscous term as $\nu_{\rm odd}\,\zhat\times\nabla^2\vect u$, so that $\nu_{\rm odd}=-\nu_o$ for the flows considered here.

The averaged suspension stress $\tens\Sigma$ includes four contributions: the liquid stress, the symmetric particle stress (stresslet), the antisymmetric stress $\tfrac12\epsilon_{ijk}\ell_k$ (with $\epsilon_{ijk}$ the Levi-Civita symbol) associated with the external torque density $\vect\ell$ that drives the particles, and the Reynolds stress of the disturbance flow~\cite{Batchelor1970,Brenner1970}.
Both symmetric and antisymmetric stresses contribute to the measured odd viscosity, as only the stress components $\Sigma_{xz}$ and $\Sigma_{yz}$ enter the transverse momentum equations for flows varying along the spin axis.
A three-dimensional fluid with rotational symmetry about the spin axis also admits other odd-viscosity coefficients associated with shear in the plane perpendicular to that axis~\cite{Markovich2021,Khain2022}.
These coefficients are not probed by the flows considered here.
Even in a liquid at rest, the driven particles exert a background torque density $\vect\ell_0\approx6\phi\eta\Omega\zhat$ on the liquid in the dilute Stokes limit (the torque $\xi_r\Omega$ on each sphere times the number density $3\phi/(4\pi a^3)$), giving rise to a hydrostatic antisymmetric stress as in two-dimensional chiral fluids~\cite{Fruchart2023,Banerjee2017}. For magnetic particles locked to the rotating field, this leading-order background torque density is independent of $S$ at fixed field frequency. In the geometries used in our simulations to determine the odd viscosity, $\vect\ell_0=\ell_0(z)\zhat$, so the associated force density, $\tfrac12\nabla\times\vect\ell_0$, vanishes. This background stress therefore does not drive the transverse flow, in contrast to the shear-induced antisymmetric stress that contributes to the odd viscosity. By contrast, spatial variations of $\vect\ell_0$ perpendicular to the spin axis, for example near walls parallel to that axis, can drive flows, as observed at the edges of layers of spinning colloids~\cite{Soni2019} and in the spin-up of ferrofluids under rotating magnetic fields~\cite{Moskowitz1967,Chaves2006}.

For magnetic particles, the spatially uniform magnetic field acts on the suspension through the torques $\vect m_\alpha\times\vect H$ exerted on individual particles.

Error bars represent standard errors estimated from four consecutive time blocks of the measurement window, except for the particle-density scan and the spin-reversal test, for which six blocks are used.

\section{Theory for spheres with prescribed spin}\label{app:theory}

We consider a dilute suspension of freely translating spheres whose angular velocities are prescribed, $\vect\Omega_p=\Omega\zhat$. We assume a steady state and linear response to the probe flow, and retain the leading-order correction due to surrounding fluid inertia.

In the long-wavelength limit ($qa\ll1$), the probe flow near a particle can be approximated by a linear shear flow. At leading order in $\phi$, the flow incident on a particle is the mean flow, and a freely translating particle moves with this flow at its center (Supplementary Information).
We therefore work in a non-rotating frame that translates with the particle, in which the flow is steady; subtracting the uniform translation, the mean flow near the particle reads
\begin{equation}
\vect u=\dot\gamma r_z\xhat
=\tens E\cdot\vect r+\vect\Omega_f\times\vect r,
\end{equation}
where $\vect r$ is the position relative to the particle center, and $E_{xz}=E_{zx}=\dot\gamma/2$ and $\vect\Omega_f=(\dot\gamma/2)\yhat$ are the strain rate and the rotation rate of the liquid, respectively.

We expand the microscopic velocity $\vect v$, measured in this frame, and the pressure $p$ of the liquid in powers of $\epsilon=|\Rey|$,
$\vect v=\vect v^{(0)}+\epsilon \vect v^{(1)}+\cdots$ and
$p=p^{(0)}+\epsilon p^{(1)}+\cdots$,
giving equation~(\ref{eq:orders}).
The flow satisfies the no-slip condition on the particle surface, $\vect v=\Omega\zhat\times\vect r$, and approaches the mean flow $\vect u$ far from the particle.

The leading-order Stokes flow consists of three classical solutions~\cite{HappelBrenner1965,KimKarrila1991}:
the flow generated by the particle spin about $z$,
$\vect v^R=\Omega a^3\zhat\times\vect r/r^3$;
the strain flow and its disturbance, $\vect v^E$;
and the fluid rotation and its disturbance, $\vect v^W$.
The strain part generates the classical Einstein stresslet~\cite{Einstein1906,Einstein1911}, while the fluid rotation part generates a torque associated with rotational viscosity~\cite{Brenner1970,Shliomis1972}.
Because the Stokes equations are linear, there is no coupling between particle spin and the surrounding shear at this order, and thus there is no odd viscosity generated.

Fluid inertia couples these otherwise independent flows.
The convective contributions that are linear in the shear rate and odd in the particle spin are
\begin{equation}
\begin{gathered}
\vect b_{\Omega E}
=\rho_f\big[
(\vect v^R\cdot\nabla)\vect v^E
+(\vect v^E\cdot\nabla)\vect v^R
\big],\\
\vect b_{\Omega W}
=\rho_f\big[
(\vect v^R\cdot\nabla)\vect v^W
+(\vect v^W\cdot\nabla)\vect v^R
\big].
\end{gathered}
\label{eq:sources}
\end{equation}

We then use the Lorentz reciprocal theorem to calculate the particle-induced stresslet $\mathsf S^{(1)}$ and hydrodynamic torque $\vect T^{(1)}$, without solving for the first-order flow explicitly:
\begin{equation}
\begin{gathered}
\tens E^{\rm aux}\!:\mathsf S^{(1)}
=\int_{r>a}\vect v^{\rm aux}_E\cdot\vect b\,\mathrm dV,\\
\hat{\vect c}\cdot\vect T^{(1)}
=-\int_{r>a}\vect v^{\rm aux}_R\cdot\vect b\,\mathrm dV,
\end{gathered}
\label{eq:recip}
\end{equation}
where $\vect b=\vect b_{\Omega E}+\vect b_{\Omega W}$.
The auxiliary flows are the disturbance around a sphere in a pure strain $\tens E^{\rm aux}$ and the rotlet
$\vect v^{\rm aux}_R=a^3\hat{\vect c}\times\vect r/r^3$ about an arbitrary unit vector $\hat{\vect c}$.
The integrals converge without requiring an outer Oseen solution.

As shown in Fig.~\ref{fig:mechanism}c, the swirl--rotation coupling generates a stresslet
$\mathsf S^{(1)}_{yz}=-\tfrac{\pi}{2}\rho_f\Omega\dot\gamma a^5$, while the swirl--strain coupling generates both a stresslet
$\mathsf S^{(1)}_{yz}=-\tfrac{\pi}{36}\rho_f\Omega\dot\gamma a^5$
and a hydrodynamic torque
$\vect T^{(1)}=\pi\rho_fa^5\tens E\cdot\Omega\zhat$.
The latter agrees with previous calculations of the inertial torque on a spinning sphere~\cite{Candelier2023}.

The macroscopic odd stress contains three contributions: the particle stresslet, the external torque required to maintain the prescribed spin, and the Reynolds stress of the disturbance flow.
For a particle number density $n_p=3\phi/(4\pi a^3)$, the total odd stress reads
\begin{equation}
\begin{aligned}
\Sigma^o_{yz}&=n_p\Big[
\mathsf S^{(1)}_{yz}
+\tfrac12 T^{\rm ext,(1)}_x\\
&\qquad
-\rho_f\int_{r>a}(u'_yu'_z)_{\rm odd}\,\mathrm dV
\Big],\\
\nu_o&=-\frac{\Sigma^o_{yz}}{\rho_f\dot\gamma},
\end{aligned}
\label{eq:stressmap}
\end{equation}
where $\vect T^{\rm ext,(1)}=-\vect T^{(1)}$, $\vect u'=\vect v-\vect u$ is the disturbance flow created by the particle, and the subscript odd denotes the part that is linear in $\dot\gamma$ and odd in $\Omega$.
The stresslets from the swirl--rotation and swirl--strain couplings contribute $18/48$ and $1/48$ of $\phi\Omega a^2$, respectively, while the external torque contributes $9/48$.
The two Reynolds-stress contributions cancel.
Summing these contributions, we finally get
\begin{equation}
\nu_o=\frac{7}{12}\phi\Omega a^2.
\end{equation}
The full derivation is provided in the Supplementary Information.

For finite $qa$, the flow varies appreciably across the particle and the local linear-shear approximation is no longer sufficient.
We therefore use the full sinusoidal probe and calculate the corresponding Stokes disturbance using Lamb's general solution~\cite{Lamb1932}.
Projecting the first-order surface traction and Reynolds stress onto the probe mode gives
\begin{equation}
\nu_o=C(qa)\phi\Omega a^2.
\label{eq:methods_nu_o}
\end{equation}
The full dependence of $C(qa)$ is evaluated numerically from Lamb's general solution.
The theoretical predictions for $C(qa)$ (Fig.~\ref{fig:mechanism}d) do not contain fitted parameters or input from particle-resolved simulations.

\paragraph*{Spin in an arbitrary direction.}
In the long-wavelength limit and to first order in fluid inertia, the odd-viscous force density in a homogeneous incompressible suspension with prescribed spin along an arbitrary unit vector $\hat{\vect n}$ takes the form $\eta_o\nabla^2(\vect u\times\hat{\vect n})$, apart from a pressure gradient (Supplementary Information).
Consider a sinusoidal shear flow $\vect u=U\hat{\vect e}\cos(q\hat{\vect k}\cdot\vect x)$, where $\vect x$ is the position and $\hat{\vect e}$ and $\hat{\vect k}$ denote the flow and gradient directions, respectively.
The force component along the gradient is balanced by the pressure, whereas the component along $\hat{\vect k}\times\hat{\vect e}$ drives a transverse flow. Defining $\beta$ as the angle between the spin axis and the velocity gradient direction, such that $\cos\beta=\hat{\vect n}\cdot\hat{\vect k}$, the effective odd viscosity is
\begin{equation}
\nu_o^{\mathrm{eff}}(\beta)=\nu_o\cos\beta,
\end{equation}
where $\nu_o$ is the odd viscosity derived above for spin parallel to the velocity gradient (equation~(\ref{eq:methods_nu_o})). Thus, only the projection of the spin direction onto the gradient direction determines the transverse bulk response.

\section{Magnetic particles}\label{app:magnetic}

\begin{figure*}[tp]
\centering
\includegraphics[scale=\figscale]{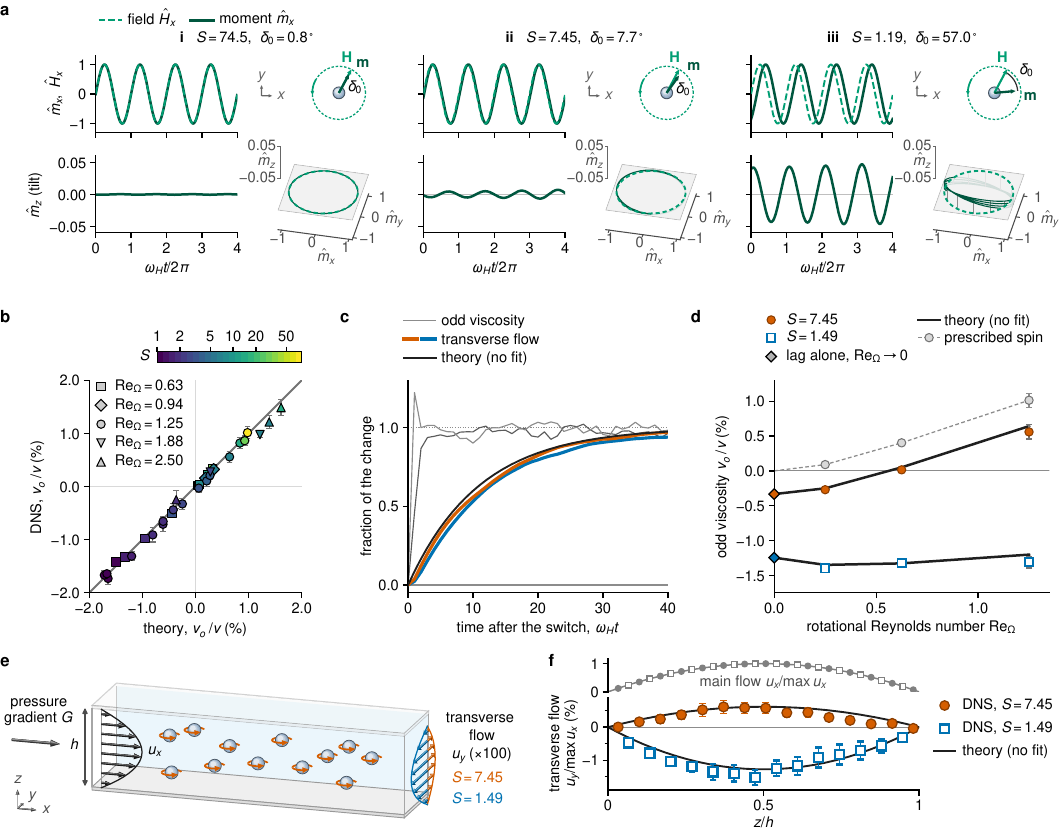}
\caption{\textbf{Magnetic-moment dynamics and field-dependent odd viscosity.}
\textbf{a},~Dynamics of the magnetic moment of an individual particle near a maximum of the probe vorticity over four field periods at $\Rey=1.25$ and $S=74.5$, $7.45$ and $1.19$ (i--iii, as in Fig.~\ref{fig:magnetic}b).
Top, the $x$ components of the unit magnetic moment $\hat m_x$ (solid) and field $\hat H_x$ (dashed), illustrating the in-plane lag $\delta_0$ of the moment behind the field.
Bottom, the out-of-plane tilt $\hat m_z$ (left) and the spatial trajectory of the magnetic moment (right, vertical scale exaggerated; dashed circle, field trajectory).
As the field weakens (smaller $S$), the magnetic moment develops a larger phase lag, and the weaker magnetic restoring torque allows the fluid vorticity to tilt the moment further out of the field plane, while the particle's rotation remains locked to the rotating field.
\textbf{b},~Normalized odd viscosity $\nu_o/\nu$ from DNS compared with the theory (no fit), equation~(\ref{eq:magnetic}), for all magnetically locked cases, spanning $\Rey=0.63$--$2.50$ (symbols) and $S=1.05$--$74.5$ (color).
The theory captures both positive and negative odd viscosities using the prescribed-spin coefficient $C$ measured independently at the corresponding $\Rey$ and the theoretically calculated coefficients $c_1$ and $c_2$ (Appendix~\ref{app:magnetic}).
The diagonal line indicates equality.
\textbf{c},~Response to the field switches in Fig.~\ref{fig:outlook}b, normalized by the steady-state change.
The odd viscosity (gray; Appendix~\ref{app:temporal}) adjusts rapidly, whereas the transverse flow (orange, switched to $S=7.45$; blue, to $S=1.49$) relaxes on the viscous time scale.
Black line, theory (no fit), $1-\ee^{-t/\tau_f}$, with $\tau_f=1/(\nu_eq^2)$ and $\nu_e$ obtained from steady simulations.
\textbf{d},~Odd viscosity as fluid inertia decreases toward the Stokes limit at $S=7.45$ (circles) and $1.49$ (squares).
Black lines, theory (no fit), equation~(\ref{eq:magnetic}) with $C$ from prescribed-spin simulations (gray circles); diamonds, magnetic-lag contribution alone, which sustains odd viscosity as $\Rey\to0$.
\textbf{e},~Pressure-driven flow between no-slip walls normal to the spin axis develops a transverse component $u_y=(\nu_o/\nu_e)u_x$.
\textbf{f},~Main and transverse velocity profiles in the simulations, normalized by $\max u_x$, for $S=7.45$ and $1.49$ in a channel of height $h=44a$.
Solid lines, theory (no fit) with odd viscosity obtained independently from the periodic probe flow; gray line, parabolic profile.
$\phi=1.7\,\%$ throughout; $qa=0.33$ in \textbf{a}--\textbf{d}; $\Rey=1.25$ in \textbf{e,f}.
Error bars indicate one standard error.}
\label{ed:magnetic}
\end{figure*}

For $S=mH/(\xi_r\omega_H)>1$, where $\xi_r=8\pi\eta a^3$ is the rotational drag coefficient of a sphere, the particle rotation locks to the rotating magnetic field with frequency $\omega_H$. At Stokes order, the magnetic and viscous torques balance at every instant. In the quiescent liquid case, both torques act along the field rotation axis, and their balance reduces to $mH\sin\delta_0=\xi_r\omega_H$, giving a constant phase lag $\sin\delta_0=1/S$.
With the probe flow of Fig.~\ref{fig:intro}a, the rotational dynamics of the particle are governed by the torque balance and rigid-body kinematics,
\begin{equation}
\begin{aligned}
\xi_r(\vect\Omega_p-\vect\Omega_f)
&=mH\,\hat{\vect m}\times\hat{\vect H},\\
\partial_t\hat{\vect m}
&=\vect\Omega_p\times\hat{\vect m},
\end{aligned}
\label{eq:rotor}
\end{equation}
where $\vect\Omega_p$ is the angular velocity of the particle, $\hat{\vect H}=\vect H/H$ and $\vect\Omega_f=\vect\omega_\perp/2$, with $\vect\omega_\perp=\dot\gamma\yhat$ the vorticity of the local shear, which is perpendicular to the spin axis.
Unlike a particle with prescribed spin, a magnetic particle can rotate freely about its magnetic moment, because the magnetic field exerts no torque along that axis. Rotation induced by the fluid vorticity that tilts the moment out of the field plane, however, is resisted by a magnetic restoring torque.

Combining the torque balance with the rigid-body kinematics in equation~(\ref{eq:rotor}) gives the evolution equation for the magnetic moment. Taking its $z$ component and retaining only terms linear in the shear rate yields
\begin{equation}
\partial_t\hat m_z+\omega_H\cot\delta_0\,\hat m_z
=-\tfrac12\vect\omega_\perp\cdot(\zhat\times\hat{\vect m}^{(0)}),
\label{eq:tilt}
\end{equation}
where $\hat{\vect m}^{(0)}$ is the unit moment without the probe flow, which rotates in the $x$--$y$ plane at the lag $\delta_0$ behind the field.

The magnetic restoring torque brings the tilted moment back toward the field plane at a relaxation rate $mH\cos\delta_0/\xi_r=\omega_H\cot\delta_0$.
For a field pointing along $\xhat$ at $t=0$, the steady periodic solution is
\begin{equation}
\hat m_z=-\frac{\dot\gamma}{2S\omega_H}
\cos(\omega_Ht-2\delta_0).
\label{eq:osci-tilt}
\end{equation}
The tilt amplitude increases as the field weakens. Its phase shift of $2\delta_0$ relative to the field has two origins: the magnetic moment lags the field by $\delta_0$, and the finite relaxation time of the tilt introduces a further phase lag of $\delta_0$.

\paragraph*{Magnetic-lag contribution.}
The tilted magnetic moment produces a transverse magnetic torque,
$mH\hat m_z\,\zhat\times\hat{\vect H}$.
Averaging over a field period gives
\begin{equation}
\langle\vect T_{m,\perp}\rangle
=-\frac{\xi_r}{4}\big[
\cos2\delta_0\,\vect\omega_\perp
+\sin2\delta_0\,\zhat\times\vect\omega_\perp
\big].
\label{eq:meantorque}
\end{equation}
Without lag, the mean transverse torque opposes the local fluid rotation.
A finite lag rotates this torque away from the direction opposing the fluid vorticity by an angle $2\delta_0$ about the spin axis.
In the Stokes limit, the particle passes this torque to the liquid, $\xi_r(\langle\vect\Omega_{p,\perp}\rangle-\tfrac12\vect\omega_\perp)=\langle\vect T_{m,\perp}\rangle$, which for $\vect\omega_\perp=\omega_y\yhat$ gives the mean relative rotation of equation~(\ref{eq:rotation}).
The resulting transverse torque density $n_p\langle\vect T_{m,\perp}\rangle$ has the component $\ell_x=\tfrac32\phi\eta\,\omega_y\sin2\delta_0$ perpendicular to the fluid vorticity, which enters $\Sigma_{yz}$ as $\tfrac12\ell_x$ (equation~(\ref{eq:stressmap})) and gives
\begin{equation}
\Delta\nu_o^{\rm lag}
=-\frac34 c_1\phi\nu\sin2\delta_0.
\end{equation}
This contribution requires neither fluid nor particle inertia.

In the long-wavelength limit, $c_1=1$.
At finite $qa$, two effects must be accounted for: the particle samples the spatially varying vorticity over its volume, and transfers the torque to the liquid through forces distributed over its surface.
Each introduces a factor $\Phi=3j_1(qa)/qa$, where $j_1$ is the spherical Bessel function of order one, giving $c_1=\Phi^2$ (Supplementary Information).

\paragraph*{Inertial corrections.}
The additional rotational freedom of magnetic particles also modifies the inertial contributions derived for the prescribed-spin case.
At first order in $\Rey$, we calculate three corrections from the particle-scale dynamics (Supplementary Information).

First, the rotational inertia of the particle and the liquid it entrains delays the shear-induced transverse rotation.
Second, the magnetic field cannot balance the component of the torque arising from swirl--strain coupling along the magnetic moment. This component instead drives rotation about the moment, reducing the external torque contribution to odd viscosity.
Third, the flow generated by the shear-induced rotation couples with the swirl of the base spin, modifying both the resulting Reynolds stress and the stresslet.
We calculate these three corrections analytically and combine them into the coefficient $c_2$ (Supplementary Information).
The field-strength-dependent part of each correction is proportional to $1-\cos2\delta_0=2/S^2$.
Accounting for the finite $qa$ gives
\begin{equation}
c_2=3\mathcal I\Phi^2+\frac98\Phi\Theta,
\end{equation}
where $\mathcal I=1/3+\rho_p/(15\rho_f)$ accounts for the rotational inertia of the liquid and the particle, and
\begin{equation}
\Theta=qa\int_{qa}^\infty\frac{j_0(s)}{s^2}\,\mathrm ds
\end{equation}
is the finite-wavelength correction to the inertial torque, with $j_0$ the spherical Bessel function of order zero.
In the long-wavelength limit, $\Phi,\Theta\to1$, giving $c_2=93/40$ for neutrally buoyant spheres. At $qa=0.327$, $c_1=0.98$ and $c_2=2.02$.

\paragraph*{Validation of the magnetic response.}
In the simulations, $S$ is defined with the rotational drag of the numerical sphere, $\kappa\xi_r$ with $\kappa=1.068$, measured independently  from simulations (Supplementary Information).
The measured phase lag satisfies $\sin\delta_0=1/S$ to within 0.02, and only magnetically locked cases are considered.
In the strong-field limit, the odd viscosity approaches that of particles with prescribed spin.
The theoretical predictions are in good agreement with all 31 locked cases, as shown in Fig.~\ref{ed:magnetic}b. The difference between the magnetic and prescribed-spin odd viscosities, evaluated at the same probe amplitude, remains unchanged within the statistical uncertainty when the probe amplitude is increased from $U_1$ to $4U_1$, for both $S=7.45$ and $1.49$. This supports the linear-response description of the magnetic contribution over the range of probe amplitudes used here.

\begin{figure*}[tp]
\centering
\includegraphics[scale=\figscale]{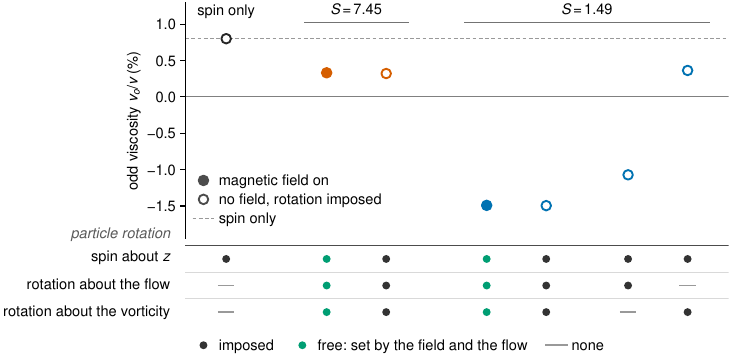}
\caption{\textbf{Prescribed mean particle rotation reproduces the transverse response of magnetic suspensions.}
Odd viscosity $\nu_o/\nu$ of suspensions containing magnetic particles (filled symbols) and non-magnetic particles with prescribed rotation (open symbols), at $S=7.45$ (orange) and $1.49$ (blue).
The table indicates which components of the particle rotation are prescribed (black), freely responding to the field and the flow (green), or absent (dash); the imposed rotations about the flow direction and the vorticity are the mean rotations of the magnetic particles at the same height (Appendix~\ref{app:magnetic}).
Prescribing all three angular velocity components reproduces the odd viscosity of the magnetic suspension at both field strengths.
At $S=1.49$, adding only $\Omega_{p,x}$ to the base spin reverses the odd viscosity, whereas adding only $\Omega_{p,y}$ reduces it relative to the spin-only case (black circle and dashed line).
$\phi=1.7\,\%$, $qa=0.33$, $\Rey=1.25$, and the probe amplitude are kept the same throughout all the cases.
Error bars (one standard error) are smaller than the symbols.
}
\label{ed:rotation}
\end{figure*}

\paragraph*{Field-free control simulations.}
To test whether the mean particle rotation is sufficient to account for the transverse response, we perform field-free control simulations corresponding to the magnetic suspensions at $S=7.45$ and $1.49$ ($\Rey=1.25$, with the same probe flow).
The angular velocity of each particle is prescribed as $\vect\Omega_p=\omega_H\zhat+\langle\vect\Omega_{p,\perp}\rangle(z_p)$, where $z_p$ is the height of the particle center and $\langle\vect\Omega_{p,\perp}\rangle(z)$, proportional to the local probe vorticity, is the spatial profile of the mean transverse angular velocity obtained from the corresponding magnetic simulation (Supplementary Information).
This prescription retains the spatial variation of the shear-induced rotation but removes its temporal oscillations and fluctuations. The prescribed rotation axes deviate from the base spin axis by at most $2.5^\circ$ and $5.6^\circ$ for the reference cases at $S=7.45$ and $1.49$, respectively.
For comparison, uniformly tilting the prescribed spins by $5.6^\circ$ at fixed angular speed would reduce the leading-order odd viscosity by a factor of only $\cos5.6^\circ=0.995$ (see Appendix~\ref{app:theory}).
The field-free simulations reproduce the transverse response of the magnetic suspensions at both field strengths (Fig.~\ref{ed:rotation} and Supplementary Information).

For the reference case at $S=1.49$, prescribing only the additional rotation about the flow direction is sufficient to reverse the transverse response, whereas prescribing only the rotation about the vorticity direction only weakens it without reversing its sign.
These results confirm that the spatially varying mean particle rotation is sufficient to reproduce the transverse response of the magnetic suspensions under the conditions considered here.

\paragraph*{Magnetic sensing of vorticity.}
The oscillatory tilt of the magnetic moment provides a way of sensing the local fluid vorticity.
For an arbitrary in-plane vorticity
$\vect\omega_\perp=\omega_x\xhat+\omega_y\yhat$,
the steady periodic solution of equation~(\ref{eq:tilt}) is
\begin{equation}
\hat m_z(t)=\frac{
\omega_x\sin(\omega_Ht-2\delta_0)
-\omega_y\cos(\omega_Ht-2\delta_0)}
{2S\omega_H}.
\end{equation}
Its amplitude and phase therefore encode the magnitude and direction of the in-plane vorticity, respectively.

The measurement principle is simple: the driving magnetic field provides a known rotation frequency and phase, and $S$ and $\delta_0$ are determined in advance from the field and particle properties or by calibration.
The only time-dependent particle signal required is the out-of-plane component of the magnetic moment, $\hat m_z(t)$.
The two vorticity components can then be recovered by demodulating this signal at the field frequency,
\begin{equation}
\begin{aligned}
\omega_x &= 4S\omega_H
\langle\hat m_z\sin(\omega_Ht-2\delta_0)\rangle,\\
\omega_y &= -4S\omega_H
\langle\hat m_z\cos(\omega_Ht-2\delta_0)\rangle,
\end{aligned}
\end{equation}
where the averages are taken over complete field periods.

For the sinusoidal probe $u_x=U\cos qz$ considered in this work, the predicted spatial and temporal variations of the magnetic tilt agree with the simulations (Fig.~\ref{fig:outlook}e).
At $\Rey=0.63$, the reconstructed vorticity agrees with that of the probe flow to within about $6\,\%$ across six field strengths ($S=1.19$--$29.8$), without fitting (Fig.~\ref{fig:outlook}f).

Experimentally, the oscillating out-of-plane magnetization could be detected using a pickup coil aligned with the field rotation axis (Fig.~\ref{fig:outlook}d).
The oscillating magnetization induces a voltage $V(t)$ in the coil through electromagnetic induction.
Once calibrated in amplitude and phase, this voltage signal can be demodulated to recover the in-plane vorticity averaged over the sensing region.
As this measurement requires no optical access, it offers a route to probing flows even in opaque liquids.

\section{Temporal control of odd viscosity}\label{app:temporal}

To examine how rapidly odd viscosity and the resulting flow respond to changes in the magnetic field, we perform a field-switching simulation starting from the same initial conditions as the steady-field simulation at $S=7.45$.
The field strength is first changed at $t=100/\omega_H$ and subsequently alternates between $S=1.49$ and $S=7.45$ every $50/\omega_H$ (Fig.~\ref{fig:outlook}b).

For the sinusoidal probe mode of wavenumber $q$, driven along $x$, the $y$ component of equation~(\ref{eq:oddns}) contains no applied force and gives
\begin{equation}
\partial_t u_y=\nu_o q^2u_x-\nu_e q^2u_y.
\label{eq:time_dependent_me}
\end{equation}
For each single mode, $u_x$ and $u_y$ have the same profile, so their ratio is the ratio of their amplitudes (Fig.~\ref{fig:outlook}b). Rearranging and assuming an approximately constant streamwise velocity amplitude gives
\begin{equation}
\frac{\nu_o}{\nu_e}
=\frac{u_y}{u_x}
+\frac{1}{\nu_eq^2}
\partial_t\left(\frac{u_y}{u_x}\right).
\end{equation}

The adjustment of odd viscosity involves particle-scale dynamics, characterized by the magnetic relaxation time $\tau_m=\tan\delta_0/\omega_H$, the viscous diffusion time $\tau_\nu=a^2/\nu$, and the particle rotational relaxation time $\tau_I=I_p/\xi_r$.
For neutrally buoyant spheres, $\tau_I=\tau_\nu/15$.
These time scales can be much shorter than the viscous relaxation time of the macroscopic flow, $\tau_f=1/(\nu_eq^2)$, particularly when $qa\ll1$ and the particles remain sufficiently far from the locking threshold.

To compare the responses, we normalize each quantity $X$ as $(X-X_{\rm old})/(X_{\rm new}-X_{\rm old})$, where $X_{\rm old}$ and $X_{\rm new}$ are obtained from the steady simulations at the field strengths before and after switching, respectively.
The simulations confirm that odd viscosity adjusts on a much shorter time scale than the transverse flow (Fig.~\ref{ed:magnetic}c).

In the limit of well-separated time scales, the adjustment of odd viscosity can be treated as instantaneous on the flow time scale.
At the new steady state, the transverse momentum balance gives
$\nu_o^{\rm new}q^2u_x=\nu_eq^2u_y^{\rm new}$.
Substituting this relation into the time-dependent momentum equation~(\ref{eq:time_dependent_me}) gives
\begin{equation}
\partial_t(u_y-u_y^{\rm new})
=-\nu_eq^2(u_y-u_y^{\rm new}).
\end{equation}
Solving this equation with the initial condition $u_y(0)=u_y^{\rm old}$ gives
\begin{equation}
u_y(t)=u_y^{\rm new}
+(u_y^{\rm old}-u_y^{\rm new})\ee^{-t/\tau_f},
\end{equation}
where $\tau_f=1/(\nu_eq^2)$ is the viscous relaxation time and $t$ is the time elapsed since switching.
The normalized flow response is therefore
\begin{equation}
\frac{u_y(t)-u_y^{\rm old}}
{u_y^{\rm new}-u_y^{\rm old}}
=1-\ee^{-t/\tau_f}.
\end{equation}
Using the viscosities measured in the corresponding steady simulations, this prediction captures the simulated flow response (Fig.~\ref{fig:outlook}b and Fig.~\ref{ed:magnetic}c).

\section{Channel flow}\label{app:channel}

To test whether the odd viscosity measured in Kolmogorov flow can predict the response in a different flow geometry, we simulate a pressure-driven channel with walls normal to the particle spin axis (Fig.~\ref{ed:magnetic}e).
The channel is periodic in $x$ and $y$ with period $16a$ and has a wall separation of $h=44a$.
A uniform body force drives the flow along $\xhat$, with no forcing along $\yhat$.
Each simulation lasts $2400$ viscous times.

The steady momentum balance along $\yhat$ reads
\begin{equation}
\partial_z\Sigma_{yz}=0,
\qquad
\Sigma_{yz}=\rho_f
\left(\nu_e\partial_zu_y-\nu_o\partial_zu_x\right).
\end{equation}
For spatially uniform transport coefficients, integrating across the channel and imposing no slip at both walls gives $\Sigma_{yz}=0$.
The odd stress generated by the streamwise shear is therefore balanced by the viscous stress of the transverse flow, yielding $u_y=\frac{\nu_o}{\nu_e}u_x$.
If side walls block the transverse flow, the transverse momentum balance is closed instead by a uniform pressure gradient, the hydrodynamic analog of a Hall voltage: $\partial_yP=(\nu_o/\nu_e)G$ for a flow driven by $-\partial_xP=G$.
Unlike the single Fourier mode of Kolmogorov flow, the parabolic channel profile contains multiple spatial modes.
To account for the wavelength dependence of odd viscosity, we decompose the channel flow into sine modes and calculate a correction factor $K$ based on $C(qa)$ (Supplementary Information).
The predicted transverse flow is then given by $u_y=K\frac{\nu_o}{\nu_e}u_x$, where $\nu_o$ is obtained independently from the Kolmogorov flow at $qa=0.327$, and $\nu_e$ is determined from the curvature of the streamwise velocity profile.

The predictions capture both the magnitude and the direction of the transverse flow without refitting the odd viscosity (Fig.~\ref{ed:magnetic}f).

\section{Spatial control of odd viscosity}\label{app:spatial}

Can regions of opposite odd viscosity coexist within the same flowing liquid? To explore this possibility, we divide the suspension into two regions with different magnetic field strengths, corresponding to opposite signs of odd viscosity without reversing the particle spin (Fig.~\ref{fig:outlook}c).
Each particle experiences the field strength at its current position. Magnetic forces arising from field gradients at the region boundaries are omitted to isolate the hydrodynamic effect.

Although odd viscosity is controlled locally, momentum is transported across the entire suspension. In the absence of transverse forcing, the steady momentum balance requires the total transverse shear stress, $\eta_e\partial_z u_y-\eta_o\partial_z u_x$, to be uniform across the suspension.
By placing the region boundaries at nodes of the periodic probe flow, we allow each region to develop its own transverse response, $u_y=(\nu_o/\nu_e)u_x$, while maintaining velocity and stress continuity across the boundaries.

Remarkably, the transverse flow in both regions is captured by the odd viscosities measured independently  from simulations of uniform suspensions at the corresponding field strengths, without further fitting (Fig.~\ref{fig:outlook}c).
This demonstrates that odd viscosity can be controlled locally within a continuous liquid, allowing neighboring regions to redirect momentum in opposite directions.

\section{Approach to the colloidal limit}\label{app:colloidal}

The two inertial contributions to odd viscosity in equation~(\ref{eq:magnetic}) scale with the rotational Reynolds number $\Rey=\omega_Ha^2/\nu$, whereas the magnetic-lag contribution survives in the absence of inertia.
At fixed $S>1$, the theory therefore predicts
\begin{equation}
\lim_{\Rey\to0}\frac{\nu_o}{\nu}
=-\frac34 c_1\phi\sin2\delta_0.
\end{equation}
This limit is particularly relevant to colloidal suspensions, where fluid inertia is typically negligible.

To test this prediction, we reduce the rotational Reynolds number to $\Rey=0.25$ and perform simulations at two field strengths, $S=1.49$ and $7.45$.
Using the prescribed-spin coefficient $C$ measured at the same Reynolds number and probe conditions, equation~(\ref{eq:magnetic}) captures the measured odd viscosity at both field strengths (Fig.~\ref{ed:magnetic}d).

Remarkably, at $S=7.45$, the odd viscosity changes from positive at $\Rey=1.25$ to negative at $\Rey=0.25$.
As inertia becomes weaker, magnetic lag dominates the response and reverses the transverse flow, while the direction of particle spin remains unchanged.

\section{Estimates for experiments}\label{app:experiments}

The two mechanisms, inertial coupling and magnetic lag, identified in this work operate at different particle scales.
For magnetic spheres of radius $a=0.5$\,mm suspended in water ($\nu=10^{-6}$\,m$^2$\,s$^{-1}$), a rotation rate of only $4$\,rad\,s$^{-1}$ (less than one revolution per second) gives a rotational Reynolds number of unity.
At a particle volume fraction of $3\,\%$, equation~(\ref{eq:712}) predicts $\nu_o/\nu\approx1.7\,\%$ for prescribed spin.

The magnetic-lag mechanism, by contrast, does not require fluid inertia and therefore extends to much smaller particles.
In the long-wavelength and negligible-inertia limits, equation~(\ref{eq:magnetic}) predicts a maximum magnitude of odd viscosity at $S=\sqrt2$, where
\begin{equation}
\frac{\nu_o}{\nu}=-\frac34\phi.
\end{equation}
Extrapolating the dilute theory to $\phi=0.1$ gives a flow deflection of a few degrees against the direction of particle spin.

The odd viscosity could be measured either through the transverse flow in a pressure-driven channel or directly through the transverse shear stress, $\Sigma_{yz}=-\eta_o\partial_zu_x$, on plates normal to the spin axis in a cross rheometer with a biaxial force sensor~\cite{Blanc2023}.
The magnetic interactions between particles can be reduced as discussed above.
For colloidal particles, the magnetic coupling energy must also be sufficiently large compared with the thermal energy ($mH\gg k_BT$) to suppress Brownian rotational fluctuations and maintain synchronization with the rotating field.

\bibliography{references}

\onecolumngrid
\clearpage
\setcounter{equation}{0}
\setcounter{figure}{0}
\setcounter{table}{0}
\renewcommand{\theequation}{S\arabic{equation}}
\renewcommand{\thefigure}{\arabic{figure}}
\renewcommand{\thetable}{\arabic{table}}
\renewcommand{\figurename}{Supplementary Fig.}
\renewcommand{\tablename}{Supplementary Table}
\renewcommand{\theHequation}{S\arabic{equation}}
\renewcommand{\theHfigure}{S\arabic{figure}}
\renewcommand{\theHtable}{S\arabic{table}}
\renewcommand{\arraystretch}{1.15}
\setlength{\emergencystretch}{2em}
\allowdisplaybreaks

\begin{center}
{\large\bfseries Supplementary Information for\\[2pt] Making Fluids Odd}
\end{center}

\vspace{2ex}
\noindent\textbf{Contents}\par\vspace{1ex}
\noindent Supplementary Note~\ref{sn:stress}: From microscopic stresses to odd viscosity\dotfill\pageref{sn:stress}\par
\noindent Supplementary Note~\ref{sn:fix}: Fluid-inertial origin of odd viscosity\dotfill\pageref{sn:fix}\par
\noindent Supplementary Note~\ref{sn:qa}: Wavelength dependence of odd viscosity\dotfill\pageref{sn:qa}\par
\noindent Supplementary Note~\ref{sn:mag}: Odd viscosity of magnetically driven particles\dotfill\pageref{sn:mag}\par
\noindent Supplementary Note~\ref{sn:channel}: Transfer of odd viscosity across flow geometries\dotfill\pageref{sn:channel}\par
\noindent Supplementary Note~\ref{sn:control}: Spatial control of odd viscosity\dotfill\pageref{sn:control}\par
\noindent Supplementary Note~\ref{sn:sim}: Simulation details\dotfill\pageref{sn:sim}\par
\vspace{2ex}

\suppnote{From microscopic stresses to odd viscosity}\label{sn:stress}
The transverse flow observed in Fig.~1 of the main text originates from momentum transfer between spinning particles and the surrounding liquid. Here we establish the macroscopic constitutive relation and identify the microscopic stresses that determine its odd viscosity. We first write the momentum balance of the suspension and the constitutive law allowed by symmetry, and then split the suspension stress into the contributions of the liquid and the particles.
We then extend the result to other flows and spin directions, and finally use the force balance on a freely translating particle to separate odd viscosity from odd friction.

\subsection*{Macroscopic momentum balance}

We distinguish two kinds of velocity fields.
The microscopic velocity $\vect v$ resolves the liquid motion and the rigid-body motion of each particle, as in the simulations.
The mean velocity $\vect u$, the velocity used in equation~(1) of the main text, describes the suspension as a continuum; for the flows considered here, which are statistically homogeneous in $x$ and $y$, it is the plane average defined below.
Both velocities are measured in the laboratory frame, except in the single-particle calculations of Supplementary Notes~\ref{sn:fix}--\ref{sn:mag}, which describe the flow around a particle in a non-rotating frame that translates with it.
In the liquid, $\vect v$ obeys the incompressible Navier--Stokes equations,
\begin{equation}
\rho_f(\partial_t\vect v+\vect v\cdot\nabla\vect v)
=\nabla\cdot\tens\sigma+\vect f,
\qquad \nabla\cdot\vect v=0.
\label{seq:n1-ns}
\end{equation}
Here $\tens\sigma=-p\tens I+\eta[\nabla\vect v+(\nabla\vect v)^{\mathsf T}]$ is the stress in the liquid, where $p$ is the pressure of the liquid, $\rho_f$ is the liquid density, and $\eta=\rho_f \nu$, with $\eta$ and $\nu$ the liquid dynamic and kinematic viscosities, respectively.
The probe force per unit volume is
$\vect f=\rho_fF\cos(qz)\,\hat{\vect e}$,
where $\hat{\vect e}$ denotes the forcing direction perpendicular to the particle spin axis $\hat{\vect z}$.
Inside a particle (whose parameters are denoted by the subscript $p$), the velocity is that of a rigid body, $\vect v=\vect U_p+\vect\Omega_p\times\vect r$, where $\vect r$ is measured from the particle center.

To obtain the momentum balance of the suspension, we combine the linear momentum equations of the liquid and particles and average over planes perpendicular to the spin axis.
Averaged over such a plane, which cuts through the liquid and the particles, the microscopic velocity gives the mean velocity, $\vect u=\avg{\vect v}_{xy}$.
Because this average involves no averaging along $z$, $\vect u$ is defined at every $z$ for any probe wavelength; the finite size of the particles then appears as a dependence of the odd viscosity on $q$ (Supplementary Note~\ref{sn:qa}).
We write $\vect v=\vect u+\vect u'$, so that $\avg{\vect u'}_{xy}=0$.
In the liquid, $\vect u'$ is the disturbance flow created by the particles; inside a particle, it is the rigid-body velocity relative to the mean flow.
Mass conservation allows the convective momentum flux to be written in terms of $\rho v_i v_j$, where $\rho=\rho_f$ in the liquid and $\rho=\rho_p$ in the particles.
Periodicity eliminates derivatives along $x$ and $y$ upon plane averaging.
For the probe flow, $u_z=0$ and the mean mass flux along $z$ vanishes, so $\avg{\rho v_iv_z}_{xy}=\avg{\rho u_i'u_z'}_{xy}$.
The latter enters the suspension stress with a minus sign when the convective flux is moved to the stress side of the momentum balance:
\begin{equation}
\Sigma_{ij}=\avg{\sigma_{ij}}_{xy}-\avg{\rho u_i'u_j'}_{xy}.
\label{seq:n1-Sigma}
\end{equation}
At the continuum scale, we incorporate the force dipoles associated with externally applied couples into the mechanical stress, rather than treating them as a separate force density (see the torque balance below).
The plane-averaged in-plane momentum equations are then
\begin{equation}
\partial_t\avg{\rho v_x}_{xy}=\partial_z\Sigma_{xz}+f_x,
\qquad
\partial_t\avg{\rho v_y}_{xy}=\partial_z\Sigma_{yz}+f_y.
\label{seq:n1-balance}
\end{equation}
For neutrally buoyant particles, $\avg{\rho\vect v}_{xy}=\rho_f\vect u$.
When the probe acts along $x$, $f_y=0$, so a transverse flow can arise only through the transport of transverse momentum by the stress $\Sigma_{yz}$.

\subsection*{Symmetry and the odd-viscous constitutive law}

We consider the steady linear response of a statistically homogeneous suspension with rotational symmetry about the spin axis $\zhat$.
For weak flows whose velocity gradients vary slowly on the particle scale, the shear stresses can be expressed in terms of the gradients of the mean velocity,
\begin{equation}
\begin{pmatrix}
\Sigma_{xz}\\
\Sigma_{yz}
\end{pmatrix}
=
\rho_f
\begin{pmatrix}
\nu_e&\nu_o\\
-\nu_o&\nu_e
\end{pmatrix}
\begin{pmatrix}
\partial_zu_x\\
\partial_zu_y
\end{pmatrix},
\label{seq:n1-const}
\end{equation}
where $\nu_e$ and $\nu_o$ are the even and odd kinematic viscosities of the suspension, respectively. Equation~(\ref{seq:n1-const}) describes the shear-dependent part of the stress; its two coefficients characterize the response parallel and perpendicular to the shear.

Under the reflection $y\to-y$, the $y$ components of the shear and stress change sign while their $x$ components remain unchanged.
The axial spin also reverses, so the constitutive relation requires $\nu_e(-\Omega)=\nu_e(\Omega)$ and $\nu_o(-\Omega)=-\nu_o(\Omega)$ for prescribed spin.
Without spin, mirror symmetry requires $\nu_o=0$, consistent with Fig.~1c of the main text.
The odd-viscous stress $\tens\Sigma^o$, the part of equation~(\ref{seq:n1-const}) proportional to $\nu_o$, does not directly dissipate energy.
Its contribution to the rate of work is
\begin{equation}
\Sigma^o_{xz}\partial_zu_x
+\Sigma^o_{yz}\partial_zu_y
=
\rho_f\nu_o
\left(
\partial_zu_y\partial_zu_x
-\partial_zu_x\partial_zu_y
\right)=0.
\end{equation}
The divergence of the odd stress gives the force density
$\eta_o\partial_z^2(\vect u\times\zhat)$
in equation~(1) of the main text, where $\eta_o=\rho_f\nu_o$.

For a steady sinusoidal probe, we write the mean velocity and the force per unit mass as the real parts of
$\vect u=\vect U\ee^{\ii qz}$
and
$\vect f/\rho_f=\vect F\ee^{\ii qz}$, respectively. Substituting these into equations~(\ref{seq:n1-balance}) and~(\ref{seq:n1-const}) and using $\partial_z^2\vect u=-q^2\vect u$ gives
\begin{equation}
\vect F
=q^2\left(
\nu_e\vect U-\nu_o\zhat\times\vect U
\right)
=\tens R\vect U,
\label{seq:n1-R}
\end{equation}
where $\tens R$ is the resistance matrix introduced in Appendix~\ref{app:measure}. Rotational symmetry requires $R_{xx}=R_{yy}$ and $R_{xy}=-R_{yx}$.
Reflection symmetry under $z\to-z$, which leaves the axial spin unchanged, requires $\tens R(-q)=\tens R(q)$. Since the physical velocity and force fields are real, $\tens R(-q)=\tens R(q)^*$. Together, these relations require the coefficients to be real.
Thus $\nu_o=\Re(R_{xy}-R_{yx})/(2q^2)$ and $R^o=\nu_oq^2$.

For a probe along $x$, the $y$ component of equation (\ref{seq:n1-R}) gives
$u_y=(\nu_o/\nu_e)u_x$: the viscosity ratio determines the flow deflection. At finite $qa$, the same resistance matrix defines a wavenumber-dependent odd viscosity $\nu_o(q)$ (Supplementary Note~\ref{sn:qa}).

\subsection*{Microscopic origin of the suspension stress}
To identify the microscopic origin of odd viscosity, we separate the mechanical stress ($A$) and Reynolds stress ($B$) of equation~(\ref{seq:n1-Sigma}) into their liquid and particle contributions.
Following Batchelor's volume-averaging approach~\cite{Batchelor1970,Brenner1970}, we average over a representative volume $\mathcal V$ containing many particles and small compared with the probe wavelength.
In the long-wavelength limit, this gives the local coarse-grained stress
\begin{equation}
\begin{aligned}
\Sigma_{ij}={}&
\underbrace{\frac1{\mathcal V}\int_{\mathcal V_f}\sigma_{ij}\,\dd V}_{A_{1,ij}}
+\underbrace{n_p\Big\langle\int_{V_p}\sigma_{ij}\,\dd V\Big\rangle}_{A_{2,ij}}\\[4pt]
&+\underbrace{\left(-\frac{\rho_f}{\mathcal V}\int_{\mathcal V_f}u_i'u_j'\,\dd V\right)}_{B_{1,ij}}
+\underbrace{\left(-\rho_p n_p\Big\langle\int_{V_p}u_i'u_j'\,\dd V\Big\rangle\right)}_{B_{2,ij}},
\end{aligned}
\label{seq:n1-four}
\end{equation}
where $A_1$ and $B_1$ refer to the liquid, and $A_2$ and $B_2$ to the particles.
Here $\mathcal V_f$ is the liquid region, $V_p=4\pi a^3/3$ the volume of a sphere of radius $a$, $n_p=\phi/V_p$ the particle number density at the volume fraction $\phi$, and the brackets in the particle terms denote an average over the particles.
We now evaluate the four contributions in the dilute, linear-response limit.

\paragraph*{A1: Mechanical stress in the liquid.}
Averaging the Newtonian stress gives $A_{1,ij}=-\avg p\delta_{ij}+2\eta E_{ij}$, where $\avg p=\mathcal V^{-1}\int_{\mathcal V_f}p\,\dd V$ and $\tens E=[\nabla\vect u+(\nabla\vect u)^{\mathsf T}]/2$ is the strain rate of the mean flow.
The strain rate of the microscopic velocity vanishes inside the rigid particles, and the microscopic velocity is continuous across their surfaces, so its average over $\mathcal V$ equals the strain rate of the mean flow.
This term is therefore the ordinary viscous stress of the liquid and does not directly generate an odd viscosity.

\paragraph*{A2: Mechanical stress inside the particles.}
Although the internal stress of a rigid particle is not known pointwise, its volume integral can be related to the forces acting on the particle.
Using the particle momentum balance and the identity $\sigma_{ij}=\partial_k(\sigma_{ik}r_j)-r_j\partial_k\sigma_{ik}$ gives
\begin{equation}
\int_{V_p}\sigma_{ij}\,\dd V
=\oint_{r=a}(\tens\sigma\cdot\hat{\vect r})_i\,r_j\,\dd A
+\int_{V_p}f_i r_j\,\dd V
-\rho_p\int_{V_p}\frac{\dd v_i}{\dd t}\,r_j\,\dd V,
\label{seq:n1-interior}
\end{equation}
where $\tens\sigma\cdot\hat{\vect r}$ is the traction exerted by the liquid on the particle, $\vect f$ is the probe load per unit volume, and $\dd\vect v/\dd t$ is the material acceleration.
Here $\tens\sigma$ inside the particle denotes the effective mechanical stress in equation~(\ref{seq:n1-Sigma}), with the externally applied pure couple incorporated in the stress. The moment of that couple is fixed by angular-momentum balance below.
The three terms on the right are the moments of the surface traction, the probe load and the inertial force, respectively.

The traction moment consists of an isotropic part (absorbed into the pressure), a symmetric trace-free part (the stresslet) and an antisymmetric part (the hydrodynamic torque).
The stresslet is
\begin{equation}
\mathsf S_{ij}=\oint_{r=a}
\left[\frac12\big(r_i(\tens\sigma\cdot\hat{\vect r})_j+r_j(\tens\sigma\cdot\hat{\vect r})_i\big)
-\frac13\delta_{ij}\,\vect r\cdot\tens\sigma\cdot\hat{\vect r}\right]\dd A.
\end{equation}
It measures a symmetric force dipole at the particle surface and can be nonzero even for a force-free particle.
The antisymmetric part of the traction moment is $-\tfrac12\epsilon_{ijk}T^{\rm hyd}_k$, where $\epsilon_{ijk}$ is the Levi-Civita symbol and $\vect T^{\rm hyd}=\oint_{r=a}\vect r\times(\tens\sigma\cdot\hat{\vect r})\,\dd A$.

Similarly, the probe load contributes an antisymmetric moment $-\tfrac12\epsilon_{ijk}T^{\rm load}_k$, with $\vect T^{\rm load}=\int_{V_p}\vect r\times\vect f\,\dd V$.
For a prescribed probe along $x$, the load has only an $x$ component and is independent of particle spin at a given particle position. Its symmetric moment therefore has no $yz$ component and does not contribute to the odd shear stress of a homogeneous suspension.

Differentiating the rigid-body velocity along the motion of the particle material, using $\dd\vect r/\dd t=\vect\Omega_p\times\vect r$, gives
\begin{equation}
\frac{\dd\vect v}{\dd t}
=\dot{\vect U}_p+\dot{\vect\Omega}_p\times\vect r
+\vect\Omega_p\times(\vect\Omega_p\times\vect r).
\end{equation}
The first term is the translational acceleration of the center, the second is due to the changing angular velocity, and the third is the centripetal acceleration of the material rotating about the particle axis.
Using the spherical moments $\int_{V_p}\vect r\,\dd V=0$ and $\int_{V_p}r_ir_j\,\dd V=(V_pa^2/5)\delta_{ij}$, the translational acceleration moment vanishes and the angular acceleration moment is $\tfrac12\epsilon_{ijk}\dot L_k$ (antisymmetric), where $\vect L=I_p\vect\Omega_p$ and $I_p=2\rho_pV_pa^2/5$.
The centripetal moment is symmetric:
\begin{equation}
\tens M^c=-\rho_p\int_{V_p}
[\vect\Omega_p\times(\vect\Omega_p\times\vect r)]\vect r\,\dd V
=-\frac{\rho_pV_pa^2}{5}(\vect\Omega_p\vect\Omega_p-\Omega_p^2\tens I).
\label{seq:n1-centripetal}
\end{equation}

The three antisymmetric moments of equation~(\ref{seq:n1-interior}) combine through angular-momentum balance,
$\dot{\vect L}=\vect T^{\rm hyd}+\vect T^{\rm load}+\vect T^{\rm ext}$, where $\vect T^{\rm ext}$ is the external torque (exerted by the external actuation or rotational constraint) on the particle.
Their sum is
$-\tfrac12\epsilon_{ijk}(T^{\rm hyd}_k+T^{\rm load}_k-\dot L_k)=\tfrac12\epsilon_{ijk}T^{\rm ext}_k$.
Thus the effective antisymmetric particle stress is determined by the external torque supplied to the suspension.
The centripetal moment in equation~(\ref{seq:n1-centripetal}) is accounted for below together with the momentum flux inside the particle.

\paragraph*{B1: Reynolds stress in the liquid.}
In the dilute limit, $\vect u'$ in the liquid is the sum of the disturbance flows of the individual particles.
The corresponding stress is $B_{1,ij}=-\rho_fn_p\int_{r>a}u_i'u_j'\,\dd V$ in the single-particle approximation, where $\vect u'$ is now the disturbance flow around one particle and $\vect r$ is measured from its center.
Its part that is linear in the probe contains the cross terms of the spin-driven swirl and the probe-induced disturbance.

\paragraph*{B2: Reynolds stress inside the particles.}
Inside a particle, the fluctuation relative to the local mean velocity is
\begin{equation}
\vect u'=\underbrace{\vect\Omega_p\times\vect r}_{\text{rotation}}
+\underbrace{\vect U_p-\vect u(z_p)}_{\text{slip}}
-\underbrace{[\vect u(z_p+r_z)-\vect u(z_p)]}_{\text{variation of mean flow}}.
\end{equation}
Since viscosity characterizes the linear stress response to the imposed shear, we retain only terms up to first order in the probe amplitude. The last two terms are first order in the probe amplitude for an isolated, freely translating sphere in a uniform magnetic field or with prescribed spin. Their mutual products are second order. The cross term between the slip (independent of $\vect r$) and the rotation integrates to zero because $\int_{V_p}\vect r\,\dd V=0$.
For the probe varying along the base-spin axis $\zhat$, the cross term between the mean-flow variation and the base spin about $\zhat$ also integrates to zero: the variation is constant on each slice of fixed $r_z$, whereas the rotational velocity averages to zero on that slice.
For the magnetic particle, the probe-induced transverse rotation is already first order, so its product with the mean-flow variation is second order.
Thus only the pure rotational momentum flux can contribute to the internal Reynolds stress at the order relevant here:
\begin{equation}
\tens B^{\rm rot}=-\rho_p\int_{V_p}(\vect\Omega_p\times\vect r)(\vect\Omega_p\times\vect r)\,\dd V
=\frac{\rho_pV_pa^2}{5}(\vect\Omega_p\vect\Omega_p-\Omega_p^2\tens I).
\label{seq:n1-rotation}
\end{equation}

Comparing equations~(\ref{seq:n1-centripetal}) and~(\ref{seq:n1-rotation}) gives
\begin{equation}
\tens M^c+\tens B^{\rm rot}=0.
\label{seq:n1-inertia}
\end{equation}
The mechanical stress required to sustain the internal circular motion is exactly canceled, in the coarse-grained stress, by the momentum flux of that motion.
The cancellation holds for any instantaneous angular velocity of a sphere, including the transverse rotation of magnetic particles.

Collecting the remaining contributions and absorbing isotropic particle stresses into the pressure, we obtain the long-wavelength stress in the form
\begin{equation}
\begin{aligned}
\Sigma_{ij}={}& -\avg p\delta_{ij}+2\eta E_{ij}+n_p\avg{\mathsf S_{ij}}\\
& +\frac12\epsilon_{ijk}\ell_k-\rho_fn_p\int_{r>a}u'_iu'_j\,\dd V,
\end{aligned}
\label{seq:stress}
\end{equation}
where $\avg p$ now includes the isotropic particle stresses and $\vect\ell=n_p\avg{\vect T^{\rm ext}}$ is the external torque per unit volume. In equation~(1) of the main text, all isotropic stresses are combined in the mean pressure $P$.

The external torque density contains a background contribution $\vect\ell_0$ that is present even without an imposed flow. In the dilute Stokes limit, each spinning sphere transfers a torque $8\pi\eta a^3\Omega\zhat$ to the liquid, giving $\vect\ell_0=6\phi\eta\Omega\zhat$ and a hydrostatic antisymmetric stress $\Sigma_{ij}^{A,0}=\tfrac12\epsilon_{ijk}\ell_{0,k}$, with $\Sigma_{xy}^{A,0}=-\Sigma_{yx}^{A,0}=3\phi\eta\Omega$. This is the three-dimensional counterpart of the hydrostatic torque in two-dimensional chiral fluids~\cite{Fruchart2023,Banerjee2017}. In the geometries used to determine the odd viscosity, $\vect\ell_0=\ell_0(z)\zhat$, so the associated force density $\partial_j\Sigma_{ij}^{A,0}=\tfrac12(\nabla\times\vect\ell_0)_i$ vanishes. This background stress therefore does not drive the bulk flow; the odd viscosity arises from the shear-dependent part of the suspension stress.

To determine the odd viscosity, we consider an imposed shear $\partial_zu_x=\dot\gamma$. The constitutive relation then gives $\Sigma_{yz}=-\rho_f\nu_o\dot\gamma$. Since the Newtonian liquid stress has no direct $yz$ contribution under this imposed shear, the odd viscosity is determined by the stresslet, the torque stress $\tfrac12\epsilon_{ijk}\ell_k$ and the Reynolds stress associated with the disturbance flow. The first two originate from momentum transfer through the particle surface, whereas the third originates from convective momentum transport in the surrounding liquid.
We evaluate these three contributions for prescribed spin and magnetically driven particles in Supplementary Notes~\ref{sn:fix} and~\ref{sn:mag}.
At finite $qa$, the contributions are resolved at the wavelength of the probe (Supplementary Note~\ref{sn:qa}).
For magnetically driven particles, we consider the mechanical response to the applied torques, excluding Maxwell stresses.

\subsection*{Strain, rotation and the odd-viscous force}
For spheres with prescribed spin, fluid inertia couples the spin-induced swirl to both components of the mean velocity gradient: strain and fluid rotation (Fig.~2a of the main text).
The strain rate is given by $\tens E=[\nabla\vect u+(\nabla\vect u)^{\mathsf T}]/2$, and the fluid rotation is characterized by the angular velocity $\vect\omega/2$, where $\vect\omega=\nabla\times\vect u$ is the fluid vorticity.
A rigid sphere cannot deform with the liquid, and its prescribed angular velocity cannot adjust to the local fluid rotation. Both motions therefore generate disturbance flows at its no-slip surface, whose inertial coupling to the swirl induced by the base spin produces stresses linear in the strain and in the fluid rotation, respectively.
For the probe $\vect u=u_x(z)\xhat$, both rates are determined by the same velocity gradient, $2 E_{xz}=\omega_y=\partial_z u_x$. Both mechanisms thus contribute to the transverse shear stress, yielding $\nu_o=\tfrac{7}{12}\phi\Omega a^2$ in the dilute, long-wavelength and weak-inertia limits (Supplementary Note~\ref{sn:fix}).

In a general flow, strain and rotation vary independently and need not occur in a fixed ratio. For example, solid-body rotation has zero strain but nonzero vorticity, so the coupling between the swirl and the fluid rotation can still generate a stress odd in the particle spin. But this does not necessarily produce a transverse bulk flow, because the momentum equation contains the divergence of the stress. For solid-body rotation in a homogeneous suspension with uniform spin, the induced stress is spatially uniform and hence has zero divergence, although it can still contribute to boundary tractions.

To establish how the two mechanisms enter the bulk momentum equation, we consider the leading local stress response of a homogeneous, incompressible, dilute suspension with uniform prescribed spin $\Omega\zhat$. We retain terms linear in both the spin vector and the velocity gradient, and denote the resulting spin-odd stress by $\tens\Sigma^o$, excluding the background torque stress.
In the absence of spin, the reference suspension is isotropic. The leading spin-dependent stress can therefore be constructed using only the isotropic tensors $\delta_{ij}$ and $\epsilon_{ijk}$, the spin direction $\zhat$, and either the strain-rate tensor $\tens E$ or the vorticity $\vect\omega$. We define the antisymmetric tensor $\tens J$ by $\tens J\cdot\vect b=\zhat\times\vect b$ for an arbitrary vector $\vect b$. The most general strain contribution linear in both the spin and the strain rate takes the form
\begin{equation}
\tens\Sigma^{o,E}
=c_E\tens J \tens E
+d_E \tens E\tens J.
\end{equation}
The alternative cross-product tensor associated with the axial vector $\tens E\cdot\zhat$ is not independent, since for a symmetric, traceless $\tens E$,
\begin{equation}
(\tens J\tens E+\tens E\tens J)\cdot\vect b
=-(\tens E\cdot\zhat)\times\vect b.
\end{equation}
Similarly, the rotation contribution, bilinear in the two axial vectors $\zhat$ and $\vect\omega$, takes the form
\begin{equation}
\tens\Sigma^{o,W}
=c_W\zhat\vect\omega
+d_W\vect\omega\zhat
+e_W(\zhat\cdot\vect\omega)\tens I,
\end{equation}
where juxtaposed vectors denote dyadic products.
The scalar coefficients are spatially uniform and proportional to the signed spin rate $\Omega$ at this order.
We retain the isotropic term here to make the possible pressure-gradient contribution explicit.

Taking the stress divergence, with $(\nabla\cdot\tens\Sigma)_i=\partial_j\Sigma_{ij}$, and using incompressibility and $\nabla\cdot\vect\omega=0$, gives
\begin{equation}
\begin{aligned}
\nabla\cdot(\tens J\tens E)
&=\tfrac12\zhat\times\nabla^2\vect u,\\
\nabla\cdot(\tens E\tens J)
&=\tfrac12\nabla(\zhat\cdot\vect\omega),\\
\nabla\cdot(\zhat\vect\omega)
&=\vect 0,\\
\nabla\cdot(\vect\omega\zhat)
&=\partial_z\vect\omega.
\end{aligned}
\end{equation}
For example, in the second identity, the contraction of $J_{kj}$ with $\partial_j\partial_k u_i$ vanishes by antisymmetry, whereas $J_{kj}\partial_j u_k=\zhat\cdot\vect\omega$.
Using the vector identity $\zhat\times\nabla^2\vect u
=\partial_z\vect\omega-\nabla(\zhat\cdot\vect\omega)$, the divergences of the two stress contributions become
\begin{equation}
\begin{aligned}
\nabla\cdot\tens\Sigma^{o,E}
&=\tfrac12c_E\partial_z\vect\omega
+\tfrac12(d_E-c_E)\nabla(\zhat\cdot\vect\omega),\\
\nabla\cdot\tens\Sigma^{o,W}
&=d_W\partial_z\vect\omega
+e_W\nabla(\zhat\cdot\vect\omega).
\end{aligned}
\end{equation}
Thus, although the two mechanisms generate distinct stresses, their divergences are linear combinations of the same two vector forms.
Their sum is
\begin{equation}
\nabla\cdot\tens\Sigma^o
=\eta_1\partial_z\vect\omega
+\eta_2\nabla(\zhat\cdot\vect\omega),
\end{equation}
where $\eta_1=\tfrac12c_E+d_W$ and $\eta_2=\tfrac12(d_E-c_E)+e_W$.

For the probe $\vect u=u_x(z)\xhat$, we have $\partial_z\vect\omega=(\partial_z^2u_x)\yhat$ and $\zhat\cdot\vect\omega=0$.
Comparing with the constitutive relation $\Sigma^o_{yz}=-\eta_o\partial_zu_x$ therefore gives $\eta_1=-\eta_o$, where $\eta_o=\rho_f\nu_o$.
The coefficient $\eta_2$ is not determined by this probe.
Using the same vector identity, the odd force density can be written as
\begin{equation}
\nabla\cdot\tens\Sigma^o=\eta_o\nabla^2(\vect u\times\zhat)-\nabla P^o,\qquad P^o\propto\zhat\cdot\vect\omega.
\label{seq:n1-oddforce}
\end{equation}

The two microscopic mechanisms can therefore generate distinct stresses, but only their combined coefficient $\eta_o$ determines the part of the odd force that cannot be absorbed into the pressure.
The remaining gradient can be absorbed into an effective pressure $P+P^o$ in the incompressible momentum equation.
For the probe flows considered here, $P^o$ vanishes and the odd force reduces to that in equation~(1) of the main text.
By contrast, for two-dimensional incompressible flows in the plane perpendicular to the spin axis, $\partial_z\vect\omega=0$ and the entire odd force is of gradient form~\cite{Fruchart2023,Ganeshan2017}.

Thus, a single odd viscosity characterizes the non-gradient part of the odd force at this order, without requiring the strain and rotation contributions to have identical stress tensors.
The individual stress contributions may still affect the physical pressure and boundary tractions, and hence influence flows with prescribed stress boundary conditions, for example at a free surface.

\subsection*{Spin in an arbitrary direction}

We now examine how the transverse flow response changes when the prescribed spin is no longer aligned with the velocity gradient. For a homogeneous dilute suspension with uniform prescribed spin $\Omega\hat{\vect n}$, the long-wavelength, weak-inertia result of equation~(\ref{seq:n1-oddforce}) holds with $\zhat$ replaced by $\hat{\vect n}$.
Consider a sinusoidal shear flow $\vect u=U\hat{\vect e}\cos(q\hat{\vect k}\cdot\vect x)$, where $\vect x$ is the position, $\hat{\vect e}$ is the flow direction and $\hat{\vect k}$ is the direction in which the flow varies (gradient direction). Incompressibility requires $\hat{\vect e}\cdot\hat{\vect k}=0$. We define the transverse direction $\hat{\vect t}=\hat{\vect k}\times\hat{\vect e}$.

Since $\nabla^2\vect u=-q^2\vect u$, the first term in the odd force density of equation~(\ref{seq:n1-oddforce}) becomes $\eta_o q^2 U\cos(q\hat{\vect k}\cdot\vect x)\,\hat{\vect n}\times\hat{\vect e}$. Resolving the cross product along the gradient and transverse directions gives
\begin{equation}
\hat{\vect n}\times\hat{\vect e}
=(\hat{\vect n}\cdot\hat{\vect k})\hat{\vect t}
-(\hat{\vect n}\cdot\hat{\vect t})\hat{\vect k}.
\label{seq:n1-proj}
\end{equation}
All components of the odd force along $\hat{\vect k}$ can be absorbed into the pressure, since a nonzero-wavenumber incompressible velocity mode has no component along its wavevector. Only the component along $\hat{\vect t}$ drives the transverse bulk flow. Defining $\beta$ as the angle between the spin and gradient directions, such that $\cos\beta=\hat{\vect n}\cdot\hat{\vect k}$, the effective odd viscosity for the transverse response is
\begin{equation}
\nu_o^{\mathrm{eff}}(\beta)=\nu_o\cos\beta,
\end{equation}
where $\nu_o$ is the long-wavelength odd viscosity for spin parallel to the gradient.

Thus, to this order, only the projection of the spin onto the gradient determines the transverse bulk response.
At fixed angular speed and tilt angle, tilting the prescribed spin toward the flow direction or toward the vorticity axis gives the same transverse response, although the pressure and individual stress components can differ. The response vanishes for a gradient perpendicular to the spin axis and is maximal in magnitude when the two axes are parallel or antiparallel. This result applies to a uniform, prescribed tilt of the particle spins. In the magnetic case, however, the additional particle rotation varies with the local shear, generating an additional shear-dependent contribution to the odd stress.

\subsection*{Force balance on a freely translating particle}

The translational motion of the particles plays an important role in determining the nature of the macroscopic response.
We first establish the force balance on a particle in the sinusoidal probe flow.
The probe force acting on the particle is
\begin{equation}
\begin{aligned}
\vect F^{\rm load}
&=\int_{V_p}\vect f\,\dd V\\
&=\rho_fV_p\Phi(qa)F\cos(qz_p)\,
\hat{\vect e},
\qquad
\Phi(x)=\frac{3j_1(x)}{x},
\end{aligned}
\label{seq:load}
\end{equation}
where $z_p$ is the position of the particle center and $j_1$ is the spherical Bessel function of order one.
The factor $\Phi(qa)$ arises from averaging the sinusoidal forcing over the particle volume.

The translational equation of motion of a freely moving particle is
\begin{equation}
\rho_pV_p\frac{\dd\vect U_p}{\dd t}
=\oint_{r=a}\tens\sigma\cdot\hat{\vect r}\,\dd A
+\vect F^{\rm load}.
\end{equation}
We decompose the liquid stress into the undisturbed probe-flow stress and the disturbance stress generated by the particle,
$\tens\sigma=\tens\sigma^\infty+\tens\sigma'$.
Since the undisturbed probe flow, which to leading order in $\phi$ is the mean flow $\vect u$, has no convective acceleration, its steady momentum balance gives
$\nabla\cdot\tens\sigma^\infty=-\vect f$.
Integrating over the volume occupied by the particle and applying the divergence theorem yields $\oint_{r=a} \tens\sigma^\infty\cdot\hat{\vect r}\,\dd A = -\vect F^{\rm load}$.
The applied load thus exactly balances the force associated with the undisturbed probe flow. The particle equation of motion consequently reduces to
\begin{equation}
\rho_pV_p\frac{\dd\vect U_p}{\dd t}
=\oint_{r=a}\tens\sigma'\cdot\hat{\vect r}\,\dd A.
\end{equation}

For a freely translating particle in steady force balance, the disturbance therefore satisfies $\oint_{r=a}\tens\sigma'\cdot\hat{\vect r}\,\dd A=0$. This force-free condition determines the particle translational velocity used in Supplementary Notes~\ref{sn:fix} and~\ref{sn:qa}. The same cancellation holds for the torque: because $\tens\sigma^\infty$ is symmetric, $\oint_{r=a}\vect r\times(\tens\sigma^\infty\cdot\hat{\vect r})\,\dd A=-\int_{V_p}\vect r\times\vect f\,\dd V$, so the torque of the load also drops out of the rotational equation of motion, which then contains only the torque of the disturbance stress (Supplementary Note~\ref{sn:mag}).

\subsection*{Odd viscosity versus odd friction}
The freedom of the particles to translate is important for distinguishing odd viscosity from odd friction.
In a suspension with freely translating particles, a uniform translation of the liquid simply carries the particles along without introducing additional relative motion. It therefore produces no additional hydrodynamic force or stress beyond those associated with the base spin. The leading odd response must therefore originate from velocity gradients.
For a shear flow along $x$, the odd shear stress is
$\Sigma_{yz}^o=-\rho_f\nu_o\partial_zu_x$.
A uniform shear generates a uniform odd stress, whereas spatial variations of this stress generate a transverse force per unit volume,
\begin{equation}
f_y^o=\partial_z\Sigma_{yz}^o
=-\rho_f\nu_o\partial_z^2u_x.
\end{equation}
For a sinusoidal probe $u_x=U\cos(qz)$, this gives
$f_y^o=\rho_f\nu_oq^2u_x$.
The corresponding odd resistance is therefore
\begin{equation}
R^o=\nu_o(q) q^2,
\end{equation}
where $\nu_o(q)$ tends, as $q\to0$, to the finite value derived in Supplementary Note~\ref{sn:fix}.

The situation is different when the particle positions are fixed in space.
A uniform flow then creates a translational slip between the liquid and the particles.
A sphere spinning at $\vect\Omega_p=\Omega\zhat$ in a uniform stream of velocity $\vect u$ experiences the Rubinow--Keller lift~\cite{RubinowKeller1961},
\begin{equation}
\vect F^{\rm lift}
=
-\pi\rho_fa^3\vect\Omega_p\times\vect u.
\end{equation}
The opposite force is exerted by the particles on the surrounding liquid.
For a dilute suspension of fixed particles with a particle number density $n_p=3\phi/(4\pi a^3)$, this gives a transverse force per unit volume
\begin{equation}
\vect f^{\rm lift}
=
\frac34\phi\rho_f\Omega\,\zhat\times\vect u.
\end{equation}

This force is proportional to the relative translational velocity and persists even in a spatially uniform flow.
It therefore introduces a wavenumber-independent odd resistance,
\begin{equation}
\Gamma_o=\frac34\phi\Omega,
\qquad
R^o=\Gamma_o+\nu_oq^2+\cdots.
\end{equation}

The two mechanisms can thus be distinguished by their long-wavelength behavior:
\begin{equation}
\lim_{q\to0}R^o(q)=
\begin{cases}
0, & \text{freely translating particles},\\
\Gamma_o, & \text{particles fixed in space}.
\end{cases}
\end{equation}
Free translation removes the wavelength-independent transverse resistance associated with fixed particles, allowing the odd-viscous response to be isolated.
The measured wavelength dependence of $R^o$ confirms this distinction (Fig.~2d of the main text).

\suppnote{Fluid-inertial origin of odd viscosity}\label{sn:fix}
Using the stress decomposition established in Supplementary Note~\ref{sn:stress}, we now calculate the odd viscosity of a suspension with prescribed particle spin.
To leading order in the volume fraction $\phi$, the particle contributions are determined by the flow around a single sphere~\cite{Batchelor1970}.
We consider a freely translating sphere of radius $a$ rotating at $\vect\Omega_p=\Omega\zhat$ in an unbounded liquid.
In the laboratory frame, we take the incident probe flow to be the streamwise mean flow $\vect u=U\cos(qz)\,\xhat$.
We consider linear response to the probe flow and retain the leading correction due to fluid inertia ($|\Rey|\ll1$, where $\Rey=\Omega a^2/\nu$).
This Note treats the long-wavelength limit ($qa\ll1$); finite wavelengths are considered in Supplementary Note~\ref{sn:qa}.

\subsection*{Local shear experienced by a freely translating particle}
Near the particle, the mean flow can be expanded about its center $\vect x_p$,
\begin{equation}
\vect u(\vect x_p+\vect r)\simeq\vect u(\vect x_p)+\dot\gamma r_z\xhat,
\label{seq:local}
\end{equation}
where $\vect r$ is the position relative to the particle center and $\dot\gamma=\partial_z u_x|_{z=z_p}$ is the local shear rate.

At Stokes order, Fax\'en's law relates the drag force to the difference between the surface average of the incident velocity and the translational velocity of the particle~\cite{KimKarrila1991}.
The vanishing of this force (Supplementary Note~\ref{sn:stress}) therefore gives
\begin{equation}
\vect U_p=\frac{1}{4\pi a^2}\oint_{r=a}\vect u(\vect x_p+\vect r)\,\dd A
=j_0(qa)\,\vect u(\vect x_p),
\label{seq:drift}
\end{equation}
where $j_0(s)=\sin(s)/s$ is the spherical Bessel function of order zero, accounting for the spatial variation of the incident flow across the finite-sized particle.
In the long-wavelength limit, $j_0(qa)\to1$, so the particle translates with the mean flow at its center.

The particle translates at constant velocity along $x$, remaining at fixed $z$.
With the spin prescribed and constant, the flow around the sphere is steady in a non-rotating frame translating with the particle.
As in the main text, we thus use this frame for the remaining single-particle calculations in this Note and in Supplementary Notes~\ref{sn:qa} and~\ref{sn:mag}.
The incident flow in this frame reduces to a simple shear in the long-wavelength limit,
\begin{equation*}
\vect u=\dot\gamma r_z\xhat
=\tens E\cdot\vect r+\vect\Omega_f\times\vect r,
\end{equation*}
where the strain-rate tensor has nonzero components $E_{xz}=E_{zx}=\dot\gamma/2$ and $\vect\Omega_f=(\dot\gamma/2)\yhat$ is the angular velocity of the undisturbed liquid.
The fluid rotation is thus about an axis perpendicular to the prescribed particle spin (Fig.~2a of the main text).

\subsection*{Stokes flow around a spinning particle}
The leading-order velocity $\vect v^{(0)}$ in equation~(2) of the main text satisfies the Stokes equations.
It obeys the no-slip condition $\vect v^{(0)}=\Omega\zhat\times\vect r$ at the particle surface $r=a$ and approaches the mean flow $\vect u$ far from the sphere.
By linearity, $\vect v^{(0)}=\vect v^R+\vect v^E+\vect v^W$, where the three classical solutions are~\cite{HappelBrenner1965,KimKarrila1991}
\begin{equation}
\begin{aligned}
\vect v^R&=\Omega a^3\frac{\zhat\times\vect r}{r^3},\\
\vect v^E&=\tens E\cdot\vect r+\vect v^S,\\
\vect v^W&=\vect\Omega_f\times\vect r+\vect v^{R_\perp},\\
\vect v^S&=-\frac{a^5}{r^5}\,\tens E\cdot\vect r
-\frac{5a^3}{2r^5}\Big(1-\frac{a^2}{r^2}\Big)(\vect r\cdot\tens E\cdot\vect r)\,\vect r,\\
\vect v^{R_\perp}&=-a^3\frac{\vect\Omega_f\times\vect r}{r^3}.
\end{aligned}
\label{seq:stokes}
\end{equation}
The first flow, $\vect v^R$, is the swirl generated by the particle spin around the $z$ axis.
The strain flow $\vect v^E$ includes the disturbance $\vect v^S$, which arises because the rigid sphere cannot deform with the liquid.
This disturbance decays as $r^{-2}$ and produces the classical Einstein stresslet $\tfrac{20\pi}{3}\eta a^3\tens E$~\cite{Einstein1906,Einstein1911}.
The rotational flow $\vect v^W$ includes a counter-rotating disturbance $\vect v^{R_\perp}$ that cancels the imposed fluid rotation at the particle surface. To prevent the sphere from following this rotation about $y$ for the prescribed-spin particle, a transverse external torque $-8\pi\eta a^3\vect\Omega_f$ is required.

The swirl is proportional to the spin rate $\Omega$, whereas the strain and rotational flows are proportional to the shear rate $\dot\gamma$.
Because the Stokes stress is linear in the flow, its shear-dependent part is independent of the spin.
Thus, without fluid inertia, particles with prescribed spin generate no odd viscosity (Fig.~2b of the main text).

\subsection*{Inertial coupling between swirl and shear}
Fluid inertia couples the three Stokes flows through the convective acceleration.
Equation~(2) of the main text describes the velocity correction $\epsilon\vect v^{(1)}$ as a Stokes flow driven by the effective body force $-\rho_f(\vect v^{(0)}\cdot\nabla)\vect v^{(0)}$.
Only the cross terms between the swirl and the two shear-driven flows are both linear in $\dot\gamma$ and odd in $\Omega$, as required for the leading odd stress.
We denote the corresponding part of the inertial term by
\begin{equation}
\begin{aligned}
\vect b&=\vect b_{\Omega W}+\vect b_{\Omega E},\\
\vect b_{\Omega W}&=\rho_f\big[(\vect v^R\cdot\nabla)\vect v^W+(\vect v^W\cdot\nabla)\vect v^R\big],\\
\vect b_{\Omega E}&=\rho_f\big[(\vect v^R\cdot\nabla)\vect v^E+(\vect v^E\cdot\nabla)\vect v^R\big].
\end{aligned}
\label{seq:b}
\end{equation}
The spatial structure of the effective force $-\vect b$ explains the different stresses generated by the two couplings (Fig.~2c of the main text).

\paragraph*{Coupling of swirl and fluid rotation (Fig.~2c top).}
The swirl and the imposed fluid rotation are about perpendicular axes.
For two rigid rotations about perpendicular axes, the cross term of their centripetal acceleration has a symmetric, strain-like spatial form in the plane containing the axes.
The radial dependence of $\vect v^R$ and $\vect v^W$ gives
\begin{equation}
\vect b_{\Omega W}=\frac{\rho_f\Omega\dot\gamma}{2}
\Big(\frac{a^3}{r^3}-\frac{a^6}{r^6}\Big)\,\tens E_*\cdot\vect r,
\qquad \tens E_*=\yhat\zhat+\zhat\yhat.
\label{seq:bW}
\end{equation}
The two terms in parentheses arise from the imposed rotation and its counter-rotating disturbance, respectively.
For $\Omega\dot\gamma>0$, the effective force $-\vect b_{\Omega W}$ is directed inwards along $\yhat+\zhat$ and outwards along $\yhat-\zhat$, giving a strain-like force pattern in the $y$--$z$ plane.
The rigid sphere resists the resulting deformation of the liquid, generating a negative stresslet component $\mathsf S_{yz}^{(1)}$. The torques associated with the forcing along $y$ and $z$ are equal and opposite, yielding no net torque.

\paragraph*{Coupling of swirl and strain (Fig.~2c bottom).}
For the swirl and strain flows around the particle, the inertial coupling is
\begin{equation}
\begin{aligned}
\vect b_{\Omega E}
={}&-\frac{\rho_f\Omega\dot\gamma a^3}{2}\,
\frac{\xhat\times\vect r}{r^3}
-3\rho_f\Omega a^3\frac{(\vect r\cdot\tens E\cdot\vect r)\,\zhat\times\vect r}{r^5}\\
&+\rho_f\big[(\vect v^R\cdot\nabla)\vect v^S+(\vect v^S\cdot\nabla)\vect v^R\big].
\end{aligned}
\label{seq:bE}
\end{equation}
The first term of $-\vect b_{\Omega E}$ exerts an azimuthal force about $+\xhat$ for $\Omega\dot\gamma>0$, tending to rotate the sphere in that direction.
The second term arises because the imposed strain transports liquid radially through the non-uniform swirl, generating an opposing torque.
The last term accounts for the coupling of the swirl with the disturbance $\vect v^S$ that the rigid sphere adds to the strain flow. It decays as $r^{-5}$ and further reduces the net torque.
The stresslet contributions of the latter two terms largely cancel, only leaving a weak negative $yz$ stresslet.
For $\Omega\dot\gamma>0$, the resulting inertial torque is along $+\xhat$ and must be balanced by an external torque component to maintain the prescribed spin.

\subsection*{Inertial stresslet and torque}
The stresslet and hydrodynamic torque generated by the inertial coupling can be calculated without solving for the first-order velocity field.
We denote these moments of the stress associated with the corrections $\epsilon\vect v^{(1)}$ and $\epsilon p^{(1)}$ by $\mathsf S^{(1)}$ and $\vect T^{(1)}$, respectively (Supplementary Note~\ref{sn:stress}).

Using the Lorentz reciprocal theorem~\cite{KimKarrila1991}, we pair the flow driven by the effective body force $-\vect b$ with two auxiliary Stokes flows.
To select the stresslet, we use the strain disturbance $\vect v^{\rm aux}_E$, obtained from $\vect v^S$ by replacing $\tens E$ with a symmetric, traceless tensor $\tens E^{\rm aux}$; its surface velocity is $-\tens E^{\rm aux}\cdot\vect r$.
To select the torque about the axis $\hat{\vect c}$, we use the rotlet $\vect v^{\rm aux}_R=a^3\hat{\vect c}\times\vect r/r^3$, corresponding to rotation at unit angular speed.
The theorem gives (Appendix~\ref{app:theory})
\begin{equation}
\begin{aligned}
\tens E^{\rm aux}:\mathsf S^{(1)}
&=\int_{r>a}\vect v^{\rm aux}_E\cdot\vect b\,\dd V,\\
\hat{\vect c}\cdot\vect T^{(1)}
&=-\int_{r>a}\vect v^{\rm aux}_R\cdot\vect b\,\dd V.
\end{aligned}
\label{seq:recip}
\end{equation}
The unknown moments of the surface traction are thus obtained by weighting the known inertial term, $\vect b$, with the appropriate auxiliary flow. Both auxiliary flows exert zero net force on the sphere~\cite{guazzelli2011physical}.

Far from the particle, the swirl velocity decays as $r^{-2}$ and its gradient as $r^{-3}$. The leading inertial coupling is therefore $\vect b\simeq\rho_f\dot\gamma r_z\,\partial_x\vect v^R$, which decays as $r^{-2}$. The auxiliary stresslet and rotlet flows also decay as $r^{-2}$. The integrands in equation~(\ref{seq:recip}) therefore decay as $r^{-4}$, ensuring convergence of the reciprocal-theorem integrals at infinity.

Choosing $\tens E^{\rm aux}=\tens E_*$ (as in equation~(\ref{seq:bW})) and $\hat{\vect c}=\xhat$ selects $2\mathsf S^{(1)}_{yz}$ and $T^{(1)}_x$, respectively.
Evaluating the integrals for the two couplings shown in equation~(\ref{seq:recip}) gives
\begin{equation}
\begin{aligned}
\mathsf S^{(1)}_{yz}
&=-\left(\frac{\pi}{2}+\frac{\pi}{36}\right)\rho_f\Omega\dot\gamma a^5,\\
T^{(1)}_x&=\frac{\pi}{2}\rho_f\Omega\dot\gamma a^5.
\end{aligned}
\label{seq:ST}
\end{equation}
Supplementary Table~\ref{stab:split} gives the individual contributions.
The swirl--rotation coupling produces the larger stresslet and no torque.
The swirl--strain coupling produces the torque and a smaller stresslet, the latter resulting from the partial cancellation of the second and third terms of equation~(\ref{seq:bE}).
All other components of the stresslet and torque that are linear in the shear rate and odd in the spin vanish in this geometry.
The inertial torque, $\vect T^{(1)}=\pi\rho_fa^5\tens E\cdot\vect\Omega_p$, agrees with the result of Candelier et al.~\cite{Candelier2023} for a sphere in a linear flow.
To maintain the prescribed spin, the corresponding external torque is $\vect T^{{\rm ext},(1)}=-\vect T^{(1)}$.

\begin{table}[htbp]
\centering\small
\caption{\textbf{Contributions to the inertial stresslet and torque for prescribed spin} ($qa\to0$). Each term of the inertial coupling in equations~(\ref{seq:bW}) and~(\ref{seq:bE}) is evaluated using equation~(\ref{seq:recip}). Values in units of $\rho_f\Omega\dot\gamma a^5$.}
\label{stab:split}
\begin{tabular}{@{}llcc@{}}
\toprule
coupling & term & $\mathsf S^{(1)}_{yz}$ & $T^{(1)}_x$\\
\midrule
swirl and fluid rotation & undisturbed rotation $\vect\Omega_f\times\vect r$ & $-2\pi/3$ & $0$\\
 & disturbance $\vect v^{R_\perp}$ & $\pi/6$ & $0$\\
swirl and strain & first term of equation~(\ref{seq:bE}) & $0$ & $4\pi/3$\\
 & second term & $2\pi/15$ & $-4\pi/5$\\
 & third term (disturbance $\vect v^S$) & $-29\pi/180$ & $-\pi/30$\\
\midrule
sum & & $-19\pi/36$ & $\pi/2$\\
\bottomrule
\end{tabular}
\end{table}

\subsection*{Reynolds stress of the disturbance flow}
The Reynolds-stress term in equation~(\ref{seq:stress}) describes momentum transport by the disturbance flow.
Since this term is itself an inertial contribution, its leading value can be evaluated using the Stokes disturbance $\vect u'=\vect v^R+\vect v^{R_\perp}+\vect v^S$.
Since the mean flow varies only along $z$, the Reynolds stress relevant to the transverse flow is its $yz$ component, which describes the transport of $y$-momentum along $z$.
Considering the swirl is proportional to $\Omega$ and has no velocity component along $z$, the only products in $u'_yu'_z$ that are linear in $\dot\gamma$ and odd in $\Omega$ are $v^R_yv^{R_\perp}_z$ and $v^R_yv^S_z$.
In both cases, the swirl provides momentum along $y$, while a shear-induced disturbance transports it along $z$.

For $\Omega\dot\gamma>0$, $v^R_yv^{R_\perp}_z\geq0$ and $v^R_yv^S_z\leq0$: the two disturbances transport transverse momentum in opposite directions. Using the Stokes solutions in equation~(\ref{seq:stokes}), the sum of the two products is
\begin{equation}
v^R_y\big(v^{R_\perp}_z+v^S_z\big)=
\frac{\Omega\dot\gamma a^6}{2}\,\hat r_x^2\big(1-5\hat r_z^2\big)
\left(\frac1{r^4}-\frac{a^2}{r^6}\right),
\label{seq:reynolds}
\end{equation}
where $\hat{\vect r}=\vect r/r$. Since the angular averages of $\hat r_x^2$ and $\hat r_x^2\hat r_z^2$ are $1/3$ and $1/15$, respectively, the sum vanishes upon angular averaging at every radius.
Individually, the counter-rotating disturbance gives $v^R_yv^{R_\perp}_z=\Omega\dot\gamma a^6\hat r_x^2/(2r^4)$, and hence contributes to the odd viscosity $\frac{n_p}{\dot\gamma}\int_{r>a}v^R_yv^{R_\perp}_z\,\dd V
=\frac12\phi\Omega a^2$.
The strain disturbance $v^R_yv^{S}_z$ contributes $-\tfrac12\phi\Omega a^2$, so the two contributions cancel exactly in a uniform shear.

At finite wavelengths, the variation of the probe flow modifies the disturbances and their contribution to the Reynolds stress, making this cancellation incomplete and thus leaving a net contribution to the odd viscosity (Supplementary Note~\ref{sn:qa}).

\subsection*{Odd viscosity in the long-wavelength limit}
Combining the particle stresslet, the external torque and the Reynolds stress in equation~(\ref{seq:stress}), we obtain the odd part of the transverse shear stress and the corresponding odd viscosity (equation~(\ref{seq:n1-const})):
\begin{equation}
\begin{aligned}
\Sigma^o_{yz}
&=n_p\left[\mathsf S^{(1)}_{yz}
+\frac12T^{{\rm ext},(1)}_x
-\rho_f\int_{r>a}(u'_yu'_z)_{\rm odd}\,\dd V\right],\\
\nu_o&=-\frac{\Sigma^o_{yz}}{\rho_f\dot\gamma}.
\end{aligned}
\label{seq:maps}
\end{equation}
Here $n_p=3\phi/(4\pi a^3)$ is the particle number density, $T^{{\rm ext},(1)}_x=-T^{(1)}_x$ is the external torque correction required to maintain the prescribed spin, and the subscript ``odd'' denotes the part linear in $\dot\gamma$ and odd in $\Omega$.
The factor $1/2$ multiplying the torque follows from the antisymmetric stress in equation~(\ref{seq:stress}).

Using equation~(\ref{seq:ST}) and the cancellation of the Reynolds-stress contributions in equation~(\ref{seq:reynolds}), we obtain
\begin{equation}
\begin{aligned}
\frac{\nu_o}{\phi\Omega a^2}
&=\frac{3}{4\pi}\left(\frac{\pi}{2}+\frac{\pi}{36}\right)
+\frac{3}{8\pi}\frac{\pi}{2}\\
&=\frac{18}{48}+\frac{1}{48}+\frac{9}{48}
=\frac7{12}.
\end{aligned}
\label{seq:sum}
\end{equation}
Equivalently, $\eta_o=\tfrac7{12}\rho_f\phi\Omega a^2$, which is equation~(3) of the main text.
As summarized in Supplementary Table~\ref{stab:712}, about two thirds of the odd viscosity arises from the stresslet generated by the swirl--rotation coupling, and the remaining third arises from the swirl--strain coupling, primarily through the external torque.
\begin{table}[htbp]
\centering\small
\caption{\textbf{Contributions to the odd viscosity for prescribed spin} ($qa\to0$, first order in $\Rey$). Moments in units of $\rho_f\Omega\dot\gamma a^5$; contributions to $\nu_o$ from equation~(\ref{seq:maps}).}
\label{stab:712}
\begin{tabular}{@{}lllc@{}}
\toprule
contribution & coupling & moment & $\nu_o/(\phi\Omega a^2)$\\
\midrule
stresslet & swirl and fluid rotation & $\mathsf S^{(1)}_{yz}=-\pi/2$ & $18/48$\\
stresslet & swirl and strain & $\mathsf S^{(1)}_{yz}=-\pi/36$ & $1/48$\\
torque stress & swirl and strain & $T^{{\rm ext},(1)}_x=-\pi/2$ & $9/48$\\
Reynolds stress & swirl and shear disturbances & & $\tfrac12-\tfrac12=0$\\
\midrule
sum & & & $7/12$\\
\bottomrule
\end{tabular}
\end{table}

For $\Omega\dot\gamma>0$, both stresslets and the external torque contribute negatively to $\Sigma^o_{yz}$.
The odd viscosity therefore has the sign of $\Omega$, corresponding to a transverse response in the sense of the particle spin (Fig.~1b of the main text).
At leading order in inertia, the odd viscosity is independent of the liquid viscosity at fixed spin: the stress scale $\eta\dot\gamma\Rey=\rho_f\Omega a^2\dot\gamma$ contains no $\eta$.
The particle density does not enter the result either, consistent with the simulations (Fig.~2e of the main text).
For finite wavelengths, the result generalizes to $\nu_o/\nu=C(qa)\phi\Rey$ (Supplementary Note~\ref{sn:qa}), explaining the collapse in Fig.~2e of the main text.

\begin{figure}[htbp]
\centering
\includegraphics[scale=\figscale]{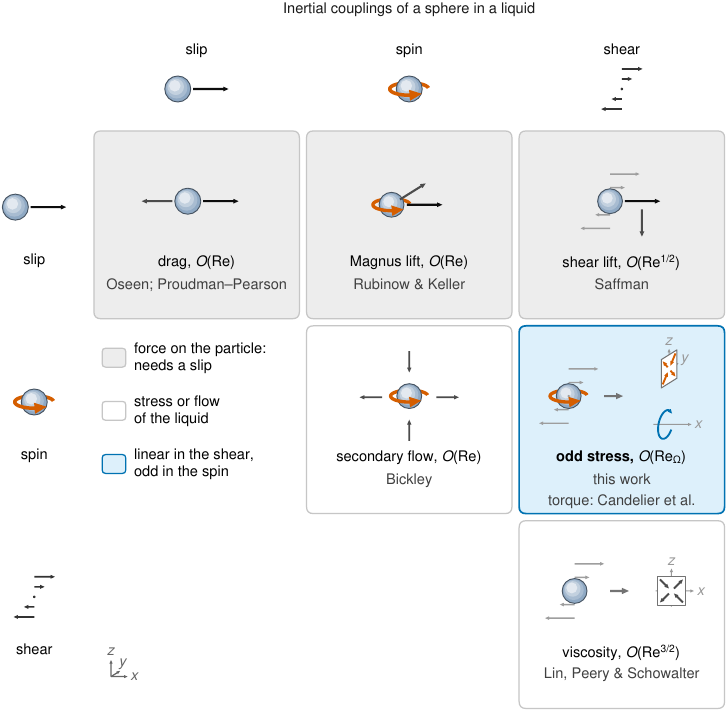}
\caption{\textbf{Inertial couplings of a sphere in a liquid.} At leading order in fluid inertia, the convective term couples three motions of a sphere relative to the liquid in pairs: slip (black arrow), spin (orange ring) and shear (arrows of varying length). Diagonal cells show the coupling of a motion with itself; dark gray arrows, resulting force or flow. Each cell gives the resulting effect, its order relative to the corresponding Stokes quantity and the study in which it was derived, where $\mathrm{Re}$ is the Reynolds number of the motions involved.
Gray cells, effects that require a slip and give a force on the particle;
white cells, effects that give a stress or a flow.
The coupling of spin and shear (blue cell) is the only one that is linear in the shear and odd in the spin; it gives a stress in the $y$--$z$ plane (orange arrows) and a torque about $x$ (blue arrow), as in Fig.~2c of the main text.}
\label{sfig:couplings}
\end{figure}

Supplementary Fig.~\ref{sfig:couplings} puts the spin--shear coupling in the context of classical inertial effects on a sphere.
Slip-dependent inertial corrections to drag and lift~\cite{Oseen1913,ProudmanPearson1957,RubinowKeller1961,Saffman1965} do not enter this result because freely translating particles have no leading-order slip in a uniform shear.
The spin--spin and shear--shear couplings~\cite{Bickley1938,LinPeerySchowalter1970} are independent of the shear and the spin, respectively.
Only the spin--shear coupling is both linear in the shear and odd in the spin; its stresslet and torque together yield the macroscopic odd viscosity.

\suppnote{Wavelength dependence of odd viscosity}\label{sn:qa}

Supplementary Note~\ref{sn:fix} gives the odd viscosity in the long-wavelength limit, where the incident flow near a particle is locally a uniform shear.
At finite wavelengths, the spatial variation of the probe modifies both the particle stress and the Reynolds stress of the disturbance flow. Within the same dilute, weak-inertia theory, we retain the full sinusoidal probe flow and calculate the coefficient $C(qa)=\nu_o/(\phi\Omega a^2)$, explaining its behavior in the limits of long and short wavelengths.

\subsection*{Stokes flow in a sinusoidal probe}

We represent the incident probe flow in the laboratory frame by the complex mode $U\ee^{\ii qz}\xhat$, with the physical flow given by its real part.
For a particle centered at $z_p$, writing $z=z_p+r_z$ gives the incident flow as $U\ee^{\ii qz_p}\ee^{\ii qr_z}\xhat$.
The response linear in the probe carries the same phase factor $\ee^{\ii qz_p}$, which cancels the factor $\ee^{-\ii qz_p}$ in the Fourier projection onto the probe mode.
We can therefore set $z_p=0$ in the single-particle calculation.

At Stokes order, the particle translates at $\vect U_p=Uj_0(qa)\xhat$ (equation~(\ref{seq:drift})).
In the non-rotating frame translating with the particle, as in Supplementary Note~\ref{sn:fix}, the incident flow is thus
\begin{equation}
\vect u=U\big[\ee^{\ii qr_z}-j_0(qa)\big]\xhat.
\label{seq:inc}
\end{equation}

The swirl $\vect v^R$ generated by the sphere is unchanged from equation~(\ref{seq:stokes}). By the linearity of the Stokes equations, the microscopic velocity is
\begin{equation*}
\vect v^{(0)}=\vect v^R+\vect u+\vect v^d,
\end{equation*}
where $\vect v^d$ is the disturbance of the probe flow caused by the rigid sphere. To satisfy no slip, $\vect v^d=-\vect u$ at the particle surface $r=a$, and $\vect v^d$ vanishes far from the particle. The disturbance flow is therefore $\vect u'=\vect v^R+\vect v^d$ at Stokes order.

To calculate $\vect v^d$, we expand the sinusoidal flow on the sphere surface in Legendre polynomials,
\begin{equation*}
\ee^{\ii qa\hat r_z}=\sum_{l=0}^{\infty}\ii^l(2l+1)j_l(qa)P_l(\hat r_z),
\qquad r=a,
\end{equation*}
where $j_l$ is the spherical Bessel function of order $l$ and $P_l$ is the Legendre polynomial of degree $l$.
The $l=0$ term is $j_0(qa)$, so the particle translation in equation~(\ref{seq:inc}) removes this mode from the surface boundary condition.
We can then solve for the disturbance of each remaining mode using Lamb's general solution of the Stokes equations~\cite{Lamb1932,HappelBrenner1965}.
For $qa\ll1$, the $l=1$ term recovers the local shear near the sphere, $\vect u\simeq\ii qU r_z\xhat$, and $\vect v^d$ reduces at leading order to the sum of the strain and counter-rotating disturbances, $\vect v^S+\vect v^{R_\perp}$, in Supplementary Note~\ref{sn:fix}. At finite wavelengths, higher-order modes are required to capture the nonuniform shear across the particle.

\subsection*{Transverse force on the probe mode}
At finite wavelengths, we determine the odd viscosity from the transverse force at the wavenumber $q$ of the probe (equation~(\ref{seq:n1-R})). To extract this Fourier component, we multiply the $y$ component of the momentum balance by $\ee^{-\ii qz}$ and integrate over space.
The ordinary viscous stress does not couple the two flow directions; the transverse force generated by the streamwise probe arises from momentum transfer through the particle surface and convective momentum transport in the surrounding liquid.

For a single particle, the contributions linear in the probe and odd in $\Omega$ are
\begin{equation}
\begin{aligned}
\mathcal F_y^{\rm part}&=-\oint_{r=a}\ee^{-\ii qr_z}
\big(\tens\sigma^{(1)}\cdot\hat{\vect r}\big)_y\,\dd A,\\
\mathcal F_y^{\rm conv}&=-\ii q\rho_f\int_{r>a}v_y^Rv_z^d\ee^{-\ii qr_z}\,\dd V,
\end{aligned}
\label{seq:Fq}
\end{equation}
where $\tens\sigma^{(1)}$ denotes the part of the first-order inertial stress correction linear in the probe and odd in $\Omega$.
The first integral weights the surface tractions by their positions in the probe; the minus sign converts the force on the particle to the force on the liquid.
The second integral follows from the divergence of the Reynolds stress, $-\rho_f\partial_z(u_y'u_z')$, with Fourier projection replacing $\partial_z$ by $\ii q$.
As in Supplementary Note~\ref{sn:fix}, the swirl supplies momentum along $y$, while the probe-induced disturbance transports it along $z$; the swirl has no $z$ component, so only the product $v_y^Rv_z^d$ enters the odd response.

To calculate $\mathcal F_y^{\rm part}$, we again use the reciprocal theorem, as in equation~(\ref{seq:recip}).
The inertial coupling of equation~(\ref{seq:b}) now involves the full probe flow around the particle, $\vect u+\vect v^d$ (recall that we only include the uniform shear in Supplementary Note~\ref{sn:fix}),
\begin{equation*}
\vect b=\rho_f\big[(\vect v^R\cdot\nabla)(\vect u+\vect v^d)
+((\vect u+\vect v^d)\cdot\nabla)\vect v^R\big].
\end{equation*}
To extract the weighted surface traction in equation~(\ref{seq:Fq}), we choose an auxiliary Stokes flow $\vect v^{\rm aux}$ that vanishes at infinity and has the normalized surface velocity profile $\vect v^{\rm aux}\big|_{r=a}=
\big[\ee^{-\ii qr_z}-j_0(qa)\big]\yhat$. The auxiliary flow in the exterior of the sphere is obtained using the same Lamb expansion as for the probe disturbance $\boldsymbol v^d$. For a sphere, the net force associated with the auxiliary Stokes flow is proportional to the surface average of its prescribed velocity.
Subtracting $j_0(qa)$, which is the surface average of $\ee^{-\ii qr_z}$, therefore makes the auxiliary flow force-free.
This subtraction leaves the weighted traction integral unchanged because the net transverse force on the freely translating particle is zero.

The reciprocal theorem then gives
\begin{equation*}
\mathcal F_y^{\rm part}=\int_{r>a}\vect v^{\rm aux}\cdot\vect b\,\dd V.
\end{equation*}
Thus both contributions to the transverse force $\mathcal F_y=\mathcal F_y^{\rm part}+\mathcal F_y^{\rm conv}$ can be obtained from Stokes flows, without explicitly solving for the inertial velocity correction.

\subsection*{Odd viscosity and its contributions}
For a dilute suspension, the transverse force per unit volume at the probe wavenumber is $n_p\Re(\mathcal F_y)$, where $n_p=3\phi/(4\pi a^3)$ is the particle number density.
Equating this force to $\rho_f\nu_o q^2 U$ (equation~(\ref{seq:n1-R})), with $U$ taken to be real, gives
\begin{equation}
\nu_o=\phi\Omega a^2 C(qa),\qquad C=C_{\rm part}+C_{\rm conv},
\label{seq:Cq}
\end{equation}
where the particle-stress and Reynolds-stress contributions follow from equation~(\ref{seq:Fq}):
\begin{equation*}
C_{\rm part,\,conv}=\frac{3}{4\pi}\,
\frac{\Re(\mathcal F_y^{\rm part,\,conv})}{\rho_f\Omega Ua^3(qa)^2}.
\end{equation*}

Fig.~\ref{ed:context}c of the main text shows how these contributions vary with $qa$.
In the long-wavelength limit, $C_{\rm part}=7/12$ and $C_{\rm conv}=0$, as derived in Supplementary Note~\ref{sn:fix}.
As $qa$ increases, the particle-stress contribution decreases, while the Reynolds-stress cancellation found in a uniform shear is lost.
At the reference wavenumber $qa=0.327$, the total coefficient is $C\simeq0.516$.
The two contributions become comparable near $qa=2$, and the Reynolds stress dominates at shorter wavelengths.

Although $C$ decreases with increasing $qa$, the normalized odd resistance, $\frac{R^o}{\phi\Omega}=(qa)^2 C(qa)$, increases from zero towards unity (Fig.~2d of the main text).
We explain these long- and short-wavelength limits below.

\subsection*{Short-wavelength limit}
When $qa\gg1$, the probe flow varies rapidly across the particle. We now examine how the resulting disturbance transfers momentum in the transverse direction and why this transfer remains finite even as the probe wavelength becomes small.

\paragraph*{Surface contribution to the Reynolds stress.}
The Reynolds-stress contribution in equation~(\ref{seq:Fq}) contains an explicit factor of $q$, originating from the spatial derivative of the transverse momentum flux. To identify the contribution that survives in the short-wavelength  limit, we separate this integral into a contribution from the particle surface and one from the surrounding liquid. Using the identity $-\ii q v_z^d\ee^{-\ii qr_z}=\vect v^d\cdot\nabla\ee^{-\ii qr_z}$ and the incompressible condition $\nabla\cdot\vect v^d=0$, integration by parts gives
\begin{equation*}
\mathcal F_y^{\rm conv}=
-\rho_f\oint_{r=a}v_y^R
(\vect v^d\cdot\hat{\vect r})\ee^{-\ii qr_z}\,\dd A
-\rho_f\int_{r>a}
(\vect v^d\cdot\nabla v_y^R)\ee^{-\ii qr_z}\,\dd V.
\end{equation*}
The first term, which is the surface contribution, can now be evaluated directly from the velocities at the particle surface.
In the frame translating with the particle, the incident probe
velocity is $U[\ee^{\ii qr_z}-j_0(qa)]\xhat$. Since the swirl already satisfies the prescribed rotational velocity at the particle surface, the disturbance associated with the probe must cancel the incident velocity there to satisfy no slip:
\begin{equation*}
\vect v^d\big|_{r=a}
=-U[\ee^{\ii qr_z}-j_0(qa)]\xhat.
\end{equation*}
Meanwhile, the transverse component of the swirl velocity at the particle surface is $v_y^R=\Omega r_x$.
Substituting these two velocities into the surface integral gives
\begin{equation*}
\mathcal F_y^{\rm surf}
=\rho_f\Omega U\oint_{r=a}r_x\hat r_x
\left[1-j_0(qa)\ee^{-\ii qr_z}\right]\dd A.
\end{equation*}
The important point is that the spatial phase $\ee^{\ii qr_z}$ of the incident flow cancels the Fourier projection factor $\ee^{-\ii qr_z}$. The resulting leading contribution is proportional to $r_x\hat r_x=r_x^2/a$, which is non-negative over the entire sphere. Consequently, contributions from different parts of the particle surface do not cancel, even when the probe varies rapidly across the particle. Using the divergence theorem,
\begin{equation*}
\oint_{r=a}r_x\hat r_x\,\dd A
=\int_{r<a}\partial_x r_x\,\dd V=V_p,
\end{equation*}
and similarly,
\begin{equation*}
\oint_{r=a}r_x\hat r_x\ee^{-\ii qr_z}\,\dd A
=\int_{r<a}\ee^{-\ii qr_z}\,\dd V
=V_p\Phi(qa),
\end{equation*}
where $V_p=4\pi a^3/3$ and $\Phi$ is defined in equation~(\ref{seq:load}).

The Reynolds-stress contribution therefore becomes
\begin{equation}
\mathcal F_y^{\rm conv}
=\rho_f\Omega UV_p
\big[1-j_0(qa)\Phi(qa)\big]
-\rho_f\int_{r>a}
(\vect v^d\cdot\nabla v_y^R)\ee^{-\ii qr_z}\,\dd V.
\label{seq:parts}
\end{equation}
The surface term results from the disturbance required to block the incident flow at the particle surface. As $qa\to\infty$, both $j_0(qa)$ and $\Phi(qa)$ approach zero, and the surface contribution thus approaches $\rho_f\Omega UV_p$.

\paragraph*{Localization of the disturbance and auxiliary flows.}
It remains to show that the volume integral in equation~(\ref{seq:parts}) and the particle-stress contribution in equation~(\ref{seq:Fq}) both vanish.
As $qa$ increases, progressively higher-degree Legendre modes are needed to represent the rapidly varying probe flow at the particle surface. The disturbances associated with these high-degree modes (Lamb's solution) decay more rapidly away from the particle than those associated with low-degree modes. The same applies to the surface velocity of the auxiliary flow. The probe-induced disturbance $\vect v^d$ and the auxiliary flow $\vect v^{\rm aux}$ therefore become increasingly concentrated near the particle surface.
From equation~(\ref{seq:inc}) and the no-slip condition, the surface velocity of $\vect v^d$ is $-U[\ee^{\ii qr_z}-j_0(qa)]\xhat$. The auxiliary surface velocity is $[\ee^{-\ii qr_z}-j_0(qa)]\yhat$. Since $|\ee^{\pm\ii qr_z}|=1$ and $|j_0(qa)|\leq1$, their magnitudes are bounded by $2|U|$ and $2$, respectively. Thus increasing $qa$ changes the spatial variation of these surface velocities, but does not increase their amplitudes.

The remaining volume integral in equation~(\ref{seq:parts}) contains the product of $\vect v^d$ and $\nabla v_y^R$, while the reciprocal-theorem integral for $\mathcal F_y^{\rm part}$ contains the product of $\vect v^{\rm aux}$ and $\vect b$. By the Cauchy--Schwarz inequality, it is sufficient to show that the volume integrals of their squared velocities tend to zero, while the corresponding integrals of the squared swirl gradient and inertial coupling remain bounded. We first examine the squared-velocity integrals.

For a mode of degree $l$, Lamb's solution contains the radial factors $(a/r)^l$, $(a/r)^{l+1}$ and $(a/r)^{l+2}$. Close to the sphere, $(a/r)^n\simeq\ee^{-n(r-a)/a}$, where $n=l,l+1,l+2$. At high degree, all three factors therefore decay over distances of order $a/l$. Their combinations, determined by the surface velocity, retain this characteristic decay length, with amplitudes bounded relative to the prescribed surface velocity. For a given mean-square surface velocity, the squared-velocity volume integral thus scales at most as the mean-square surface velocity times an effective fluid volume of order $a^2(a/l)=a^3/l$.

For a mode of fixed degree, the radial functions in Lamb's solution are independent of $q$, so the volume integral of its squared velocity is bounded by a constant times its squared surface amplitude. This constant is finite because both flows are force-free: the $r^{-1}$ Stokeslet is absent, and the remaining velocities decay as $r^{-2}$ or faster. Their squared velocities multiplied by the radial volume factor $r^2$ thus decay as $r^{-2}$ or faster and are integrable.
As $qa\to\infty$, the surface amplitudes of the low-degree modes tend to zero, so their squared-velocity volume integrals also tend to zero. The surface velocity is then represented by progressively higher-degree modes, which occupy progressively
smaller fluid volumes. While its total squared amplitude remains bounded, we therefore have:
\begin{equation*}
\int_{r>a}|\vect v^d|^2\,\dd V\to0,
\qquad
\int_{r>a}|\vect v^{\rm aux}|^2\,\dd V\to0
\qquad (qa\to\infty).
\end{equation*}

\paragraph*{Vanishing Reynolds-stress volume contribution.}
The gradient of the swirl in equation~(\ref{seq:stokes}) does not depend on $q$ and decays as $r^{-3}$, so its square has a finite volume integral. By the Cauchy--Schwarz inequality, the volume integral in equation~(\ref{seq:parts}) therefore satisfies
\begin{equation*}
\left|\rho_f\int_{r>a}
(\vect v^d\cdot\nabla v_y^R)\ee^{-\ii qr_z}\,\dd V\right|
\leq\rho_f
\left(\int_{r>a}|\vect v^d|^2\,\dd V\right)^{1/2}
\left(\int_{r>a}|\nabla v_y^R|^2\,\dd V\right)^{1/2}
\to0.
\end{equation*}

\paragraph*{Vanishing particle-stress contribution.}
For the particle-stress contribution, we must also verify that the inertial forcing does not increase so as to compensate for the localization of the auxiliary flow. Recall the finite-wavelength form of the inertial coupling in equation~(\ref{seq:b}),
\begin{equation*}
\vect b=\rho_f\big[
(\vect v^R\cdot\nabla)(\vect u+\vect v^d)
+((\vect u+\vect v^d)\cdot\nabla)\vect v^R \big].
\end{equation*}
The second term involves the advection of the swirl by the probe and its disturbance. The probe amplitude is bounded, the disturbance has a vanishing squared-velocity integral, and the swirl gradient remains finite throughout the liquid and has a finite squared integral. Hence the volume integral of the squared magnitude of this term remains bounded. The first term involves the advection of the probe and its disturbance by the swirl. From equation~(\ref{seq:stokes}),
$\zhat\times\vect r=r_\perp\hat{\vect e}_\varphi$, where $r_\perp$ and $\varphi$ are the cylindrical radius and azimuthal angle about the spin axis. Since $\hat{\vect e}_\varphi\cdot\nabla=r_\perp^{-1}\partial_\varphi$, the swirl advects only in the azimuthal direction: $\vect v^R\cdot\nabla=(\Omega a^3/r^3)\partial_\varphi$. This derivative vanishes for the incident velocity in equation~(\ref{seq:inc}), which depends only on $r_z$. To determine whether advection by the swirl amplifies the probe-induced disturbance at large $qa$, we examine how $\vect v^d$ varies along the azimuthal direction. Its surface velocity $-U[\ee^{\ii qr_z}-j_0(qa)]\xhat$ has a scalar amplitude that depends only on $r_z$. Expressing its direction in cylindrical coordinates, $\xhat=\cos\varphi\,\hat{\vect e}_\rho -\sin\varphi\,\hat{\vect e}_\varphi$, shows that the cylindrical components of the surface velocity vary with $\varphi$ only as $\cos\varphi$ and $\sin\varphi$, independently of $q$.
Because the Stokes equations are linear and the spherical geometry is invariant under rotations about $z$, these azimuthal harmonics are preserved in the resulting disturbance flow.
Increasing $q$ makes the disturbance vary more rapidly in the radial and polar directions, but not in the azimuthal direction. Since the swirl advects the disturbance only in the azimuthal direction, the corresponding advection term does not involve the gradients that grow with $q$.

Since the prefactor $\Omega a^3/r^3$ is bounded by $|\Omega|$, this term also has a bounded integral of its squared magnitude. Consequently, $\int_{r>a}|\vect b|^2\,\dd V$ remains bounded as $qa\to\infty$.

Applying the Cauchy--Schwarz inequality again to the reciprocal theorem for $\mathcal F_y^{\rm part}$ gives
\begin{equation*}
|\mathcal F_y^{\rm part}|
=\left|\int_{r>a}\vect v^{\rm aux}\cdot\vect b\,\dd V\right|
\leq
\left(\int_{r>a}|\vect v^{\rm aux}|^2\,\dd V\right)^{1/2}
\left(\int_{r>a}|\vect b|^2\,\dd V\right)^{1/2}
\to0.
\end{equation*}

\paragraph*{Limiting transverse response.}
The transverse force on the probe mode per particle is therefore
\begin{equation*}
\mathcal F_y\to\rho_f V_p\Omega U.
\end{equation*}
Multiplying by the particle number density $n_p=\phi/V_p$ gives the transverse force per unit volume $\rho_f\phi\Omega U$. Since this force equals $\rho_f R^o U$, we obtain
\begin{equation}
R^o\to\phi\Omega,\qquad
C(qa)\sim(qa)^{-2}.
\label{seq:short-limit}
\end{equation}
Thus the transverse momentum transfer is governed by the mass of the displaced liquid, the particle spin and the probe velocity, while the odd viscosity itself decreases as $q^{-2}$ (Fig.~2d of the main text).

\suppnote{Odd viscosity of magnetically driven particles}\label{sn:mag}
In the dilute limit, we consider a single freely translating sphere with a permanent magnetic moment $\vect m=m\hat{\vect m}$ fixed in its body. A uniform magnetic field $\vect H=H(\cos\omega_H t,\sin\omega_H t,0)$ rotates about $z$ at angular frequency $\omega_H$.
For a particle locked to the field, $\omega_H$ sets the spin rate about $z$ (base spin), while $H$ controls the additional rotation induced by shear about $x$ and $y$.
We show how this transverse rotation can reverse the sign of the odd viscosity at fixed spin (equations~(4) and~(5) of the main text).

\subsection*{Locking to the rotating field and phase lag}
We first neglect fluid and particle inertia and consider the sphere in an otherwise quiescent liquid.
Let $\delta(t)$ denote the angle by which the moment trails the field in the $x$--$y$ plane.
Since the moment rotates with the sphere, its lag evolves as $\dot\delta=\omega_H-\Omega_{p,z}$.
Balancing the magnetic torque against viscous drag gives
\begin{equation*}
\xi_r(\omega_H-\dot\delta)=mH\sin\delta,
\end{equation*}
where $\xi_r=8\pi\eta a^3$ is the rotational drag coefficient.

When the sphere locks to the field, $\Omega_{p,z}=\omega_H$ and the lag is constant at $\delta_0$.
Setting $\dot\delta=0$ gives
\begin{equation*}
\sin\delta_0=\frac{1}{S},\qquad S=\frac{mH}{\xi_r\omega_H}.
\end{equation*}
Locking requires $S\geq1$, since the maximum magnetic torque $mH$ must match or exceed the drag $\xi_r\omega_H$.
At fixed $\omega_H$, a weaker field requires a larger lag to supply the same torque.

On the stable branch ($0<\delta_0<\pi/2$), a small increase in lag raises the magnetic torque, speeding up the sphere and reducing the lag.
Linearizing the torque balance gives $\dot\delta\simeq-(\delta-\delta_0)/\tau_m$, with relaxation rate
\begin{equation}
\frac{1}{\tau_m}=\frac{mH\cos\delta_0}{\xi_r}
=\omega_H\cot\delta_0=\omega_H\sqrt{S^2-1}.
\label{seq:rate}
\end{equation}
This rate decreases as the field weakens and also governs how quickly the moment returns to the field plane after a small tilt.

\subsection*{Shear-induced tilt of the magnetic moment}
We now apply a weak, long-wavelength probe flow ($qa\ll1$).
The local shear $\dot\gamma=\partial_z u_x$ gives the liquid an angular velocity $\tfrac12\dot\gamma\yhat$.
With inertia still neglected, the magnetic torque balances the viscous drag on the sphere as it rotates relative to the liquid.
Together with the rigid rotation of the moment, this gives
\begin{equation}
\xi_r\big(\vect\Omega_p-\tfrac12\dot\gamma\yhat\big)
=mH\,\hat{\vect m}\times\hat{\vect H},
\qquad
\frac{\dd\hat{\vect m}}{\dd t}=\vect\Omega_p\times\hat{\vect m},
\label{seq:rotor}
\end{equation}
where $\hat{\vect H}=\vect H/H$.

Even a steady shear drives an oscillating tilt. For $\dot\gamma>0$, the liquid rotation tends to tilt the moment towards $-z$ when $\hat m_x>0$ and towards $+z$ when $\hat m_x<0$.
The field pulls the moment back towards the $x$--$y$ plane. Eliminating $\vect\Omega_p$ and using $\hat H_z=0$ gives the evolution of the out-of-plane component,
\begin{equation*}
\frac{\dd\hat m_z}{\dd t}
=-\frac{\dot\gamma}{2}\hat m_x
-\frac{mH}{\xi_r}(\hat{\vect m}\cdot\hat{\vect H})\hat m_z.
\end{equation*}

Since $\hat m_z$ is already of first order in $\dot\gamma$, we can evaluate the coefficients of both terms using the moment in the absence of shear.
Substituting $\hat m_x^{(0)}=\cos(\omega_H t-\delta_0)$ and $\hat{\vect m}^{(0)}\cdot\hat{\vect H}=\cos\delta_0$ gives
\begin{equation}
\frac{\dd\hat m_z}{\dd t}+\frac{\hat m_z}{\tau_m}
=-\frac{\dot\gamma}{2}\cos(\omega_H t-\delta_0).
\label{seq:tilt}
\end{equation}
The driving term on the right hand side inherits the phase lag $\delta_0$ of the moment behind the field.
The finite relaxation time $\tau_m$ introduces a further lag $\arctan(\omega_H\tau_m)=\delta_0$, giving the steady periodic tilt
\begin{equation}
\hat m_z=-\frac{\dot\gamma}{2S\omega_H}\cos(\omega_H t-2\delta_0).
\label{seq:mz}
\end{equation}
Although the tilt averages to zero over a field period, its phase relative to the rotating field determines the direction of the mean transverse torque.

\subsection*{Mean transverse torque and rotation}
Since the magnetic field lies in the $x$--$y$ plane, the magnetic torque perpendicular to the spin axis, $\vect T_{m,\perp}$, is proportional to the tilt $\hat m_z$,
\begin{equation*}
\vect T_{m,\perp}
=mH\hat m_z\,\zhat\times\hat{\vect H}
=mH\hat m_z\big[-\sin(\omega_H t)\xhat+\cos(\omega_H t)\yhat\big].
\end{equation*}
Half a cycle later, both $\hat m_z$ and $\hat{\vect H}$ have reversed sign, leaving the transverse torque unchanged.
Substituting equation~(\ref{seq:mz}) and expanding the products of sinusoids gives a constant term and a term oscillating at $2\omega_H$. For example, the $x$ component of $\vect T_{m,\perp}$ reads
\begin{equation}
\begin{aligned}
T_{m,x}&=-mH\hat m_z\sin(\omega_Ht)\\
&=\frac{\xi_r\dot\gamma}{4}\big[\sin(2\delta_0)+\sin(2\omega_Ht-2\delta_0)\big].
\end{aligned}
\label{seq:torq_osc}
\end{equation}

Only the constant term survives the period average.
Using $mH=S\xi_r\omega_H$, we find
\begin{equation}
\avg{\vect T_{m,\perp}}
=\frac{\xi_r\dot\gamma}{4}
\big[\sin(2\delta_0)\xhat-\cos(2\delta_0)\yhat\big],
\label{seq:T0}
\end{equation}
where angle brackets denote the period average.

In the absence of inertia, the particle transmits this torque to the liquid.
Averaging the torque balance in equation~(\ref{seq:rotor}) gives the mean transverse rotation of the particle relative to the liquid,
\begin{equation}
\begin{aligned}
\avg{\Omega_{p,x}}&=\frac{\avg{T_{m,x}}}{\xi_r}
=\frac{\dot\gamma}{4}\sin(2\delta_0),\\
\avg{\Omega_{p,y}}-\frac{\dot\gamma}{2}
&=\frac{\avg{T_{m,y}}}{\xi_r}
=-\frac{\dot\gamma}{4}\cos(2\delta_0),
\end{aligned}
\label{seq:relrot}
\end{equation}
as in equation~(4) of the main text, with $\omega_y=\dot\gamma$.

At fixed shear rate, the magnitude of this relative rotation is $|\dot\gamma|/4$ throughout the locked regime.
In the strong-field limit ($\delta_0\to0$), it opposes the local rotation of the liquid.
As the field weakens, the lag turns this relative rotation through $2\delta_0$ in the sense of the base spin.
The particle thus acquires a mean rotation about $x$ even though the liquid rotates locally about $y$. The associated torque about $x$ reverses with the local shear. This mechanism is demonstrated in Fig.~3a of the main text.

\subsection*{Odd viscosity from magnetic lag}
For the probe flow $u_x(z)$, the transverse force per unit volume is $\partial_z\Sigma_{yz}$.
Of the two components of the mean magnetic torque in equation~(\ref{seq:T0}), only the torque about $x$ contributes to $\Sigma_{yz}$.
The antisymmetric stress in equation~(\ref{seq:stress}) gives
\begin{equation*}
\Sigma_{yz}^{\rm lag}
=\frac{\ell_x}{2}
=\frac{n_p}{2}\avg{T_{m,x}}
=\frac{n_p\xi_r}{8}\sin(2\delta_0)\,\dot\gamma.
\end{equation*}
This stress is linear in the local shear rate and reverses sign when the field rotates in the opposite direction.
Comparing with $\Sigma_{yz}^{\rm lag}=-\rho_f\Delta\nu_o^{\rm lag}\dot\gamma$ and using $n_p\xi_r=6\phi\eta$, we obtain
\begin{equation}
\Delta\nu_o^{\rm lag}
=-\frac34\phi\nu\sin(2\delta_0).
\label{seq:lag}
\end{equation}

For a field rotating about $+z$, the stress has the same sign as $\dot\gamma$ throughout the locked regime ($0<\delta_0<\pi/2$). The lag therefore gives a negative contribution to the odd viscosity even in the absence of fluid and particle inertia. Its magnitude peaks at $\delta_0=\pi/4$ ($S=\sqrt{2}$).

At a maximum of the sinusoidal probe velocity, the shear rate decreases through zero as $z$ increases.
The resulting stress gradient drives the liquid towards $-y$, opposite to the inertial response for prescribed spin about $+z$ (Supplementary Note~\ref{sn:fix}).

\subsection*{Inertial corrections to the transverse rotational response}
The shear-dependent magnetic torque in equation~(\ref{seq:T0}) produces odd viscosity even in the Stokes limit.
The competing response for prescribed spin first appears at order $\Rey$ (Supplementary Note~\ref{sn:fix}). Therefore, a comparison at this order must also account for how inertia changes the magnetic torque.
We retain terms linear in $\dot\gamma$ through first order in $\Rey=\omega_Ha^2/\nu\ll1$, which compares the time $a^2/\nu$ for vorticity to diffuse over a particle radius with the time $1/\omega_H$ for the field to rotate through one radian.

\paragraph*{Two changes to the torque balance.}
In equation~(\ref{seq:rotor}), viscous drag balances the magnetic torque instantaneously (overdamped limit). Inertia modifies this balance in two ways.

First, even in steady shear, the magnetic torque has a component oscillating at $2\omega_H$ (as shown in equation~(\ref{seq:torq_osc})).
The resulting changes in angular velocity require torque to accelerate both the sphere and the surrounding liquid.
The sphere has moment of inertia $I_p=8\pi\rho_pa^5/15$, and the liquid contributes an effective moment of inertia $I_f=8\pi\rho_fa^5/3$ at low frequency~\cite{Candelier2023}.
For weak inertia, the rotational relaxation time $\tau_r=(I_p+I_f)/\xi_r$ is short compared with $1/\omega_H$,
\begin{equation}
\omega_H\tau_r=\mathcal I\Rey\ll1,\qquad
\mathcal I=\frac13+\frac{\rho_p}{15\rho_f}.
\label{seq:I}
\end{equation}

Second, the coupling between the base swirl and the imposed strain exerts a steady torque $T_x^{(1)}=\xi_r\dot\gamma\Rey/16$ on the sphere (equation~(\ref{seq:ST}) with $\Omega=\omega_H$).
A drive that prescribes the spin balances this torque in full. However, the magnetic torque is perpendicular to $\hat{\vect m}$, so the component of $T_x^{(1)}\xhat$ along the moment drives rotation about it.

With these two corrections, equation~(\ref{seq:rotor}) becomes
\begin{equation}
\xi_r\big(\vect\Omega_p-\tfrac12\dot\gamma\yhat\big)
=\vect T_m
-(I_p+I_f)\frac{\dd\vect\Omega_p}{\dd t}
+T_x^{(1)}\xhat.
\label{seq:balance}
\end{equation}

\paragraph*{From tilt to mean torque.}
In the locked periodic state, the angular velocity returns to the same value after each field period, so the mean angular acceleration vanishes. The instantaneous acceleration nevertheless changes the phase of the tilt relative to the field. Since $\vect T_{m,\perp}=mH\hat m_z\,\zhat\times\hat{\vect H}$, this timing affects the mean torque.
We therefore determine the tilt before averaging.

We expand the angular velocity as
$\vect\Omega_p=\vect\Omega_p^{(0)}+\Rey\,\vect\Omega_p^{(1)}+O(\Rey^2)$,
where $\vect\Omega_p^{(0)}$ is the Stokes solution.
Using equation~(\ref{seq:I}) and the phase $\beta=\omega_Ht-\delta_0$, the acceleration term in equation~(\ref{seq:balance}), divided by $\xi_r$, becomes
\begin{equation*}
\begin{aligned}
-\frac{I_p+I_f}{\xi_r}\frac{\dd\vect\Omega_p}{\dd t}
&=-\mathcal I\Rey\frac{\dd\vect\Omega_p}{\dd\beta}\\
&=-\mathcal I\Rey\frac{\dd\vect\Omega_p^{(0)}}{\dd\beta}
-\mathcal I\Rey^2\frac{\dd\vect\Omega_p^{(1)}}{\dd\beta}
+O(\Rey^3).
\end{aligned}
\end{equation*}
The second term is of order $\Rey^2$, so only the Stokes angular velocity is needed for the first-order acceleration term. Substituting the Stokes tilt in equation~(\ref{seq:mz}) into the magnetic torque balance in equation~(\ref{seq:rotor}) and using $mH=S\xi_r\omega_H$ gives
\begin{equation*}
\begin{aligned}
\vect\Omega_{p,\perp}^{(0)}-\frac{\dot\gamma}{2}\yhat
&=\frac{\dot\gamma}{2}\cos(\beta-\delta_0)
\big[\sin(\beta+\delta_0)\xhat-\cos(\beta+\delta_0)\yhat\big]\\
&=\frac{\dot\gamma}{4}\big[\sin(2\delta_0)\xhat-\cos(2\delta_0)\yhat\big]\\
&\quad+\frac{\dot\gamma}{4}\big[\sin(2\beta)\xhat-\cos(2\beta)\yhat\big].
\end{aligned}
\end{equation*}
The last two lines give the mean relative rotation (equation~(\ref{seq:relrot})) and its oscillating part, respectively.
Only the latter contributes to the angular acceleration.
Since $\dd\beta/\dd t=\omega_H$, we obtain
\begin{equation*}
\frac{\dd\vect\Omega_{p,\perp}^{(0)}}{\dd t}
=\frac{\dot\gamma\omega_H}{2}
\big[\cos(2\beta)\xhat+\sin(2\beta)\yhat\big].
\end{equation*}
Dividing equation~(\ref{seq:balance}) by $\xi_r$ and inserting this acceleration gives the instantaneous transverse angular velocity to first order in inertia,
\begin{equation*}
\begin{aligned}
\vect\Omega_{p,\perp}
={}&\frac{\dot\gamma}{2}\yhat+\frac{\vect T_{m,\perp}}{\xi_r}
+\frac{\dot\gamma\Rey}{16}\xhat\\
&-\frac{\dot\gamma}{2}\mathcal I\Rey
\big[\cos(2\beta)\xhat+\sin(2\beta)\yhat\big].
\end{aligned}
\end{equation*}
Here the magnetic torque depends on the tilt including its inertial correction,
$\vect T_{m,\perp}=mH\hat m_z[-\sin(\beta+\delta_0)\xhat+\cos(\beta+\delta_0)\yhat]$.

To determine this tilt, we take the $z$ component of the rigid rotation equation $\dd\hat{\vect m}/\dd t=\vect\Omega_p\times\hat{\vect m}$ in equation~(\ref{seq:rotor}),
\begin{equation}
\frac{\dd\hat m_z}{\dd t}
=\Omega_{p,x}\hat m_y-\Omega_{p,y}\hat m_x
=\Omega_{p,x}\sin\beta-\Omega_{p,y}\cos\beta,
\label{seq:inertia_mz}
\end{equation}
where we have used $\hat m_x=\cos\beta$ and $\hat m_y=\sin\beta$ to linear order in the shear rate.
Substituting the transverse angular velocity $\vect\Omega_{p,\perp}$, and the magnetic torque $\vect T_{m,\perp}$ into the right hand side of equation~(\ref{seq:inertia_mz}) gives
\begin{equation*}
\frac{\dd\hat m_z}{\dd t}+\frac{\hat m_z}{\tau_m}
=-\frac{\dot\gamma}{2}\cos\beta
+\frac{\dot\gamma}{2}
\Big(\mathcal I\Rey+\frac{\Rey}{8}\Big)\sin\beta.
\end{equation*}
The cosine term is the original Stokes forcing in equation~(\ref{seq:tilt}).
The two inertial terms arise from angular acceleration and the swirl--strain torque, respectively.
They can be combined into a phase shift $\alpha=\mathcal I\Rey+\Rey/8$, so the forcing becomes $-(\dot\gamma/2)\cos(\beta+\alpha)$ to first order in inertia.
With the same relaxation lag $\delta_0$ as in equation~(\ref{seq:mz}), the modified tilt is
\begin{equation*}
\hat m_z=-\frac{\dot\gamma}{2S\omega_H}
\cos(\omega_Ht-2\delta_0+\alpha).
\end{equation*}
The lag of the tilt relative to the field thus changes from $2\delta_0$ to $2\delta_0-\alpha$, while its amplitude is unchanged to first order in inertia.
Substituting this tilt into the magnetic torque and averaging as in equation~(\ref{seq:T0}) gives
\begin{equation}
\avg{\vect T_{m,\perp}}
=\frac{\xi_r\dot\gamma}{4}
\big[\sin(2\delta_0-\alpha)\xhat-\cos(2\delta_0-\alpha)\yhat\big].
\label{seq:T1}
\end{equation}

\paragraph*{Mean rotation.}
Averaging equation~(\ref{seq:balance}) over a field period gives the inertial counterpart of equation~(\ref{seq:relrot}),
\begin{equation*}
\xi_r\avg{\Omega_{p,x}}=\avg{T_{m,x}}+T_x^{(1)},\qquad
\xi_r\big(\avg{\Omega_{p,y}}-\tfrac12\dot\gamma\big)=\avg{T_{m,y}}.
\end{equation*}
Inertia thus modifies the mean rotation both through the phase shift of the magnetic torque and through the direct action of $T_x^{(1)}$.
The torque stress remains $\Sigma_{yz}^A=n_p\avg{T_{m,x}}/2$ (equation~(\ref{seq:stress})).

To isolate the effect of field strength at fixed spin and shear rate, let $\Delta$ denote the difference from the strong-field limit ($S\to\infty$).
The direct torque $T_x^{(1)}$ cancels in this difference because it is independent of $S$, giving $\xi_r\Delta\avg{\vect\Omega_{p,\perp}}=\Delta\avg{\vect T_{m,\perp}}$.
Since $\alpha$ is of first order in inertia, we expand the trigonometric functions in equation~(\ref{seq:T1}) as
\begin{equation*}
\begin{aligned}
\sin(2\delta_0-\alpha)
&=\sin(2\delta_0)-\alpha\cos(2\delta_0)+O(\alpha^2),\\
\cos(2\delta_0-\alpha)
&=\cos(2\delta_0)+\alpha\sin(2\delta_0)+O(\alpha^2).
\end{aligned}
\end{equation*}
The strong-field limit is obtained by setting $\delta_0=0$ at the same $\alpha$.
Subtracting this limit and using $1-\cos(2\delta_0)=2/S^2$ gives
\begin{equation}
\begin{aligned}
\frac{\Delta\avg{\Omega_{p,x}}}{\dot\gamma}
&=\frac14\sin(2\delta_0)+\frac{\alpha}{2S^2},\\
\frac{\Delta\avg{\Omega_{p,y}}}{\dot\gamma}
&=\frac{1}{2S^2}-\frac{\alpha}{4}\sin(2\delta_0).
\end{aligned}
\label{seq:dOmega}
\end{equation}
In each line, the first term is the Stokes response relative to the strong-field limit and the second is its inertial correction.

\subsection*{Combining the contributions and sign reversal}
Equation~(\ref{seq:dOmega}) gives the change in the mean transverse rotation relative to the strong-field limit, including both the Stokes response in equation~(\ref{seq:relrot}) and its first-order inertial correction. We now use these rotations to obtain the change in the three stress contributions entering $\Sigma_{yz}^o$ (equations~(\ref{seq:stress}) and~(\ref{seq:maps})).

\paragraph*{Torque stress.}
The antisymmetric stress in equation~(\ref{seq:stress}) gives $\Delta\Sigma_{yz}^{A}=n_p\Delta\avg{T_{m,x}}/2$.
Averaging the torque balance~(\ref{seq:balance}) at fixed base spin and shear rate gives $\Delta\avg{T_{m,x}}=\xi_r\Delta\avg{\Omega_{p,x}}$, since the inertial torque $T_x^{(1)}$ is independent of the field strength.
Using $\nu_o=-\Sigma_{yz}^o/(\rho_f\dot\gamma)$ from equation~(\ref{seq:maps}) and $n_p\xi_r/(2\rho_f)=3\phi\nu$, the $x$ component of equation~(\ref{seq:dOmega}) gives
\begin{equation}
\begin{aligned}
\Delta\nu_o^{\mathrm{torque}}
&=-3\phi\nu\frac{\Delta\avg{\Omega_{p,x}}}{\dot\gamma}\\
&=-3\phi\nu\left[\frac14\sin(2\delta_0)+\frac{\alpha}{2S^2}\right]\\
&=\underbrace{-\frac34\phi\nu\sin(2\delta_0)}_{\text{Stokes response}}
-\underbrace{\frac{\phi\nu\Rey}{2S^2}
\left(3\mathcal I+\frac38\right)}_{\text{inertial correction}} .
\end{aligned}
\label{seq:dtorque}
\end{equation}
Unlike the inertial coupling considered below, the torque stress already exists at Stokes order; both terms in $\Delta\avg{\Omega_{p,x}}$ must therefore be retained.
The first term recovers exactly the magnetic-lag contribution in equation~(\ref{seq:lag}), while the second gives its inertial correction.

\paragraph*{Flow generated by the transverse rotation.}
Having obtained the torque contribution, we now determine how the change in particle rotation modifies the remaining two contributions to the odd viscosity in equation~(\ref{seq:maps}): the stresslet and the Reynolds stress.
Both changes arise from the inertial coupling of the base swirl with the additional flow generated by $\Delta\avg{\Omega_{p,y}}$. This flow has the same spatial form as the counter-rotating disturbance $\vect v^{R_\perp}$ in equation~(\ref{seq:stokes}), whose rotation rate is $-\dot\gamma/2$. Thus, we do not need to redo all the stress calculations, and we can rescale the results of Supplementary Note~\ref{sn:fix} by replacing $-\dot\gamma/2$ with $\Delta\avg{\Omega_{p,y}}$.

For the counter-rotating disturbance, the stresslet is $\mathsf S_{yz}^{(1)}=(\pi/6)\rho_f\Omega\dot\gamma a^5$ (second term of ``swirl and fluid rotation'' in Supplementary Table~\ref{stab:split}), giving  an odd-viscosity contribution $-n_p\mathsf S_{yz}^{(1)}/(\rho_f\dot\gamma)=-\phi\nu\Rey/8$ (equation~(\ref{seq:maps})). The corresponding Reynolds stress contribution is $(n_p/\dot\gamma)\int_{r>a}v_y^Rv_z^{R_\perp}\,\mathrm dV=+\phi\nu\Rey/2$ (equation~(\ref{seq:reynolds})), as obtained in Supplementary Note~\ref{sn:fix}. Here $\Omega=\omega_H$.
Since both contributions are linear in the transverse rotation and already of order $\Rey$, we only need the Stokes part of the $y$ component of equation~(\ref{seq:dOmega}), $\Delta\avg{\Omega_{p,y}}/\dot\gamma=1/(2S^2)$.
Multiplying the two prescribed-spin contributions by the ratio of the rotation rates gives
\begin{equation}
\begin{aligned}
\Delta\nu_o^{\mathrm{rot}}
&=\Delta\nu_o^{\mathrm{stresslet}}+\Delta\nu_o^{\mathrm{Reynolds}}\\
&=\left(-\frac{\phi\nu\Rey}{8}+\frac{\phi\nu\Rey}{2}\right)
\left(-\frac{2\Delta\avg{\Omega_{p,y}}}{\dot\gamma}\right)\\
&=\frac{\phi\nu\Rey}{2S^2}\left(\frac14-1\right).
\end{aligned}
\label{seq:drot}
\end{equation}
The Reynolds stress therefore decreases the odd viscosity, while the stresslet partly offsets this decrease.

\paragraph*{Total odd viscosity.}
Adding the torque contribution~(\ref{seq:dtorque}) and the two flow-induced contributions~(\ref{seq:drot}) yields, for $qa\to0$,
\begin{equation}
\begin{aligned}
\frac{\nu_o(S)-\nu_o(\infty)}{\phi\nu}
&=-\frac34\sin(2\delta_0)-\frac{c_2\Rey}{2S^2},\\
c_2&=\underbrace{3\mathcal I+\frac38}_{\text{torque stress}}
+\underbrace{1-\frac14}_{\text{disturbance flow}}
=3\mathcal I+\frac98 .
\end{aligned}
\label{seq:law}
\end{equation}
With $\mathcal I=2/5$ for neutrally buoyant spheres (equation~(\ref{seq:I})), this gives $c_2=93/40$.

The simulations support using the prescribed-spin result at the same base spin as the strong-field reference (Appendix~\ref{app:magnetic}).
Taking $\nu_o(\infty)\simeq(7/12)\phi\nu\Rey$ from equation~(\ref{seq:sum}), we obtain
\begin{equation}
\frac{\nu_o}{\phi\nu}\simeq
\underbrace{\frac7{12}\Rey}_{\text{swirl--shear coupling}}
-\underbrace{\frac{c_2\Rey}{2S^2}}_{\text{inertial correction}}
-\underbrace{\frac34\sin(2\delta_0)}_{\text{magnetic lag}} .
\label{seq:mag-long}
\end{equation}
For a field rotating about $+z$ in the stable locked regime, the first contribution is positive, but the other two are negative and vanish in the strong-field limit. As the field weakens, the negative contributions can exceed the prescribed-spin contribution, reversing the sign of the odd viscosity without reversing the base spin.
At fixed $S>1$, only the magnetic-lag term remains in $\nu_o/(\phi\nu)$ as $\Rey\to0$.

\subsection*{Finite-wavelength corrections}
Equation~(\ref{seq:mag-long}) identifies three contributions to the odd viscosity in the long-wavelength limit. At finite $qa$, the underlying mechanisms remain the same, but the spatial variation of the probe flow modifies both the rotation of the particles and the transfer of momentum back to the probe mode. The wavelength dependence of the prescribed-spin contribution, $C(qa)$, has already been obtained in equation~(\ref{seq:Cq}). Here we extend the two field-dependent contributions in equations~(\ref{seq:dtorque}) and~(\ref{seq:drot}).

\paragraph*{Rotation of the particles.}
To extend the mean transverse rotations in equation~(\ref{seq:dOmega}) to finite wavelengths, we first modify the two flow-induced torques in equation~(\ref{seq:balance}): the viscous torque from the imposed fluid rotation and the inertial torque from the coupling of swirl and shear.

In the long-wavelength torque balance~(\ref{seq:balance}), the fluid rotation is evaluated at the particle center. At finite wavelength, Fax\'en's torque law instead depends on the vorticity averaged over the particle volume,
\begin{equation}
\vect T^{\mathrm{hyd},(0)}
=\xi_r\left(\frac12\avg{\vect\omega^\infty}_{V_p}
-\vect\Omega_p\right),\qquad
\avg{\vect\omega^\infty}_{V_p}
=\Phi(qa)\dot\gamma\yhat ,
\label{seq:sample}
\end{equation}
where $\dot\gamma$ is the shear rate at the particle center, and $\Phi(qa)=3j_1(qa)/(qa)$ follows from averaging the sinusoidal mode over the particle volume, as in equation~(\ref{seq:load}).
Thus in equation~(\ref{seq:balance}), only the imposed fluid angular velocity $\dot\gamma\yhat/2$ is replaced by $\Phi\dot\gamma\yhat/2$; the rotational drag coefficient and the magnetic torque law are unchanged.
Since the Stokes transverse rotation in equation~(\ref{seq:rotor}) is linear in the imposed fluid rotation, both its mean and oscillating parts, and hence the angular acceleration evaluated from the Stokes solution, acquire the same factor $\Phi$.

The inertial torque $T_x^{(1)}$ in equation~(\ref{seq:ST}) also changes at finite wavelength.
The inertial coupling $\vect b$ in equation~(\ref{seq:b}) is already specified in Supplementary Note~\ref{sn:qa}: the base swirl is unchanged (here $\Omega=\omega_H$), while the uniform shear flow $\vect v^W+\vect v^E$ is replaced by the sinusoidal probe flow and its disturbance, $\vect u+\vect v^d$ (equation~(\ref{seq:inc})).
Here, the rotational balance~(\ref{seq:balance}) requires the net torque on the particle. We therefore insert the same $\vect b$ into the torque integral in equation~(\ref{seq:recip}), using the auxiliary rotlet $\vect v_R^{\rm aux}=a^3\xhat\times\vect r/r^3$ as in Supplementary Note~\ref{sn:fix}.
Evaluating the integral with the Stokes solution for the sinusoidal probe gives
\begin{equation}
\begin{aligned}
T_x^{(1)}
&=-\int_{r>a}\vect v_R^{\rm aux}\cdot\vect b\,\dd V\\
&=\frac{\pi}{2}\rho_f\omega_H\dot\gamma a^6
\int_a^\infty\frac{j_0(qr)}{r^2}\,\dd r\\
&=\frac{\xi_r\dot\gamma\Rey}{16}\Theta(qa),
\qquad
\Theta(x)=x\int_x^\infty\frac{j_0(s)}{s^2}\,\dd s .
\end{aligned}
\label{seq:mag-inertial-torque}
\end{equation}
While $\Phi$ describes an average over the particle volume, $\Theta$ describes the effect of the spatial variation of the probe in the liquid outside the particle. For $qa\to0$, $j_0(qr)\to1$ and the radial integral recovers the uniform-shear torque in equation~(\ref{seq:ST}).

We can now use these two modifications in the derivation of the tilt and mean rotation following equation~(\ref{seq:balance}). The tilt equation becomes
\begin{equation*}
\frac{\dd\hat m_z}{\dd t}+\frac{\hat m_z}{\tau_m}
=-\frac{\dot\gamma}{2}\left[
\Phi\cos\beta-
\Rey\left(\mathcal I\Phi+\frac{\Theta}{8}\right)\sin\beta
\right].
\end{equation*}
The Stokes forcing and the angular-acceleration correction acquire a factor $\Phi$, whereas the steady inertial-torque correction acquires $\Theta$.
Here $\mathcal I$ is the rotational-inertia parameter defined in equation~(\ref{seq:I}), $\mathcal I=1/3+\rho_p/(15\rho_f)$.
The original phase shift $\alpha=\Rey(\mathcal I+1/8)$ is therefore replaced, for $\Phi\neq0$, by
\begin{equation*}
\alpha_q=\Rey\left(\mathcal I+\frac{\Theta}{8\Phi}\right),\qquad
\Phi\alpha_q=\Rey\left(\mathcal I\Phi+\frac{\Theta}{8}\right).
\end{equation*}
The derivation of equation~(\ref{seq:dOmega}) then proceeds unchanged, with the driving amplitude $\dot\gamma$ replaced by $\Phi\dot\gamma$ and $\alpha$ by $\alpha_q$.
Using the product $\Phi\alpha_q$ to express the result, we obtain
\begin{equation}
\begin{aligned}
\frac{\Delta\avg{\Omega_{p,x}}}{\dot\gamma}
&=\frac{\Phi}{4}\sin(2\delta_0)
+\frac{\Rey}{2S^2}\left(\mathcal I\Phi+\frac{\Theta}{8}\right),\\
\frac{\Delta\avg{\Omega_{p,y}}}{\dot\gamma}
&=\frac{\Phi}{2S^2}
-\frac{\Rey}{4}\left(\mathcal I\Phi+\frac{\Theta}{8}\right)
\sin(2\delta_0).
\end{aligned}
\label{seq:dOmega-qa}
\end{equation}
These equations recover equation~(\ref{seq:dOmega}) as $\Phi,\Theta\to1$.
As in equation~(\ref{seq:drot}), the contribution of the additional rotation about $y$ to the odd viscosity comes from its inertial coupling with the base swirl and is therefore proportional to $\Rey\Delta\avg{\Omega_{p,y}}/\dot\gamma$.
To first order in inertia, $\Rey\frac{\Delta\avg{\Omega_{p,y}}}{\dot\gamma} =\frac{\Rey\Phi}{2S^2}+O(\Rey^2)$. Therefore only the Stokes part of this rotation contributes at this order.

\paragraph*{Transfer of momentum to the probe flow.}
We now convert the transverse rotations in equation~(\ref{seq:dOmega-qa}) into the corresponding changes in odd viscosity relative to the strong-field limit.
As in equation~(\ref{seq:dtorque}) for $\Delta\nu_o^{\mathrm{torque}}$ and equation~(\ref{seq:drot}) for $\Delta\nu_o^{\mathrm{rot}}$, the additional rotation about $x$ produces an antisymmetric torque stress, while the additional rotation about $y$ modifies the stresslet and the Reynolds stress through its coupling with the base swirl.
At finite wavelength, these three contributions must be projected onto the probe mode using equation~(\ref{seq:Fq}).

From the Stokes rotlet in equation~(\ref{seq:stokes}), the flow generated by the additional rotation about $y$ is
\begin{equation}
\Delta\vect v^R
=\frac{a^3}{r^3}\Delta\avg{\Omega_{p,y}}\,\yhat\times\vect r.
\label{seq:mag-rotlet}
\end{equation}
The corresponding flow for rotation about $x$ follows by replacing $\Delta\avg{\Omega_{p,y}}\yhat$ with $\Delta\avg{\Omega_{p,x}}\xhat$.
We use the radial unit vector $\hat{\vect r}=\vect r/r$, as defined after equation~(\ref{seq:reynolds}); its components are $\hat r_z=r_z/r$ and $\hat r_x=r_x/r$.
Using the liquid stress defined after equation~(\ref{seq:n1-ns}), the surface traction of the rotlet about $x$ gives
\begin{equation*}
\begin{aligned}
\Delta t_y^{\mathrm{torque}}
&=-3\eta\Delta\avg{\Omega_{p,x}}(\xhat\times\hat{\vect r})_y\\
&=3\eta\Delta\avg{\Omega_{p,x}}\hat r_z,
\end{aligned}
\end{equation*}
where $t_y=(\tens\sigma\cdot\hat{\vect r})_y$ is the $y$ component of the traction on the particle.

For the stresslet, the coupling between the base swirl and the additional rotlet in equation~(\ref{seq:mag-rotlet}) follows from the second term of equation~(\ref{seq:bW}) by replacing the counter-rotation rate $-\dot\gamma/2$ with $\Delta\avg{\Omega_{p,y}}$:
\begin{equation*}
\Delta\vect b=\rho_f\Omega\Delta\avg{\Omega_{p,y}}
\frac{a^6}{r^6}\tens E_*\cdot\vect r,
\end{equation*}
with $\Omega=\omega_H$ and $\tens E_*$ defined in equation~(\ref{seq:bW}).
For this rotlet--rotlet coupling, the first-order Stokes equation (equation~(2) of the main text) admits an explicit solution, with the velocity correction vanishing at the sphere surface and at infinity.
Evaluating the resulting stress at the sphere surface gives
\begin{equation*}
\begin{aligned}
\Delta t_y^{\mathrm{stresslet}}
&=-\frac{\rho_f\Omega a^2}{4}
\Delta\avg{\Omega_{p,y}}(\tens E_*\cdot\hat{\vect r})_y\\
&=-\frac{\rho_f\Omega a^2}{4}
\Delta\avg{\Omega_{p,y}}\hat r_z.
\end{aligned}
\end{equation*}
Applying equation~(\ref{seq:maps}) to the first moments of these tractions recovers the torque and stresslet contributions in equations~(\ref{seq:dtorque}) and~(\ref{seq:drot}).
Both are proportional to $\hat r_z$ on the sphere.
Inserting these tractions into the surface integral in equation~(\ref{seq:Fq}) gives the common Fourier weight
\begin{equation*}
\begin{aligned}
\oint_{r=a}\hat r_z\ee^{-\ii qr_z}\,\dd A
&=-\ii q\int_{r<a}\ee^{-\ii qr_z}\,\dd V\\
&=-\ii qV_p\Phi(qa).
\end{aligned}
\end{equation*}
The corresponding long-wavelength expression is $-\ii qV_p$.
Thus both the torque and the stresslet contributions acquire a factor $\Phi(qa)$ through the Fourier-weighted surface integral.

For the Reynolds stress, we use the volume integral in equation~(\ref{seq:Fq}), inserting the additional rotlet $\Delta\vect v^R$ from equation~(\ref{seq:mag-rotlet}) in place of $\vect v^d$ to obtain the change relative to the strong-field limit.
Together with the base swirl in equation~(\ref{seq:stokes}), this gives $v_y^R\Delta v_z^R=-\Omega\Delta\avg{\Omega_{p,y}}\frac{a^6}{r^4}\hat r_x^2$.
Using $\int_{4\pi}\hat r_x^2\ee^{-\ii qr\hat r_z}\,\dd\Omega=4\pi j_1(qr)/(qr)$ to integrate over solid angle, the Fourier-weighted integral of this product becomes
\begin{equation*}
\int_{r>a}v_y^R\Delta v_z^R\ee^{-\ii qr_z}\,\dd V
=-\frac{4\pi}{3}\Omega\Delta\avg{\Omega_{p,y}}a^5\Lambda(qa),
\end{equation*}
where
\begin{equation}
\Lambda(x)=3x\int_x^\infty\frac{j_1(s)}{s^3}\,\dd s
=\frac{\Phi(x)+3\Theta(x)}{4},
\qquad x=qa .
\label{seq:kernels}
\end{equation}
The factor $\Lambda$ is the ratio of the Fourier-weighted Reynolds-stress integral to its unweighted value.

At fixed transverse rotations, the first line of equation~(\ref{seq:dtorque}) gives the long-wavelength torque contribution, while the terms $1/4$ and $-1$ in equation~(\ref{seq:drot}) correspond to the stresslet and Reynolds-stress contributions, respectively.
Using the same force-to-viscosity conversion as in equation~(\ref{seq:Cq}), we multiply the torque and stresslet contributions by $\Phi$ and the Reynolds-stress contribution by $\Lambda$, as obtained above. This gives
\begin{equation}
\begin{aligned}
\frac{\Delta\nu_o^{\mathrm{torque}}}{\phi\nu}
&=-3\Phi\frac{\Delta\avg{\Omega_{p,x}}}{\dot\gamma},\\
\frac{\Delta\nu_o^{\mathrm{stresslet}}}{\phi\nu}
&=\frac{\Rey\Phi}{4}
\frac{\Delta\avg{\Omega_{p,y}}}{\dot\gamma},\\
\frac{\Delta\nu_o^{\mathrm{Reynolds}}}{\phi\nu}
&=-\Rey\Lambda
\frac{\Delta\avg{\Omega_{p,y}}}{\dot\gamma}.
\end{aligned}
\label{seq:mag-stress-qa}
\end{equation}
As before, the last two terms sum to $\Delta\nu_o^{\mathrm{rot}}$.
Inserting the mean rotations from equation~(\ref{seq:dOmega-qa}) into these three contributions and taking the prescribed-spin result $C(qa)\phi\nu\Rey$ from equation~(\ref{seq:Cq}) as the strong-field reference gives
\begin{equation}
\begin{aligned}
\frac{\nu_o}{\phi\nu}
&\simeq C(qa)\Rey-\frac{c_2(qa)\Rey}{2S^2}
-\frac34c_1(qa)\sin(2\delta_0),\\
c_1&=\Phi^2,\\
c_2&=\underbrace{3\mathcal I\Phi^2+\frac38\Phi\Theta}_{\text{torque stress}}
-\underbrace{\frac{\Phi^2}{4}}_{\text{stresslet}}
+\underbrace{\Phi\Lambda}_{\text{Reynolds stress}}\\
&=3\mathcal I\Phi^2+\frac98\Phi\Theta ,
\end{aligned}
\label{seq:mag-finite}
\end{equation}
where the last equality uses the relation between $\Lambda$, $\Phi$ and $\Theta$ in equation~(\ref{seq:kernels}).
The two factors of $\Phi$ in $c_1$ reflect the two steps of the magnetic-lag mechanism: the particle responds to the volume-averaged vorticity, and the resulting torque is transmitted to the probe mode through the Fourier-weighted surface traction.
The inertial correction additionally samples the surrounding liquid through $\Theta$ and $\Lambda$.
All three factors approach unity as $qa\to0$, recovering equation~(\ref{seq:mag-long}).

\suppnote{Transfer of odd viscosity across flow geometries}\label{sn:channel}
The periodic probe flow provides a measure of the odd viscosity of the suspension.
We now use this coefficient to predict the transverse flow in a different geometry, a pressure-driven channel (Fig.~\ref{ed:magnetic}e,f of the main text).

Consider a channel bounded by no-slip walls at $z=0$ and $z=h$, with a uniform driving force $G\xhat$ per unit volume (equivalent to a streamwise pressure gradient). The steady momentum balance is
\begin{equation}
0=G+\partial_z\Sigma_{xz},\qquad
0=\partial_z\Sigma_{yz},
\label{seq:chan}
\end{equation}
where the stresses follow from equation~(\ref{seq:n1-const}).
In the absence of transverse forcing, $\Sigma_{yz}$ is constant across the channel.
For spatially uniform viscosities, integrating the transverse stress across the gap gives
\begin{equation*}
h\Sigma_{yz}
=\rho_f\left[\nu_e u_y-\nu_o u_x\right]_0^h=0,
\end{equation*}
since both velocity components vanish at the walls.
Thus the transverse viscous stress must balance the odd stress generated by the streamwise shear, $\nu_e\partial_z u_y=\nu_o\partial_z u_x$. Integrating from the bottom wall gives
\begin{equation}
u_y(z)=\frac{\nu_o}{\nu_e}u_x(z).
\label{seq:transfer}
\end{equation}
With constant viscosities, the flow therefore has the same deflection angle throughout the channel, with its direction determined by the sign of the odd viscosity.

Substituting equation~(\ref{seq:transfer}) into the streamwise momentum balance gives
\begin{equation*}
u_x(z)=\frac{Gz(h-z)}{2\rho_f\nu_e[1+(\nu_o/\nu_e)^2]},
\end{equation*}
which shows that the streamwise profile remains parabolic.

Unlike the periodic probe, which contains a single wavenumber $q_0$, the parabolic channel profile contains several spatial modes.
To account for the wavelength dependence established in Supplementary Notes~\ref{sn:qa} and~\ref{sn:mag}, we decompose the streamwise velocity profile into a Fourier sine series,
\begin{equation}
u_x(z)=\sum_{n\,\mathrm{odd}}A_n\sin(q_nz),
\qquad A_n=\frac{32u_{x,\max}}{\pi^3n^3},
\qquad q_n=\frac{n\pi}{h}.
\label{seq:modes}
\end{equation}
Here $u_{x,\max}=u_x(h/2)$ is the maximum velocity of the parabolic profile, and only odd $n$ modes contribute because the profile is symmetric about the channel midplane.
To describe the channel interior, we apply the bulk response in equation~(\ref{seq:n1-R}) to each mode separately.
Writing the transverse velocity as $u_y(z)=\sum_{n\,\mathrm{odd}} B_n\sin(q_nz)$, the absence of transverse forcing gives
\begin{equation*}
B_n\simeq\frac{\nu_o(q_n)}{\nu_e}A_n.
\end{equation*}
Since different modes may have different ratios $B_n/A_n$, we characterize the overall transverse response by the coefficient of the best proportional approximation $u_y\simeq\mathcal R_{\mathrm{ch}}u_x$.
The orthogonality of the sine modes eliminates cross terms in the projection, so that each mode is weighted by its squared streamwise amplitude, $A_n^2\propto n^{-6}$:
\begin{equation}
\begin{aligned}
\mathcal R_{\mathrm{ch}}
&=\frac{\int_0^h u_yu_x\,\dd z}{\int_0^h u_x^2\,\dd z}
=\frac{\sum_{n\,\mathrm{odd}} B_nA_n}{\sum_{n\,\mathrm{odd}}A_n^2}
\simeq\frac{1}{\nu_e}\sum_{n\,\mathrm{odd}}w_n\nu_o(q_n),\\
w_n&=\frac{n^{-6}}{\sum_{m\,\mathrm{odd}}m^{-6}} .
\end{aligned}
\label{seq:chan-ratio}
\end{equation}
The first sine mode ($n=1$) accounts for more than $99\,\%$ of this weight ($w_1\simeq0.9986$).
For our channel, $h=44a$ gives $q_1a\simeq0.071$, smaller than the reference probe wavenumber $q_0a=0.327$. Since this mode carries almost all of the projection weight, the channel response is therefore dominated by the odd viscosity at a longer wavelength than that of the probe.

For magnetic particles, equation~(\ref{seq:mag-finite}) separates the odd viscosity into two parts with different wavelength dependences: the prescribed-spin contribution from equation~(\ref{seq:Cq}),
\begin{equation*}
\nu_{o,\mathrm{th}}^{\mathrm{fix}}(q)
=\phi\nu\Rey C(qa),
\end{equation*}
and the change due to the magnetic field, including the inertial correction and the magnetic lag,
\begin{equation*}
\Delta\nu_{o,\mathrm{th}}^M(q,S)
=-\phi\nu\left[\frac{c_2(qa)\Rey}{2S^2}
+\frac34c_1(qa)\sin(2\delta_0)\right].
\end{equation*}
Here we use the odd viscosity $\nu_o(q_0,S)$ obtained independently from the periodic probe, taking its difference from $\nu_{o,\mathrm{th}}^{\mathrm{fix}}(q_0)$ as the reference field-dependent contribution,
\begin{equation*}
\Delta\nu_{o,\mathrm{ref}}^M(S)
=\nu_o(q_0,S)-\nu_{o,\mathrm{th}}^{\mathrm{fix}}(q_0).
\end{equation*}
We transfer both contributions to the channel using their theoretical wavelength dependences.
The predicted odd viscosity of mode $n$ is
\begin{equation*}
\nu_o^{\mathrm{pred}}(q_n,S)
=\nu_{o,\mathrm{th}}^{\mathrm{fix}}(q_n)
+\frac{\Delta\nu_{o,\mathrm{th}}^M(q_n,S)}
{\Delta\nu_{o,\mathrm{th}}^M(q_0,S)}
\Delta\nu_{o,\mathrm{ref}}^M(S).
\end{equation*}
Substituting this expression into the weighted response in equation~(\ref{seq:chan-ratio}) gives the channel prediction
\begin{equation}
\mathcal R_{\mathrm{ch}}^{\mathrm{pred}}
=\frac{K\nu_{o,\mathrm{th}}^{\mathrm{fix}}(q_0)+
K_M(S)\Delta\nu_{o,\mathrm{ref}}^M(S)}{\nu_e},
\label{seq:chanmag}
\end{equation}
where the two wavelength correction factors are
\begin{equation}
\begin{aligned}
K&=\frac{\sum_{n\,\mathrm{odd}}w_n C(q_na)}{C(q_0a)},\\
K_M(S)&=\frac{\sum_{n\,\mathrm{odd}}w_n\Delta\nu_{o,\mathrm{th}}^M(q_n,S)}
{\Delta\nu_{o,\mathrm{th}}^M(q_0,S)}.
\end{aligned}
\label{seq:K}
\end{equation}
For our geometry, $K=1.104$, while $K_M=1.031$ and $1.063$ at $S=7.45$ and $1.49$, respectively.
Because the first mode dominates, the predicted transverse profile is approximately $u_y(z)=\mathcal R_{\mathrm{ch}}^{\mathrm{pred}}u_x(z)$.
For both signs of the odd viscosity, the predicted transverse responses agree with the channel simulations to within approximately one standard error (Fig.~\ref{ed:magnetic}f of the main text), without fitting the odd viscosity to the channel flow.

\suppnote{Spatial control of odd viscosity}\label{sn:control}
Here we show  why placing the boundaries between magnetic-field regions at nodes of the periodic probe flow allows each region to develop the transverse response of a uniform suspension at the corresponding field strength (Fig.~4c of the main text).

In the absence of transverse forcing, the steady momentum balance requires the total transverse shear stress to be spatially uniform:
\begin{equation*}
\partial_z\Sigma_{yz}=0,
\qquad
\frac{\Sigma_{yz}}{\rho_f}
=\nu_e\partial_z u_y-\nu_o(z)\partial_z u_x.
\end{equation*}
Using a constant odd viscosity $\nu_{o,i}$ within each field region $z_i<z<z_{i+1}$, we can integrate the stress balance over the periodic domain of length $L$.
Since $u_y$ is periodic, we obtain
\begin{equation*}
\frac{\Sigma_{yz}}{\rho_f}
=-\frac{1}{L}\sum_i\nu_{o,i}
\big[u_x(z_{i+1})-u_x(z_i)\big].
\end{equation*}
Each term vanishes when the region boundaries are at velocity nodes, where $u_x(z_i)=0$.
The total transverse shear stress is therefore zero.
Within each region, integration then gives
\begin{equation*}
u_y(z)=\frac{\nu_{o,i}}{\nu_e}u_x(z)+B_i,
\end{equation*}
where $B_i$ is an integration constant.
Because $u_x=0$ at the boundaries, continuity of $u_y$ requires the same constant in all regions.
In the arrangement of Fig.~4c, each region contains an integer number of probe wavelengths, so the sinusoidal contribution has zero spatial mean within each region.
Together with the zero mean transverse momentum, this yields $B_i=0$ and hence
\begin{equation}
u_y(z)=\frac{\nu_{o,i}}{\nu_e}u_x(z),
\qquad z_i<z<z_{i+1}.
\label{seq:zones-response}
\end{equation}
Thus the transverse response can differ between field regions while both velocity and total shear stress remain continuous across their boundaries.

\suppnote{Simulation details}\label{sn:sim}\label{sn:robust}
We give the additional simulation parameters used in the figures of the main text and its appendices in Supplementary Table~\ref{stab:sims}.
The particle-resolved numerical method and the extraction of odd viscosity from the probe flow are described in Appendices~\ref{app:sim} and~\ref{app:measure}.

\subsection*{Simulation parameters}

In the reference simulation, $a=0.5$, $\nu=0.2$, $\rho_f=1$ and $\Omega=1$ in the units of the code.
The spatial resolution is $a/\Delta x=8$, and the time step is $\Delta t=0.01$, reduced to $0.0025$--$0.008$ for the strongest fields and highest prescribed spin rates.
The particles are initialized at random positions with center-to-center distances of at least $3a$.
The periodic suspension simulations run for $120$--$640$ viscous times $a^2/\nu$. Time averages are computed over the statistically steady state of each run, as described in Appendix~\ref{app:measure}.

\paragraph*{Rotational drag.}
For magnetic particles, we calibrate the rotational drag coefficient by applying a constant torque to each particle in the reference suspension without the probe flow and measuring the resulting mean spin rate. This yields an effective rotational drag coefficient $\kappa\xi_r$, with $\kappa=1.068$ and $\xi_r=8\pi\eta a^3$. Accordingly, we define $S=mH/(\kappa\xi_r\omega_H)$ in the simulations.

\begin{table}[htbp]
\centering\small
\caption{\textbf{Simulation sets used in the figures of the main text and its appendices.} Unless stated otherwise, the triply periodic probe flows have $N_p=200$ particles ($\phi=0.0170$), $|\Rey|=1.25$, $qa=0.327$ and probe amplitude $U_1$ as defined in Appendix~\ref{app:sim}. The particle density equals the liquid density unless varied.}
\label{stab:sims}
\begin{tabular}{@{}p{3.05cm}p{2.35cm}p{9.25cm}@{}}
\toprule
Simulation set & Figure & Parameters varied or additional conditions\\
\midrule
\multicolumn{3}{@{}l}{\textit{Prescribed spin and symmetry tests}}\\
Spin reversal & 1b & $\Omega=+1,-1,0$ in code units\\
Wavenumber & 2d & $qa=0.13$--$4.6$\\
Spin rate & 2e, \ref{ed:magnetic}b,d & $\Rey=0.125$--$3.1$\\
Liquid viscosity & 2e & $\Rey=0.5$--$3.1$\\
Volume fraction & 2e & $\phi=0.0043$--$0.034$ ($N_p=50$--$400$)\\
Particle density & 2e & $\rho_p/\rho_f=0.5$--$8$\\[3pt]
\multicolumn{3}{@{}l}{\textit{Magnetic suspensions and their controls}}\\
Steady rotating field & 3b,c, \ref{ed:magnetic}a,b,d & $\Rey=0.63$--$2.5$, $S=1.05$--$74.5$ (31 locked cases)\\
Low $\Rey$ & \ref{ed:magnetic}d & $\Rey=0.25$, $S=1.49,7.45$\\
Channel flow & \ref{ed:magnetic}f & $N_p=46$, $\phi=0.017$, $h=44a$, $S=1.49,7.45$\\
Field switching & 4b, \ref{ed:magnetic}c & $S=1.49$ and $7.45$ alternated every $50/\omega_H$\\
Field regions & 4c & $S=1.49$ for $4.8a\leq z<100.8a$, $7.45$ elsewhere\\
Vorticity sensing & 4e,f & $\Rey=0.63$, $S=1.19,1.49,3.20,7.45,14.9,29.8$\\
Steady reference and field-free controls & 4b,c, \ref{ed:rotation} & \raggedright $S=1.49,7.45$ for the magnetic references, corresponding mean rotations prescribed without the field, spin-only and single-component controls\tabularnewline
\bottomrule
\end{tabular}
\end{table}

\subsection*{Channel flow and control simulations}

\paragraph*{Channel flow.}
The walls are the two faces of a layer of thickness $4a$ in which the liquid velocity is set to zero. The maximum streamwise shear rate is about a quarter of that in the reference probe flow.
To reduce statistical uncertainties associated with the particle spatial distribution in the confined geometry, eight independent initial particle configurations are simulated at each field strength. The velocity profiles are averaged over the statistically steady state and across configurations, with standard errors estimated from the variation between configurations.

\paragraph*{Temporal and spatial control.}
The field-switching and spatially varying field simulations use the same initial particle configuration as the steady reference simulations and run to time $\omega_Ht=300$. For the spatially varying field, the transverse response within each field region is quantified by fitting the velocity profiles to $u_y = \mathcal R u_x$, yielding the least-squares estimate $\mathcal R = \sum_i u_y(z_i)u_x(z_i)/\sum_i u_x^2(z_i)$. To characterize the response within each region away from the field interface, grid planes within one particle radius of the interface are excluded from the fit. The response is averaged over a statistically steady state (over $120\leq\omega_Ht\leq300$).
The same procedure is applied to the corresponding uniform-field reference runs.

\paragraph*{Field-free control.}
For a probe along $\xhat$, we characterize the mean transverse rotation of the magnetic particles by $(\tilde\Omega_x,\tilde\Omega_y)$, which are the mean angular velocity components about $x$ and $y$ per unit local shear rate.
The values obtained from the magnetic simulations are $(0.042,0.215)$ at $S=7.45$ and $(0.302,0.396)$ at $S=1.49$.
In the field-free simulations we prescribe, for each particle at height $z_p$,
\begin{equation*}
\vect\Omega_{p,\perp}(z_p)
=-qU\sin(qz_p)
\big(\tilde\Omega_x\xhat+\tilde\Omega_y\yhat\big),
\end{equation*}
where $-qU\sin(qz_p)$ is the local shear rate of the mean probe flow in the corresponding magnetic simulation. Thus the prescribed rotation varies with the particle position.
For the single-component controls at $S=1.49$ in Fig.~\ref{ed:rotation} of the main text, we retain the base spin and prescribe only the rotation about the flow or vorticity direction, setting $\tilde\Omega_y$ or $\tilde\Omega_x$ to zero, respectively.
The controls use the same initial particle configuration and probe amplitude as their magnetic references, with averages over a statistically steady state (over $120\leq\omega_Ht\leq300$).

\end{document}